\documentclass[aps,prl,reprint,amsmath,amssymb,superscriptaddress,floatfix]{revtex4-2}
\usepackage{graphicx,pgfplots,pgfplotstable}
\usepackage{placeins}
\usepgfplotslibrary{groupplots}
\pgfplotsset{compat=1.18}
\usepackage[colorlinks=true,citecolor=blue,linkcolor=blue,urlcolor=blue]{hyperref}

\newcommand{\deltaw}{\Delta_{\mathrm W}}
\newcommand{\deltafit}{\Delta_{\mathrm{fit}}}
\newcommand{\emsec}[2]{\hyperref[#1]{End Matter~#2}}
\newcommand{\smsec}[2]{\hyperref[#1]{Supplemental Sec.~#2}}
\newcommand{\smsecs}[2]{\hyperref[#1]{Supplemental Secs.~#2}}
\newcommand{\smcontentsline}[2]{\noindent\hyperref[#1]{#2}\dotfill\hyperref[#1]{\pageref*{#1}}\par}
\newcommand{\heading}[1]{\par\noindent\textit{#1.---}}
\newif\ifprintsupplement
\printsupplementtrue
\begin{document}
\title{Quantum Magic in the Thermodynamic Limit: Analytical Theory and Critical Singularities in Two Dimensions}
\author{M.A. Rajabpour}
\affiliation{Instituto de F\'{\i}sica, Universidade Federal Fluminense,
Av. Gal. Milton Tavares de Souza s/n, Gragoat\'{a},
24210-346 Niter\'{o}i, RJ, Brazil}
\affiliation{Theoretical Physics III, Center for Electronic Correlations
and Magnetism, Institute of Physics, University of Augsburg,
D-86135 Augsburg, Germany}
\begin{abstract}
We develop a perturbative linked-cluster theory of quantum magic that yields stabilizer R\'enyi entropies directly in the thermodynamic limit in arbitrary spatial dimensions. Applying this framework to the square- and triangular-lattice transverse-field Ising models, we obtain 48 exact rational perturbative coefficients, revealing the microscopic geometrical structure of quantum magic. A replica-defect formulation connects its critical behavior to boundary hyperscaling and predicts two divergent contributions to the curvature of the second stabilizer R\'enyi entropy, with exponents $\gamma=2-2\nu$ and $\widetilde{\gamma}=2-(2+\omega)\nu$, where $\nu$ and $\omega$ are the bulk correlation-length and leading irrelevant exponents. Series analyses including confluent corrections support the predicted leading exponent on both lattices. The ordinary-boundary interpretation further predicts cancellation of the leading critical singularity in a combination of the stabilizer R\'enyi entropy and the logarithmic ground-state overlap, with independent linked-cluster expansions supporting this prediction in the disordered phase. The two lattice expansions exhibit remarkably similar relative correction amplitudes in the disordered phase. Our results establish an analytical framework for investigating the interplay between microscopic geometry and universal critical behavior of quantum magic.
\end{abstract}
\maketitle
Quantum magic presents an intriguing tension between microscopic structure and universal physics~\cite{korbanymagic}. A resource enabling quantum computation beyond Clifford operations~\cite{bravyi,howardnature,bravyismithsmolin,howardcampbell,liuwinter,logicalmagic,magiccultivation}, nonstabilizerness is sensitive to local basis rotations that leave the entanglement of a quantum state unchanged~\cite{haug,fraucft,caomagic}. Nevertheless, the stabilizer R\'enyi entropy (SRE), which quantifies this resource through the distribution of Pauli expectation values~\cite{leone,haugmonotone,haugleekim,leonebittel}, exhibits signatures of quantum criticality~\cite{olivieroising,haug,paulimarkov} and has been found to encode universal information at quantum critical points~\cite{hoshino,rootsystems,hoshinofusion,khassehthermal,hallammagic,ramirez}. Understanding how such behavior emerges from the microscopic structure of interacting quantum states calls for an analytical description in the thermodynamic limit.

Much of our current understanding stems from one-dimensional systems, where free-fermion techniques~\cite{olivieroising,gaussianmagic,ramirez} and matrix product states~\cite{haug,lamicollura,paulimps,hallammagic} have enabled calculations of the SRE. Extending these investigations to higher dimensions is particularly challenging, as the exponential proliferation of Pauli operators compounds the difficulties inherent in representing interacting many-body wave functions~\cite{espositohardness}. In two dimensions, calculations have used sampling in Pauli space~\cite{paulimarkov,sinibaldimagic,gaussianmagic} and, more recently, through quantum Monte Carlo (QMC) methods~\cite{liuclark,ding}, while fast-transform algorithms have substantially advanced exact finite-system calculations~\cite{xor,sierantmagic}. An alternative route to the thermodynamic limit is suggested by linked-cluster expansions, whose success in describing quantum magnets~\cite{oitmaa,heising,oitmaalow,hamerdispersion} extends to quantum-information measures such as entanglement~\cite{singhent,kallinent}. Together with recent cluster constructions for thermal and dynamical magic~\cite{sarma,jhag}, these developments motivate a linked-cluster expansion of the ground-state SRE.

The need for such a framework becomes particularly apparent near quantum phase transitions~\cite{olivieroising,viscardimagic}. In one dimension, replica-defect formulations relate universal contributions to the SRE to boundary conformal field theory~\cite{hoshino,hoshinofusion}, with complementary insights emerging from exact results for solvable quantum chains and their massive crossovers~\cite{ramirez,khassehcross}. In two spatial dimensions, recent QMC studies have revealed singularities in the derivatives of the SRE density~\cite{ding}, pointing to a different manifestation of universality: the nonanalytic behavior of the entropy density itself as the critical point is approached. What determines these thermodynamic singularities, and to what extent do their exponents and amplitude combinations transcend microscopic lattice geometry?

In this Letter, we develop a general perturbative linked-cluster theory that provides direct analytical access to stabilizer R\'enyi entropies in the thermodynamic limit. Applying this framework to the square- and triangular-lattice transverse-field Ising models, we obtain 48 exact rational coefficients about the ordered and disordered limits and uncover how local lattice geometry organizes the perturbative expansion. A replica-defect representation relates the critical SRE density to an excess surface free energy and predicts two divergent curvature contributions with exponents $\gamma=2-2\nu$ and $\widetilde{\gamma}=2-(2+\omega)\nu$. Our series analyses on both lattices support this scaling picture and reveal the importance of confluent corrections in accessing the asymptotic critical regime. Independent ground-state overlap expansions provide a test of the ordinary-boundary interpretation of the replica junction. Beyond critical exponents, we find striking agreement between the relative correction amplitudes on the disordered side of the transition. These results connect the microscopic organization of quantum magic to the universal physics of critical defects.

\heading{Linked-cluster theory of stabilizer R\'enyi entropy}
For a normalized pure state of $N$ qubits, the stabilizer R\'enyi entropy (SRE) is defined by~\cite{leone}
\begin{equation}
 Q_\alpha=2^{-N}\sum_{P\in\mathcal P_N}|\langle P\rangle|^{2\alpha},
 \qquad M_\alpha=\frac{\ln Q_\alpha}{1-\alpha},
 \label{eq:sre}
\end{equation}
where $\mathcal P_N=\{I,X,Y,Z\}^{\otimes N}$ and we use natural logarithms ($\alpha>1$ here). We seek the density $m_\alpha=\lim_{N\to\infty}M_\alpha/N$ as a power series about a solvable limit.

The essential property enabling a linked-cluster expansion is the multiplicativity of the Pauli moment, $Q_\alpha(\psi_A\otimes\psi_B)=Q_\alpha(\psi_A)Q_\alpha(\psi_B)$, and hence the additivity of $M_\alpha$.

Consider $H(\boldsymbol g)=H_0+\sum_b g_b V_b$, with finite-range elementary perturbations and a solvable product (or finite-block) reference. Assume compatible finite-cluster restrictions and analytic perturbation theory, with factorization when disconnected active supports are separated. On a disconnected support the logarithm is a sum, so its multivariate expansion contains no monomial involving both components. A term of total degree $q$ involves at most $q$ distinct elementary perturbations and hence finitely many connected supports. Subcluster subtraction isolates these supports without counting disconnected wavefunction contributions. For each connected cluster type $c$, let $\delta M_\alpha(c;g)=M_\alpha(c;g)-M_\alpha(c;0)$ be the excess entropy relative to the reference, and define
\begin{equation}
 \begin{aligned}
 W_\alpha(c;g)&=\delta M_\alpha(c;g)-\sum_{s\subsetneq c}C_{cs}W_\alpha(s;g),\\
 m_\alpha(g)&=m_\alpha(0)+\sum_c L(c)W_\alpha(c;g),
 \end{aligned}
 \label{eq:linked}
\end{equation}
where $C_{cs}$ counts occurrences of the proper connected subcluster $s$ in $c$ and $L(c)$ counts embeddings per lattice site. The support proof and thermodynamic limit are given in \smsec{supp:linked}{I}~\cite{supplement}. Thus, despite its global definition in Pauli space, the perturbative SRE density is determined, order by order, by connected local processes. Setting $g_b=g$ yields the series directly in the thermodynamic limit.

To implement the construction, expand a cluster ground state $|\phi_c\rangle=\sum_S A_S|S\rangle$ in the perturbation parameter. In the polarized reference basis used below, $S$ is the spin-flip set and intermediate normalization fixes $A_\varnothing=1$. For general complex amplitudes and $\alpha=2$, let
\begin{equation}
 B_{uv}=\sum_S(-1)^{|S\cap v|}A^*_{S\triangle u}A_S,
 \qquad \mathcal N_c=\sum_S |A_S|^2,
\end{equation}
where $u$ and $v$ label transverse and phase Pauli masks, respectively, and $k_c=|V_c|$ is the number of qubits on cluster $c$ with vertex set $V_c$; $\triangle$ denotes symmetric difference. The cluster moment is
\begin{equation}
 Q_{2,c}=\frac{1}{2^{k_c}\mathcal N_c^4}
              \sum_{u,v}|B_{uv}|^{4}.
 \label{eq:walsh}
\end{equation}
The Pauli phases drop out of the modulus. Walsh orthogonality turns the sum over $v$ into an XOR convolution of amplitude products, avoiding explicit enumeration of all Pauli strings (see also the finite-state XOR-FWHT algorithm of Ref.~\cite{xor,sierantmagic}). Introducing a weight $y^{|u|}$ preserves factorization, so the coefficients of $-\ln Q_{2,c}(y)$ define individually additive sectors. Perturbative selection rules then restrict the required cluster moments, with the physical entropy recovered at $y=1$ (\emsec{em:recursion}{A}; \smsecs{supp:linked}{I--II}).

Both the connected expansion and the XOR-convolution method apply to complex amplitudes and compatible local Hamiltonians on arbitrary lattices; the convolution extends to integer $\alpha>1$ (\smsec{supp:rec}{I B}). Only the additional real-amplitude symmetry reductions and model-specific selection rules are specialized. The expansion requires neither statistical sampling nor positivity of a Monte Carlo weight.

\heading{Series expansions for two-dimensional Ising models}
We apply the method to the ferromagnetic transverse-field Ising model (TFIM) on the square and triangular lattices,
\begin{equation}
 H=-J\sum_{\langle ij\rangle}Z_iZ_j-h\sum_i X_i,
 \qquad x=h/J,
 \label{eq:ham}
\end{equation}
with $J,h>0$ and $\lambda=J/h=1/x$. The sum is over nearest-neighbor bonds and $X_i,Z_i$ are Pauli operators. The critical fields used below are $x_c^\square=3.044330(6)$~\cite{huang} and $x_c^\triangle\simeq4.768$~\cite{bishoptri}. We suppress the lattice superscript when unambiguous. Both endpoint ground states are stabilizer product states. The ordered expansion uses one symmetry-broken branch with connected site supports in a frozen $+Z$ exterior, whereas the disordered expansion about the $X$-polarized reference uses connected bond supports (\smsec{supp:tfim}{II}). For the square lattice we compare with finite-volume, low-temperature quantum Monte Carlo (QMC), where $L$ is the linear lattice size and $\beta$ the inverse temperature; equivalence of the limiting densities presumes subextensive symmetry-sector effects.

\begin{figure}[!t]
\centering
\makebox[\columnwidth][c]{\includegraphics{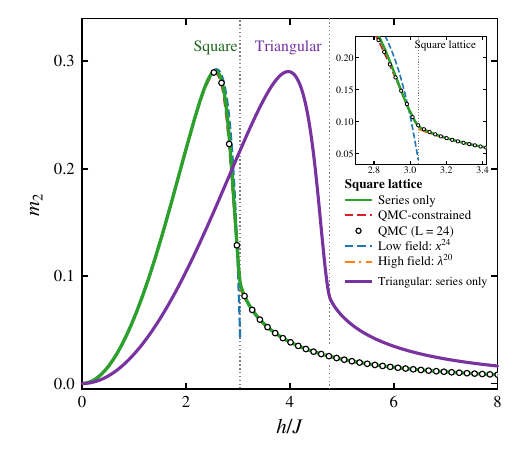}}
\caption{SRE densities of the square and triangular TFIMs. Solid green and purple: respective series-only continuations. Square lattice: dashed red, QMC-constrained continuation; dashed blue and dash-dotted orange, truncated series through $x^{24}$ and $\lambda^{20}$; open circles, published purity-subtracted QMC~\cite{ding,dingdata}, $L=24$, $\beta=L$, $x=3.04438/J$ (thinned). Inset: square-lattice critical region. Explicit continuations: \emsec{em:gluing}{C} (green), \smsec{supp:red}{V D} (red), and \smsec{supp:tricont}{V E} (purple).}
\label{fig:entropy}
\end{figure}

Local Clifford conjugations ensure even low-field powers on both lattices and even high-field powers on bipartite lattices only. In the high-field case the individual bond monomials also have even incidence at every vertex, restricting their connected supports to those traversable by a closed walk of length no greater than the perturbative order. Combining these restrictions with the additive sector grading gives, for the square lattice,
\begin{align}
 m_{2,\square}^-(x)&=\frac{x^2}{16}-\frac{x^4}{576}-\frac{11x^6}{1179648}+\cdots\nonumber\\
 &\quad+s_{13}x^{26}+O(x^{28}),\label{eq:weak}\\
 m_{2,\square}^+(\lambda)&=\frac{\lambda^2}{2}+\frac{11\lambda^4}{8}+\frac{1067\lambda^6}{192}+\cdots\nonumber\\
 &\quad+a_{10}\lambda^{20}+O(\lambda^{22}).\label{eq:strong}
\end{align}
Here $-$ and $+$ denote the ordered and disordered phases. For the triangular lattice we obtain
\begin{align}
 m_{2,\triangle}^-(x)&=\frac{x^2}{36}-\frac{19x^4}{43200}+\cdots
                 +s_{10}^\triangle x^{20}+O(x^{22}),\label{eq:trilow}\\
 m_{2,\triangle}^+(\lambda)&=\frac34\lambda^2+\frac32\lambda^3+\frac{261}{64}\lambda^4
                 +\cdots+a_{17}^\triangle\lambda^{17}+O(\lambda^{18}).\label{eq:trihigh}
\end{align}
More generally, on a regular simple lattice of coordination $z_{\rm nn}$, the leading low-field coefficient is $1/z_{\rm nn}^2$, and the coefficients of $\lambda^2$ and $\lambda^3$ are $z_{\rm nn}/8$ and $3\mathcal L_\triangle/4$, respectively, where $\mathcal L_\triangle$ counts triangular cycles per site. The leading coefficients distinguish coordination effects from closed-loop processes, with the cubic term directly detecting triangular cycles. Higher orders resolve increasingly intricate lattice geometry (\smsec{supp:triloworder}{II C}).
We obtain 48 exact rational coefficients: through powers 24 and 20 on the square lattice and 20 and 17 on the triangular lattice (low and high field, respectively), plus the numerical square-lattice $s_{13}$ at power 26. The square-lattice coefficients are given in \emsec{em:series}{B}, and the triangular coefficients in \smsec{supp:triexact}{III E}. Neither QMC nor critical inputs enter their calculation; see \smsec{supp:arithmetic}{III} for the exact-arithmetic certification. Figure~\ref{fig:entropy} compares the continued densities.

\heading{Replica defects and critical singularities}
The scaling of the entropy density can be understood from the exact representation of the Pauli fourth moment as a replica partition-function ratio. For a pure state, the four-copy stabilizer projector~\cite{zhuclifford,grossclifford} gives
\begin{equation}
 \begin{aligned}
 e^{-M_2}&=2^N\langle\psi^{\otimes4}|\prod_i\Pi_i|\psi^{\otimes4}\rangle,\\
 \Pi_i&=\frac{(1+X_i^{\otimes4})(1+Z_i^{\otimes4})}{4}.
 \end{aligned}
 \label{eq:projector}
\end{equation}
The normalized expectation divides by the partition function of four independent replicas, canceling the extensive bulk free energy. As the projector is supported at one imaginary-time slice, the SRE density is an excess replica-defect free energy per site, up to an additive normalization constant~\cite{tarabungark}. Here the defect is a two-dimensional plane in four copies of the three-dimensional Ising problem (\smsec{supp:defect}{IV}).

The microscopic boundary condition can be characterized exactly. Write $\boldsymbol s$ and $\boldsymbol s'$ for the four Ising spins on either side of the plane. The local matrix element is
\begin{equation}
 \langle\boldsymbol s'|\Pi|\boldsymbol s\rangle
 =\frac{1+\prod_a s_a}{4}
 (\delta_{\boldsymbol s',\boldsymbol s}+\delta_{\boldsymbol s',-\boldsymbol s}).
 \label{eq:code}
\end{equation}
Folding gives eight Ising half-spaces whose allowed boundary configurations $(v,v+\eta\mathbf 1)$, with $v\in\mathbb F_2^4$ of even weight and $\eta\in\mathbb F_2$, form the self-dual extended Hamming code $[8,4,4]$. This local constraint is identical on both lattices; its minimum weight four forbids intercopy bilinear spin couplings. The leading allowed quartic spin products are irrelevant near decoupled ordinary Ising boundaries, where the boundary spin dimension is approximately $1.276$~\cite{boundary,przetakiewicz,fuzzysurface}. The code thus constrains the inter-replica interactions, making decoupled ordinary boundaries a natural candidate for the infrared fixed point (\smsec{supp:defect}{IV}).

Defect hyperscaling relates the singular excess free energy per unit area to the correlation length through $f_{\mathcal D,\mathrm{sing}}\sim\xi^{-2}$~\cite{eisenriegler,diehl,krech}, in the absence of dangerous scaling variables. With $\tau=(x-x_c)/x_c$ and $\xi\propto|\tau|^{-\nu}$, the leading bulk irrelevant field supplies a confluent correction~\cite{wegner,hasenbusch}. This yields the scaling form
\begin{equation}
 \begin{aligned}
 m_2^\pm(\tau)&=R_\pm(\tau)+C_\pm|\tau|^{2\nu}\\
              &\quad+D_\pm|\tau|^{2\nu+\deltaw}+\cdots,
 \end{aligned}
 \label{eq:scaling}
\end{equation}
where $R_\pm$ is the analytic background and $C_\pm,D_\pm$ are singular amplitudes. The bulk correction exponent is $\deltaw=\omega\nu$, with $\nu$ and $\omega$ the correlation-length and leading irrelevant exponents. Defect-specific irrelevant fields could introduce additional powers. Differentiating with respect to $x$, not $J$, gives
\begin{equation}
 m_2''(x)=A_\pm|\tau|^{-\gamma}
     +\widetilde A_\pm|\tau|^{-\widetilde\gamma}
     +B_\pm(x)+\cdots,
 \label{eq:curv}
\end{equation}
where $B_\pm(x)$ is the regular curvature background and $A_\pm,\widetilde A_\pm$ are curvature singularity amplitudes. Using the three-dimensional Ising estimates $\nu=0.629971$ and $\omega\simeq0.82968$~\cite{kos,rychkov}, the proposed exponents are
\begin{equation}
 \begin{aligned}
 \gamma&=2-2\nu\simeq0.7401,\\
 \deltaw&=\omega\nu\simeq0.5227,\\
 \widetilde\gamma&=2-(2+\omega)\nu\simeq0.2174 .
 \end{aligned}
 \label{eq:exponents}
\end{equation}
For a common analytic constant and linear term in $R_\pm$, this scaling scenario gives a finite entropy and continuous slope despite a divergent curvature. The leading exponent is that of the surface excess specific heat, $\gamma=\alpha_{\mathrm{surface}}=\alpha_{\mathrm{bulk}}+\nu$. Remarkably, the Wegner correction itself generates a second divergent curvature contribution, whose competition with the leading term can strongly influence the approach to criticality. For a common defect fixed point, $A_+/A_-$ is expected to be universal, unlike the relative correction amplitude $\widetilde A_+/A_+$, which retains microscopic scaling-field factors (\smsec{supp:ampratio}{IV E}).

The ordinary-boundary scenario provides an independent test through the logarithmic ground-state overlap $P_X=-\lim_{N\to\infty}N^{-1}\ln|\langle+_X^{\otimes N}|\psi\rangle|^2$, which corresponds to two free Ising surfaces. If the free surfaces are ordinary and the folded replica junction flows to the ordinary product fixed point, the eight half-spaces of the latter imply cancellation of the leading critical singularity in $m_2-4P_X$ (\smsec{supp:overlapmultiplicity}{VII B}). Independent linked-cluster expansions on both lattices support this prediction in the disordered phase, where the ratios of the SRE coefficients to four times the overlap coefficients approach unity, reaching $0.9704$ (square, order 18) and $0.9683$ (triangular, order 13) (\smsec{supp:overlaphigh}{VII D}).

\heading{Two-sided continuation and tests of critical scaling}
The truncated series in Fig.~\ref{fig:entropy} become inadequate near criticality. To incorporate the predicted nonanalyticity without modifying the input coefficients, we introduce Taylor-subtracted singular contributions in $z_-=(x/x_c)^2$ and $z_+=(x_c/x)^\kappa$, with $\kappa=2$ (square) or $1$ (triangular). On the disordered side we continue $x^4m_2''(x)$ and integrate using the stabilizer endpoint conditions. The ordered branch is matched to the critical entropy $m_c=m_2(x_c)$ and slope, and, where used, the regular quadratic background. The independent continuations yield $m_c\simeq0.09310$ and $0.08013$ for the square and triangular lattices, respectively (\emsec{em:gluing}{C}, \smsec{supp:tricont}{V E}). Only the square lattice is additionally compared with QMC.

For comparison with QMC, the reduced coupling is $t=J/J_c-1=-\tau/(1+\tau)$, with $J_c=h/x_c$.

\pgfplotstableread{
x y
0.000000000 0.0000000000
0.024551048 0.0000376715
0.049102097 0.0001506784
0.073653145 0.0003389980
0.098204194 0.0006025925
0.122755242 0.0009414088
0.147306290 0.0013553789
0.171857339 0.0018444194
0.196408387 0.0024084318
0.220959435 0.0030473025
0.245510484 0.0037609027
0.270061532 0.0045490882
0.294612581 0.0054116998
0.319163629 0.0063485630
0.343714677 0.0073594878
0.368265726 0.0084442692
0.392816774 0.0096026864
0.417367823 0.0108345036
0.441918871 0.0121394693
0.466469919 0.0135173165
0.491020968 0.0149677624
0.515572016 0.0164905087
0.540123065 0.0180852413
0.564674113 0.0197516300
0.589225161 0.0214893285
0.613776210 0.0232979745
0.638327258 0.0251771892
0.662878306 0.0271265772
0.687429355 0.0291457264
0.711980403 0.0312342076
0.736531452 0.0333915744
0.761082500 0.0356173629
0.785633548 0.0379110914
0.810184597 0.0402722598
0.834735645 0.0427003495
0.859286694 0.0451948230
0.883837742 0.0477551232
0.908388790 0.0503806732
0.932939839 0.0530708754
0.957490887 0.0558251111
0.982041935 0.0586427400
1.006592984 0.0615230989
1.031144032 0.0644655017
1.055695081 0.0674692379
1.080246129 0.0705335719
1.104797177 0.0736577419
1.129348226 0.0768409591
1.153899274 0.0800824060
1.178450323 0.0833812352
1.203001371 0.0867365685
1.227552419 0.0901474943
1.252103468 0.0936130671
1.276654516 0.0971323046
1.301205565 0.1007041863
1.325756613 0.1043276510
1.350307661 0.1080015947
1.374858710 0.1117248676
1.399409758 0.1154962715
1.423960806 0.1193145569
1.448511855 0.1231784189
1.473062903 0.1270864943
1.497613952 0.1310373570
1.522165000 0.1350295137
1.546716048 0.1390613992
1.571267097 0.1431313708
1.595818145 0.1472377024
1.620369194 0.1513785786
1.644920242 0.1555520866
1.669471290 0.1597562094
1.694022339 0.1639888164
1.718573387 0.1682476541
1.743124435 0.1725303353
1.767675484 0.1768343279
1.792226532 0.1811569410
1.816777581 0.1854953110
1.841328629 0.1898463848
1.865879677 0.1942069023
1.890430726 0.1985733757
1.914981774 0.2029420669
1.939532823 0.2073089619
1.964083871 0.2116697425
1.988634919 0.2160197534
2.013185968 0.2203539666
2.037737016 0.2246669395
2.062288065 0.2289527689
2.086839113 0.2332050379
2.111390161 0.2374167564
2.135941210 0.2415802927
2.160492258 0.2456872962
2.185043306 0.2497286092
2.209594355 0.2536941660
2.234145403 0.2575728779
2.258696452 0.2613525019
2.283247500 0.2650194894
2.307798548 0.2685588140
2.332349597 0.2719537735
2.356900645 0.2751857622
2.381451694 0.2782340100
2.406002742 0.2810752826
2.430553790 0.2836835356
2.455104839 0.2860295182
2.479655887 0.2880803155
2.504206935 0.2897988224
2.528757984 0.2911431373
2.553309032 0.2920658638
2.577860081 0.2925133057
2.602411129 0.2924245403
2.626962177 0.2917303493
2.651513226 0.2903519880
2.676064274 0.2881997666
2.700615323 0.2851714154
2.725166371 0.2811502027
2.749717419 0.2760027663
2.774268468 0.2695766171
2.798819516 0.2616972654
2.823370565 0.2521649151
2.847921613 0.2407506595
2.850000000 0.2396898719
2.853598704 0.2378163396
2.857197407 0.2358953878
2.860796111 0.2339260959
2.864394815 0.2319075248
2.867993519 0.2298387163
2.871592222 0.2277186928
2.872472661 0.2271921086
2.875190926 0.2255464568
2.878789630 0.2233209905
2.882388333 0.2210412553
2.885987037 0.2187061916
2.889585741 0.2163147184
2.893184444 0.2138657323
2.896783148 0.2113581077
2.897023710 0.2111883622
2.900381852 0.2087906961
2.903980556 0.2061623254
2.907579259 0.2034717999
2.911177963 0.2007178992
2.914776667 0.1978993783
2.918375370 0.1950149667
2.921574758 0.1923942353
2.921974074 0.1920633679
2.925572778 0.1890432591
2.929171481 0.1859532903
2.932770185 0.1827920842
2.936368889 0.1795582353
2.939967593 0.1762503093
2.943566296 0.1728668426
2.946125806 0.1704136260
2.947165000 0.1694063418
2.950763704 0.1658672830
2.954362407 0.1622481112
2.957961111 0.1585472394
2.961559815 0.1547630484
2.965158519 0.1508938858
2.968757222 0.1469380654
2.970676855 0.1447919041
2.972355926 0.1428938667
2.975954630 0.1387595338
2.979553333 0.1345332750
2.983152037 0.1302132620
2.986750741 0.1257976290
2.990349444 0.1212844721
2.993948148 0.1166718484
2.995227903 0.1150071783
2.997546852 0.1119577755
3.001145556 0.1071402302
3.004744259 0.1022171480
3.008342963 0.0971864220
3.011941667 0.0920459026
3.015540370 0.0867933959
3.019139074 0.0814266632
3.019778952 0.0804602826
3.022737778 0.0759434200
3.026336481 0.0703413352
3.029935185 0.0646180298
3.033533889 0.0587710763
3.037132593 0.0527979976
3.040731296 0.0466962657
3.044330000 0.0404633012
}\lowtab
\pgfplotstableread{
x y
3.044330000 0.0884619227
3.048138704 0.0880303459
3.051947407 0.0876030138
3.055756111 0.0871798611
3.059564815 0.0867608240
3.063373519 0.0863458399
3.067182222 0.0859348475
3.070990926 0.0855277866
3.074799630 0.0851245983
3.078608333 0.0847252246
3.078744375 0.0847110294
3.082417037 0.0843296090
3.086225741 0.0839376959
3.090034444 0.0835494306
3.093843148 0.0831647597
3.097651852 0.0827836308
3.101460556 0.0824059924
3.105269259 0.0820317940
3.109077963 0.0816609861
3.112886667 0.0812935202
3.113158750 0.0812673961
3.116695370 0.0809293486
3.120504074 0.0805684245
3.124312778 0.0802107020
3.128121481 0.0798561360
3.131930185 0.0795046825
3.135738889 0.0791562979
3.139547593 0.0788109398
3.143356296 0.0784685663
3.147165000 0.0781291363
3.147573125 0.0780929373
3.150973704 0.0777926096
3.154782407 0.0774589467
3.158591111 0.0771281087
3.162399815 0.0768000574
3.166208519 0.0764747555
3.170017222 0.0761521661
3.173825926 0.0758322532
3.177634630 0.0755149811
3.181443333 0.0752003152
3.181987500 0.0751555682
3.185252037 0.0748882212
3.189060741 0.0745786654
3.192869444 0.0742716147
3.196678148 0.0739670369
3.200486852 0.0736648999
3.204295556 0.0733651723
3.208104259 0.0730678235
3.211912963 0.0727728232
3.215721667 0.0724801415
3.216401875 0.0724281123
3.219530370 0.0721897493
3.223339074 0.0719016178
3.227147778 0.0716157187
3.230956481 0.0713320243
3.234765185 0.0710505074
3.238573889 0.0707711409
3.242382593 0.0704938986
3.246191296 0.0702187545
3.250000000 0.0699456830
3.250816250 0.0698874278
3.285230625 0.0675137062
3.319645000 0.0652899058
3.354059375 0.0632012933
3.388473750 0.0612350699
3.422888125 0.0593800658
3.457302500 0.0576264890
3.491716875 0.0559657188
3.526131250 0.0543901336
3.560545625 0.0528929688
3.594960000 0.0514681970
3.629374375 0.0501104284
3.663788750 0.0488148263
3.698203125 0.0475770358
3.732617500 0.0463931236
3.767031875 0.0452595261
3.801446250 0.0441730057
3.835860625 0.0431306123
3.870275000 0.0421296514
3.904689375 0.0411676554
3.939103750 0.0402423592
3.973518125 0.0393516793
4.007932500 0.0384936944
4.042346875 0.0376666299
4.076761250 0.0368688431
4.111175625 0.0360988108
4.145590000 0.0353551180
4.180004375 0.0346364480
4.214418750 0.0339415738
4.248833125 0.0332693502
4.283247500 0.0326187065
4.317661875 0.0319886408
4.352076250 0.0313782139
4.386490625 0.0307865443
4.420905000 0.0302128041
4.455319375 0.0296562142
4.489733750 0.0291160410
4.524148125 0.0285915931
4.558562500 0.0280822179
4.592976875 0.0275872989
4.627391250 0.0271062534
4.661805625 0.0266385298
4.696220000 0.0261836056
4.730634375 0.0257409858
4.765048750 0.0253102005
4.799463125 0.0248908035
4.833877500 0.0244823712
4.868291875 0.0240845003
4.902706250 0.0236968074
4.937120625 0.0233189274
4.971535000 0.0229505124
5.005949375 0.0225912305
5.040363750 0.0222407654
5.074778125 0.0218988149
5.109192500 0.0215650905
5.143606875 0.0212393164
5.178021250 0.0209212291
5.212435625 0.0206105761
5.246850000 0.0203071162
5.281264375 0.0200106180
5.315678750 0.0197208600
5.350093125 0.0194376298
5.384507500 0.0191607238
5.418921875 0.0188899465
5.453336250 0.0186251103
5.487750625 0.0183660351
5.522165000 0.0181125479
5.556579375 0.0178644823
5.590993750 0.0176216784
5.625408125 0.0173839823
5.659822500 0.0171512461
5.694236875 0.0169233274
5.728651250 0.0167000888
5.763065625 0.0164813984
5.797480000 0.0162671287
5.831894375 0.0160571570
5.866308750 0.0158513651
5.900723125 0.0156496386
5.935137500 0.0154518675
5.969551875 0.0152579455
6.003966250 0.0150677699
6.038380625 0.0148812417
6.072795000 0.0146982651
6.107209375 0.0145187475
6.141623750 0.0143425996
6.176038125 0.0141697348
6.210452500 0.0140000696
6.244866875 0.0138335231
6.279281250 0.0136700169
6.313695625 0.0135094754
6.348110000 0.0133518252
6.382524375 0.0131969953
6.416938750 0.0130449168
6.451353125 0.0128955232
6.485767500 0.0127487499
6.520181875 0.0126045342
6.554596250 0.0124628155
6.589010625 0.0123235350
6.623425000 0.0121866355
6.657839375 0.0120520617
6.692253750 0.0119197599
6.726668125 0.0117896779
6.761082500 0.0116617651
6.795496875 0.0115359723
6.829911250 0.0114122518
6.864325625 0.0112905573
6.898740000 0.0111708437
6.933154375 0.0110530672
6.967568750 0.0109371853
7.001983125 0.0108231567
7.036397500 0.0107109411
7.070811875 0.0106004995
7.105226250 0.0104917939
7.139640625 0.0103847872
7.174055000 0.0102794435
7.208469375 0.0101757277
7.242883750 0.0100736059
7.277298125 0.0099730447
7.311712500 0.0098740120
7.346126875 0.0097764763
7.380541250 0.0096804069
7.414955625 0.0095857740
7.449370000 0.0094925485
7.483784375 0.0094007023
7.518198750 0.0093102075
7.552613125 0.0092210374
7.587027500 0.0091331658
7.621441875 0.0090465671
7.655856250 0.0089612163
7.690270625 0.0088770892
7.724685000 0.0087941620
7.759099375 0.0087124117
7.793513750 0.0086318157
7.827928125 0.0085523520
7.862342500 0.0084739990
7.896756875 0.0083967360
7.931171250 0.0083205422
7.965585625 0.0082453979
8.000000000 0.0081712835
}\hightab
\pgfplotstableread{
x y
0.000000000 0.0000000000
0.024551048 0.0000376715
0.049102097 0.0001506784
0.073653145 0.0003389980
0.098204194 0.0006025925
0.122755242 0.0009414088
0.147306290 0.0013553789
0.171857339 0.0018444194
0.196408387 0.0024084318
0.220959435 0.0030473025
0.245510484 0.0037609027
0.270061532 0.0045490882
0.294612581 0.0054116998
0.319163629 0.0063485630
0.343714677 0.0073594878
0.368265726 0.0084442692
0.392816774 0.0096026864
0.417367823 0.0108345036
0.441918871 0.0121394693
0.466469919 0.0135173165
0.491020968 0.0149677624
0.515572016 0.0164905087
0.540123065 0.0180852413
0.564674113 0.0197516300
0.589225161 0.0214893285
0.613776210 0.0232979745
0.638327258 0.0251771892
0.662878306 0.0271265772
0.687429355 0.0291457264
0.711980403 0.0312342076
0.736531452 0.0333915744
0.761082500 0.0356173629
0.785633548 0.0379110914
0.810184597 0.0402722598
0.834735645 0.0427003495
0.859286694 0.0451948230
0.883837742 0.0477551232
0.908388790 0.0503806732
0.932939839 0.0530708754
0.957490887 0.0558251111
0.982041935 0.0586427400
1.006592984 0.0615230989
1.031144032 0.0644655017
1.055695081 0.0674692379
1.080246129 0.0705335719
1.104797177 0.0736577420
1.129348226 0.0768409593
1.153899274 0.0800824062
1.178450323 0.0833812357
1.203001371 0.0867365691
1.227552419 0.0901474955
1.252103468 0.0936130689
1.276654516 0.0971323075
1.301205565 0.1007041907
1.325756613 0.1043276579
1.350307661 0.1080016051
1.374858710 0.1117248832
1.399409758 0.1154962947
1.423960806 0.1193145906
1.448511855 0.1231784673
1.473062903 0.1270865627
1.497613952 0.1310374523
1.522165000 0.1350296445
1.546716048 0.1390615756
1.571267097 0.1431316045
1.595818145 0.1472380059
1.620369194 0.1513789639
1.644920242 0.1555525631
1.669471290 0.1597567799
1.694022339 0.1639894717
1.718573387 0.1682483645
1.743124435 0.1725310384
1.767675484 0.1768349116
1.792226532 0.1811572206
1.816777581 0.1854949988
1.841328629 0.1898450506
1.865879677 0.1942039230
1.890430726 0.1985678728
1.914981774 0.2029328313
1.939532823 0.2072943642
1.964083871 0.2116476302
1.988634919 0.2159873362
2.013185968 0.2203076927
2.037737016 0.2246023698
2.062288065 0.2288644550
2.086839113 0.2330864162
2.111390161 0.2372600708
2.135941210 0.2413765625
2.160492258 0.2454263449
2.185043306 0.2493991723
2.209594355 0.2532840903
2.234145403 0.2570694196
2.258696452 0.2607427167
2.283247500 0.2642906925
2.307798548 0.2676990582
2.332349597 0.2709522627
2.356900645 0.2740330746
2.381451694 0.2769219589
2.406002742 0.2795961936
2.430553790 0.2820286767
2.455104839 0.2841863895
2.479655887 0.2860285108
2.504206935 0.2875042242
2.528757984 0.2885503350
2.553309032 0.2890889050
2.577860081 0.2890252410
2.602411129 0.2882467083
2.626962177 0.2866229910
2.651513226 0.2840085425
2.676064274 0.2802480379
2.700615323 0.2751855808
2.725166371 0.2686781679
2.749717419 0.2606133734
2.774268468 0.2509302999
2.798819516 0.2396414831
2.823370565 0.2268516821
2.847921613 0.2127675436
2.850000000 0.2115248435
2.853598704 0.2093568242
2.857197407 0.2071691049
2.860796111 0.2049628297
2.864394815 0.2027391656
2.867993519 0.2004992986
2.871592222 0.1982444297
2.872472661 0.1976906196
2.875190926 0.1959757701
2.878789630 0.1936945365
2.882388333 0.1914019464
2.885987037 0.1890992126
2.889585741 0.1867875380
2.893184444 0.1844681100
2.896783148 0.1821420947
2.897023710 0.1819864015
2.900381852 0.1798106317
2.903980556 0.1774748277
2.907579259 0.1751357515
2.911177963 0.1727944284
2.914776667 0.1704518346
2.918375370 0.1681088930
2.921574758 0.1660263352
2.921974074 0.1657664683
2.925572778 0.1634253635
2.929171481 0.1610863169
2.932770185 0.1587500001
2.936368889 0.1564170169
2.939967593 0.1540879041
2.943566296 0.1517631333
2.946125806 0.1501125542
2.947165000 0.1494431151
2.950763704 0.1471282050
2.954362407 0.1448187127
2.957961111 0.1425149130
2.961559815 0.1402170613
2.965158519 0.1379254127
2.968757222 0.1356402447
2.970676855 0.1344240437
2.972355926 0.1333618861
2.975954630 0.1310907508
2.979553333 0.1288273784
2.983152037 0.1265724823
2.986750741 0.1243270062
2.990349444 0.1220921905
2.993948148 0.1198696494
2.995227903 0.1190826151
2.997546852 0.1176614619
3.001145556 0.1154702774
3.004744259 0.1132994393
3.008342963 0.1111531316
3.011941667 0.1090365514
3.015540370 0.1069561175
3.019139074 0.1049197260
3.019778952 0.1045629566
3.022737778 0.1029370729
3.026336481 0.1010200806
3.029935185 0.0991834994
3.033533889 0.0974458492
3.037132593 0.0958311466
3.040731296 0.0943730781
3.044330000 0.0931363849
3.048138704 0.0923141452
3.051947407 0.0915903241
3.055756111 0.0909149225
3.059564815 0.0902739642
3.063373519 0.0896601581
3.067182222 0.0890689279
3.070990926 0.0884970998
3.074799630 0.0879423279
3.078608333 0.0874027998
3.078744375 0.0873837915
3.082417037 0.0868770681
3.086225741 0.0863639478
3.090034444 0.0858624489
3.093843148 0.0853717304
3.097651852 0.0848910685
3.101460556 0.0844198327
3.105269259 0.0839574686
3.109077963 0.0835034843
3.112886667 0.0830574406
3.113158750 0.0830258696
3.116695370 0.0826189421
3.120504074 0.0821876313
3.124312778 0.0817631829
3.128121481 0.0813453000
3.131930185 0.0809337098
3.135738889 0.0805281612
3.139547593 0.0801284221
3.143356296 0.0797342773
3.147165000 0.0793455266
3.147573125 0.0793041818
3.150973704 0.0789619833
3.154782407 0.0785834728
3.158591111 0.0782098315
3.162399815 0.0778409057
3.166208519 0.0774765509
3.170017222 0.0771166307
3.173825926 0.0767610162
3.177634630 0.0764095856
3.181443333 0.0760622234
3.181987500 0.0760129199
3.185252037 0.0757188200
3.189060741 0.0753792710
3.192869444 0.0750434774
3.196678148 0.0747113446
3.200486852 0.0743827825
3.204295556 0.0740577049
3.208104259 0.0737360295
3.211912963 0.0734176774
3.215721667 0.0731025732
3.216401875 0.0730466340
3.219530370 0.0727906444
3.223339074 0.0724818214
3.227147778 0.0721760374
3.230956481 0.0718732283
3.234765185 0.0715733323
3.238573889 0.0712762897
3.242382593 0.0709820434
3.246191296 0.0706905379
3.250000000 0.0704017199
3.250816250 0.0703401675
3.285230625 0.0678489844
3.319645000 0.0655406251
3.354059375 0.0633903509
3.388473750 0.0613786764
3.422888125 0.0594898598
3.457302500 0.0577109257
3.491716875 0.0560310026
3.526131250 0.0544408579
3.560545625 0.0529325606
3.594960000 0.0514992312
3.629374375 0.0501348517
3.663788750 0.0488341192
3.698203125 0.0475923302
3.732617500 0.0464052891
3.767031875 0.0452692340
3.801446250 0.0441807761
3.835860625 0.0431368502
3.870275000 0.0421346731
3.904689375 0.0411717090
3.939103750 0.0402456399
3.973518125 0.0393543410
4.007932500 0.0384958592
4.042346875 0.0376683947
4.076761250 0.0368702851
4.111175625 0.0360999917
4.145590000 0.0353560870
4.180004375 0.0346372449
4.214418750 0.0339422305
4.248833125 0.0332698923
4.283247500 0.0326191550
4.317661875 0.0319890125
4.352076250 0.0313785225
4.386490625 0.0307868010
4.420905000 0.0302130179
4.455319375 0.0296563926
4.489733750 0.0291161902
4.524148125 0.0285917180
4.558562500 0.0280823227
4.592976875 0.0275873869
4.627391250 0.0271063274
4.661805625 0.0266385921
4.696220000 0.0261836583
4.730634375 0.0257410303
4.765048750 0.0253102381
4.799463125 0.0248908354
4.833877500 0.0244823982
4.868291875 0.0240845233
4.902706250 0.0236968270
4.937120625 0.0233189441
4.971535000 0.0229505266
5.005949375 0.0225912426
5.040363750 0.0222407757
5.074778125 0.0218988237
5.109192500 0.0215650981
5.143606875 0.0212393230
5.178021250 0.0209212347
5.212435625 0.0206105810
5.246850000 0.0203071203
5.281264375 0.0200106216
5.315678750 0.0197208631
5.350093125 0.0194376325
5.384507500 0.0191607261
5.418921875 0.0188899485
5.453336250 0.0186251120
5.487750625 0.0183660366
5.522165000 0.0181125492
5.556579375 0.0178644834
5.590993750 0.0176216793
5.625408125 0.0173839832
5.659822500 0.0171512469
5.694236875 0.0169233280
5.728651250 0.0167000894
5.763065625 0.0164813989
5.797480000 0.0162671291
5.831894375 0.0160571574
5.866308750 0.0158513654
5.900723125 0.0156496389
5.935137500 0.0154518678
5.969551875 0.0152579457
6.003966250 0.0150677701
6.038380625 0.0148812419
6.072795000 0.0146982652
6.107209375 0.0145187476
6.141623750 0.0143425997
6.176038125 0.0141697349
6.210452500 0.0140000697
6.244866875 0.0138335232
6.279281250 0.0136700170
6.313695625 0.0135094755
6.348110000 0.0133518252
6.382524375 0.0131969953
6.416938750 0.0130449168
6.451353125 0.0128955232
6.485767500 0.0127487499
6.520181875 0.0126045342
6.554596250 0.0124628156
6.589010625 0.0123235350
6.623425000 0.0121866355
6.657839375 0.0120520617
6.692253750 0.0119197599
6.726668125 0.0117896779
6.761082500 0.0116617651
6.795496875 0.0115359723
6.829911250 0.0114122518
6.864325625 0.0112905573
6.898740000 0.0111708437
6.933154375 0.0110530672
6.967568750 0.0109371853
7.001983125 0.0108231567
7.036397500 0.0107109411
7.070811875 0.0106004995
7.105226250 0.0104917939
7.139640625 0.0103847872
7.174055000 0.0102794435
7.208469375 0.0101757277
7.242883750 0.0100736059
7.277298125 0.0099730447
7.311712500 0.0098740120
7.346126875 0.0097764763
7.380541250 0.0096804069
7.414955625 0.0095857740
7.449370000 0.0094925485
7.483784375 0.0094007023
7.518198750 0.0093102075
7.552613125 0.0092210374
7.587027500 0.0091331658
7.621441875 0.0090465671
7.655856250 0.0089612163
7.690270625 0.0088770892
7.724685000 0.0087941620
7.759099375 0.0087124117
7.793513750 0.0086318157
7.827928125 0.0085523520
7.862342500 0.0084739990
7.896756875 0.0083967360
7.931171250 0.0083205422
7.965585625 0.0082453979
8.000000000 0.0081712835
}\gluetab
\pgfplotstableread{
x y
3.044330000 0.0931024238
3.048138704 0.0922847893
3.051947407 0.0915639949
3.055756111 0.0908909833
3.059564815 0.0902520141
3.063373519 0.0896399113
3.067182222 0.0890501669
3.070990926 0.0884796519
3.074799630 0.0879260521
3.078608333 0.0873875783
3.078744375 0.0873686057
3.082417037 0.0868628011
3.086225741 0.0863505496
3.090034444 0.0858498449
3.093843148 0.0853598553
3.097651852 0.0848798646
3.101460556 0.0844092487
3.105269259 0.0839474586
3.109077963 0.0834940073
3.112886667 0.0830484592
3.113158750 0.0830169223
3.116695370 0.0826104227
3.120504074 0.0821795432
3.124312778 0.0817554983
3.128121481 0.0813379932
3.131930185 0.0809267574
3.135738889 0.0805215417
3.139547593 0.0801221156
3.143356296 0.0797282655
3.147165000 0.0793397924
3.147573125 0.0792984763
3.150973704 0.0789565109
3.154782407 0.0785782477
3.158591111 0.0782048400
3.162399815 0.0778361352
3.166208519 0.0774719896
3.170017222 0.0771122675
3.173825926 0.0767568409
3.177634630 0.0764055885
3.181443333 0.0760583954
3.181987500 0.0760091153
3.185252037 0.0757151525
3.189060741 0.0753757562
3.192869444 0.0750401077
3.196678148 0.0747081130
3.200486852 0.0743796823
3.204295556 0.0740547299
3.208104259 0.0737331738
3.211912963 0.0734149355
3.215721667 0.0730999397
3.216401875 0.0730440193
3.219530370 0.0727881143
3.223339074 0.0724793900
3.227147778 0.0721737004
3.230956481 0.0718709814
3.234765185 0.0715711714
3.238573889 0.0712742112
3.242382593 0.0709800435
3.246191296 0.0706886133
3.250000000 0.0703998674
3.250816250 0.0703383300
3.285230625 0.0678476704
3.319645000 0.0655396718
3.354059375 0.0633896509
3.388473750 0.0613781570
3.422888125 0.0594894708
3.457302500 0.0577106318
3.491716875 0.0560307789
3.526131250 0.0544406863
3.560545625 0.0529324280
3.594960000 0.0514991280
3.629374375 0.0501347709
3.663788750 0.0488340554
3.698203125 0.0475922795
3.732617500 0.0464052485
3.767031875 0.0452692012
3.801446250 0.0441807494
3.835860625 0.0431368283
3.870275000 0.0421346549
3.904689375 0.0411716938
3.939103750 0.0402456270
3.973518125 0.0393543300
4.007932500 0.0384958498
4.042346875 0.0376683865
4.076761250 0.0368702779
4.111175625 0.0360999852
4.145590000 0.0353560812
4.180004375 0.0346372396
4.214418750 0.0339422257
4.248833125 0.0332698879
4.283247500 0.0326191509
4.317661875 0.0319890087
4.352076250 0.0313785189
4.386490625 0.0307867976
4.420905000 0.0302130148
4.455319375 0.0296563896
4.489733750 0.0291161874
4.524148125 0.0285917153
4.558562500 0.0280823201
4.592976875 0.0275873845
4.627391250 0.0271063251
4.661805625 0.0266385899
4.696220000 0.0261836561
4.730634375 0.0257410282
4.765048750 0.0253102361
4.799463125 0.0248908335
4.833877500 0.0244823964
4.868291875 0.0240845215
4.902706250 0.0236968253
4.937120625 0.0233189425
4.971535000 0.0229505250
5.005949375 0.0225912411
5.040363750 0.0222407743
5.074778125 0.0218988224
5.109192500 0.0215650967
5.143606875 0.0212393217
5.178021250 0.0209212334
5.212435625 0.0206105798
5.246850000 0.0203071192
5.281264375 0.0200106205
5.315678750 0.0197208620
5.350093125 0.0194376315
5.384507500 0.0191607251
5.418921875 0.0188899475
5.453336250 0.0186251111
5.487750625 0.0183660358
5.522165000 0.0181125484
5.556579375 0.0178644826
5.590993750 0.0176216786
5.625408125 0.0173839824
5.659822500 0.0171512462
5.694236875 0.0169233273
5.728651250 0.0167000887
5.763065625 0.0164813982
5.797480000 0.0162671285
5.831894375 0.0160571568
5.866308750 0.0158513648
5.900723125 0.0156496383
5.935137500 0.0154518672
5.969551875 0.0152579452
6.003966250 0.0150677696
6.038380625 0.0148812414
6.072795000 0.0146982648
6.107209375 0.0145187472
6.141623750 0.0143425993
6.176038125 0.0141697345
6.210452500 0.0140000693
6.244866875 0.0138335228
6.279281250 0.0136700166
6.313695625 0.0135094751
6.348110000 0.0133518249
6.382524375 0.0131969950
6.416938750 0.0130449165
6.451353125 0.0128955229
6.485767500 0.0127487496
6.520181875 0.0126045339
6.554596250 0.0124628153
6.589010625 0.0123235347
6.623425000 0.0121866353
6.657839375 0.0120520615
6.692253750 0.0119197597
6.726668125 0.0117896777
6.761082500 0.0116617649
6.795496875 0.0115359721
6.829911250 0.0114122516
6.864325625 0.0112905571
6.898740000 0.0111708435
6.933154375 0.0110530670
6.967568750 0.0109371851
7.001983125 0.0108231565
7.036397500 0.0107109410
7.070811875 0.0106004994
7.105226250 0.0104917937
7.139640625 0.0103847870
7.174055000 0.0102794433
7.208469375 0.0101757276
7.242883750 0.0100736057
7.277298125 0.0099730446
7.311712500 0.0098740119
7.346126875 0.0097764761
7.380541250 0.0096804067
7.414955625 0.0095857739
7.449370000 0.0094925484
7.483784375 0.0094007021
7.518198750 0.0093102074
7.552613125 0.0092210373
7.587027500 0.0091331657
7.621441875 0.0090465670
7.655856250 0.0089612162
7.690270625 0.0088770891
7.724685000 0.0087941619
7.759099375 0.0087124116
7.793513750 0.0086318156
7.827928125 0.0085523519
7.862342500 0.0084739990
7.896756875 0.0083967359
7.931171250 0.0083205422
7.965585625 0.0082453979
8.000000000 0.0081712835
}\indtab
\pgfplotstableread{
x y e
2.536983333 0.2895481735 0.0000752598
2.670218209 0.2823946168 0.0000739327
2.803458861 0.2385182928 0.0000702073
2.899997256 0.1813949116 0.0000682004
2.913031068 0.1729335511 0.0000685430
2.926109870 0.1643658840 0.0000682713
2.936735226 0.1573272514 0.0000677485
2.939143663 0.1557231158 0.0000671885
2.952172407 0.1470755866 0.0000657335
2.965199398 0.1384483903 0.0000654395
2.978244805 0.1298037470 0.0000651499
2.991280582 0.1211048064 0.0000651064
3.004359451 0.1124624919 0.0000640579
3.017403746 0.1047209577 0.0000642032
3.030433593 0.0988052669 0.0000626967
3.043503057 0.0946497189 0.0000623924
3.044314135 0.0944371390 0.0000625096
3.056532390 0.0916232646 0.0000626756
3.069542221 0.0892100035 0.0000616331
3.069954675 0.0891408192 0.0000616929
3.082587972 0.0871479207 0.0000615893
3.095663737 0.0853131733 0.0000612459
3.108721437 0.0836395997 0.0000608960
3.121729799 0.0821052237 0.0000606515
3.134764071 0.0806531186 0.0000608375
3.147829111 0.0792786317 0.0000609048
3.160894180 0.0779746682 0.0000606962
3.173927528 0.0767311437 0.0000606440
3.186932729 0.0755418529 0.0000603541
3.199988922 0.0743939509 0.0000601030
3.203185495 0.0741217654 0.0000599938
3.336463352 0.0644405717 0.0000595087
3.469682329 0.0570820137 0.0000586235
3.602939985 0.0511605499 0.0000583558
3.736196292 0.0462694367 0.0000581250
3.869466615 0.0421365436 0.0000582981
4.002666523 0.0386052327 0.0000577223
4.135889765 0.0355472697 0.0000576787
4.269193055 0.0328657356 0.0000574643
4.402450134 0.0305043670 0.0000573145
4.535611115 0.0284093281 0.0000572458
4.668900751 0.0265340988 0.0000576059
4.802104015 0.0248538368 0.0000569331
4.935329263 0.0233338664 0.0000569907
5.068556239 0.0219602006 0.0000574555
5.201830008 0.0207069659 0.0000569589
5.335058125 0.0195627330 0.0000565970
5.468409932 0.0185173714 0.0000559177
5.601551679 0.0175472238 0.0000558712
5.734853461 0.0166606145 0.0000554638
5.868053177 0.0158439556 0.0000549615
6.001275469 0.0150830052 0.0000546512
6.134504454 0.0143775378 0.0000539047
6.267759279 0.0137267371 0.0000538530
6.401098009 0.0131131184 0.0000536643
6.534387913 0.0125443449 0.0000535720
6.667636902 0.0120100957 0.0000534232
6.800723961 0.0115144791 0.0000528863
6.933967145 0.0110548918 0.0000531973
7.067339965 0.0106133272 0.0000532080
7.200421071 0.0101988198 0.0000529410
7.333739012 0.0098095147 0.0000530412
7.466897742 0.0094425293 0.0000535952
7.600409591 0.0091011630 0.0000537240
7.733366312 0.0087782185 0.0000538483
7.866837327 0.0084741485 0.0000540539
7.999901327 0.0081790375 0.0000542164
}\qmctab
\pgfplotsset{
 lowcurve/.style={blue!75!black,densely dashed,line width=.85pt},
 highcurve/.style={orange!85!black,dashdotted,line width=.85pt},
 gluecurve/.style={teal!70!black,line width=1.15pt},
 indcurve/.style={black,densely dotted,line width=.9pt},
 qmcpoints/.style={only marks,mark=o,mark size=1.25pt,black,thin,
 error bars/.cd,y dir=both,y explicit},
 critline/.style={gray,densely dotted,thin}}

For the square lattice, the green continuation reduces the RMS entropy deviation from the $L=24$ QMC data from $0.01247$ (truncated series) to $0.00262$ over $2.537\leq x\leq3.8$ ($0.00020$ on the disordered side). This agreement demonstrates the predictive power of the series beyond the direct expansions: unlike the QMC-constrained red curve, the green and purple curves are selected by coefficient holdouts, without QMC fitting (selection: \smsec{supp:selection}{V C} and \smsec{supp:tricont}{V E}; comparison: \smsec{supp:fss}{VI B}).

\pgfplotstableread{
n g lo hi
5 0.8735799108 0.0026918860 0.0000872034
6 0.8677879751 0.0017402181 0.0043210819
7 0.8605471321 0.0008334642 0.0008334642
8 0.8371885057 0.1041675564 0.0177580905
9 0.8011726830 0.0507983446 0.0479927792
10 0.7948553418 0.0062309966 0.0491171183
}\padeSummary
\pgfplotstableread{
n g lo hi
7 0.7736809401 0.0000000000 0.0000000000
8 0.7435534302 0.0188138918 0.0188138918
9 0.7301420343 0.0045365907 0.0250602462
10 0.7262673992 0.0011127266 0.0237550044
}\corrSummary
\pgfplotstableread{
t y
-0.065 1.582246114
-0.06342258692 1.622069379
-0.06188345434 1.662797808
-0.06038167326 1.704449564
-0.05891633724 1.747043137
-0.05748656184 1.790597356
-0.05609148408 1.835131391
-0.05473026192 1.880664764
-0.05340207375 1.92721735
-0.05210611792 1.974809387
-0.0508416122 2.023461478
-0.04960779337 2.073194606
-0.04840391672 2.124030131
-0.04722925562 2.175989804
-0.04608310108 2.229095771
-0.04496476129 2.28337058
-0.04387356125 2.33883719
-0.04280884234 2.395518977
-0.04176996191 2.453439742
-0.04075629292 2.512623718
-0.03976722355 2.573095581
-0.0388021568 2.634880452
-0.03786051019 2.698003912
-0.03694171536 2.762492006
-0.03604521775 2.828371252
-0.03517047624 2.895668651
-0.03431696287 2.964411696
-0.03348416247 3.034628379
-0.03267157238 3.106347201
-0.03187870214 3.179597182
-0.0311050732 3.254407871
-0.03035021859 3.330809352
-0.02961368272 3.408832261
-0.02889502102 3.488507788
-0.02819379973 3.569867693
-0.0275095956 3.652944312
-0.02684199566 3.737770573
-0.02619059697 3.824380002
-0.02555500635 3.912806736
-0.02493484018 4.003085533
-0.02432972413 4.095251788
-0.02373929298 4.189341538
-0.02316319035 4.285391477
-0.02260106851 4.383438971
-0.02205258819 4.483522063
-0.02151741832 4.585679494
-0.02099523591 4.689950711
-0.02048572576 4.796375878
-0.01998858035 4.904995896
-0.01950349961 5.01585241
-0.01903019076 5.128987826
-0.01856836812 5.244445324
-0.01811775294 5.362268874
-0.01767807324 5.482503247
-0.01724906364 5.605194035
-0.0168304652 5.730387659
-0.01642202526 5.858131392
-0.0160234973 5.98847337
-0.01563464078 6.121462608
-0.01525522098 6.257149018
-0.0148850089 6.395583424
-0.01452378109 6.536817582
-0.01417131952 6.680904192
-0.01382741144 6.82789692
-0.0134918493 6.977850412
-0.01316443053 7.130820317
-0.01284495754 7.286863299
-0.01253323747 7.446037063
-0.0122290822 7.608400368
-0.01193230814 7.77401305
-0.01164273615 7.942936041
-0.01136019147 8.115231388
-0.01108450356 8.290962275
-0.010815506 8.470193044
-0.01055303646 8.652989216
-0.01029693649 8.839417513
-0.01004705153 9.029545878
-0.009803230757 9.223443501
-0.009565326997 9.421180839
-0.00933319666 9.622829643
-0.009106699638 9.828462978
-0.008885699221 10.03815525
-0.008670062018 10.25198222
-0.008459657877 10.47002106
-0.0082543598 10.69235034
-0.008054043876 10.91905007
-0.007858589197 11.15020173
-0.007667877791 11.38588831
-0.007481794549 11.62619431
-0.007300227156 11.87120578
-0.007123066021 12.12101034
-0.006950204213 12.37569724
-0.006781537398 12.63535735
-0.00661696377 12.90008322
-0.006456383998 13.16996909
-0.006299701159 13.44511094
-0.006146820682 13.7256065
-0.005997650292 14.01155529
-0.005852099954 14.30305868
-0.005710081815 14.60021989
-0.005571510158 14.90314402
-0.005436301343 15.21193813
-0.005304373761 15.52671121
-0.005175647783 15.84757429
-0.005050045714 16.17464041
-0.004927491743 16.5080247
-0.004807911898 16.8478444
-0.004691234004 17.1942189
-0.004577387637 17.54726979
-0.004466304081 17.90712089
-0.004357916289 18.2738983
-0.004252158841 18.64773043
-0.004148967903 19.02874806
-0.004048281192 19.41708434
-0.003950037935 19.81287491
-0.003854178835 20.21625787
-0.003760646033 20.62737388
-0.003669383076 21.04636616
-0.003580334878 21.47338059
-0.003493447693 21.90856571
-0.003408669076 22.35207279
-0.003325947858 22.80405588
-0.00324523411 23.26467187
-0.003166479114 23.73408054
-0.003089635336 24.21244457
-0.003014656395 24.69992967
-0.002941497034 25.19670457
-0.002870113098 25.70294112
-0.002800461499 26.21881429
-0.002732500197 26.74450232
-0.002666188174 27.28018669
-0.002601485403 27.82605221
-0.002538352832 28.3822871
-0.002476752356 28.94908305
-0.002416646794 29.52663525
-0.002357999867 30.11514249
-0.002300776177 30.7148072
-0.002244941186 31.32583555
-0.002190461192 31.94843749
-0.002137303313 32.58282682
-0.002085435464 33.22922128
-0.002034826338 33.88784259
-0.001985445389 34.55891659
-0.001937262812 35.24267322
-0.001890249524 35.93934667
-0.00184437715 36.64917544
-0.001799618002 37.37240239
-0.001755945064 38.10927486
-0.001713331976 38.86004474
-0.001671753018 39.62496853
-0.001631183094 40.40430746
-0.001591597717 41.19832755
-0.001552972993 42.00729971
-0.001515285609 42.83149983
-0.00147851282 43.67120888
-0.001442632428 44.52671297
-0.001407622778 45.39830348
-0.001373462738 46.28627716
-0.001340131691 47.19093618
-0.001307609518 48.11258829
-0.001275876589 49.05154687
-0.001244913752 50.00813109
-0.001214702318 50.98266595
-0.001185224051 51.97548245
-0.00115646116 52.98691765
-0.001128396284 54.01731483
-0.001101012483 55.06702354
-0.001074293229 56.13639978
-0.001048222396 57.22580609
-0.001022784246 58.33561166
-0.0009979634269 59.46619246
-0.0009737449568 60.61793138
-0.0009501142179 61.79121834
-0.0009270569472 62.98645042
-0.000904559228 64.20403201
-0.0008826074809 65.4443749
-0.0008611884566 66.70789847
-0.0008402892268 67.9950298
-0.0008198971774 69.30620381
-0.0008 70.64186341
}\jhighcurvtab
\pgfplotstableread{
t y
0.03998291935 -4.067984101
0.04036027164 -4.225574938
0.04073762393 -4.382032995
0.04111497623 -4.537376269
0.04149232852 -4.69162216
0.04186968081 -4.844787497
0.0422470331 -4.996888565
0.0426243854 -5.147941128
0.04300173769 -5.297960451
0.04337908998 -5.44696132
0.04375644228 -5.594958068
0.04413379457 -5.741964589
0.04451114686 -5.887994356
0.04488849915 -6.033060444
0.04526585145 -6.17717554
0.04564320374 -6.320351964
0.04602055603 -6.462601679
0.04639790833 -6.603936311
0.04677526062 -6.744367157
0.04715261291 -6.883905203
0.04752996521 -7.022561131
0.0479073175 -7.160345335
0.04828466979 -7.29726793
0.04866202208 -7.433338764
0.04903937438 -7.568567427
0.04941672667 -7.702963261
0.04979407896 -7.836535369
0.05017143126 -7.969292626
0.05054878355 -8.101243683
0.05092613584 -8.23239698
0.05130348813 -8.362760751
0.05168084043 -8.492343031
0.05205819272 -8.621151664
0.05243554501 -8.74919431
0.05281289731 -8.876478452
0.0531902496 -9.0030114
0.05356760189 -9.128800298
0.05394495419 -9.253852132
0.05432230648 -9.378173731
0.05469965877 -9.501771776
0.05507701106 -9.624652802
0.05545436336 -9.746823207
0.05583171565 -9.868289252
0.05620906794 -9.989057067
0.05658642024 -10.10913266
0.05696377253 -10.2285219
0.05734112482 -10.34723057
0.05771847711 -10.46526431
0.05809582941 -10.58262866
0.0584731817 -10.69932905
0.05885053399 -10.8153708
0.05922788629 -10.93075914
0.05960523858 -11.0454992
0.05998259087 -11.15959602
0.06035994317 -11.27305452
0.06073729546 -11.38587957
0.06111464775 -11.49807593
0.06149200004 -11.60964827
0.06186935234 -11.7206012
0.06224670463 -11.83093924
0.06262405692 -11.94066683
0.06300140922 -12.04978834
0.06337876151 -12.15830805
0.0637561138 -12.26623021
0.06413346609 -12.37355895
0.06451081839 -12.48029838
0.06488817068 -12.58645252
0.06526552297 -12.69202532
0.06564287527 -12.79702069
0.06602022756 -12.90144246
0.06639757985 -13.00529443
0.06677493215 -13.1085803
0.06715228444 -13.21130376
0.06752963673 -13.31346843
0.06790698902 -13.41507785
0.06828434132 -13.51613555
0.06866169361 -13.616645
0.0690390459 -13.7166096
0.0694163982 -13.81603272
0.06979375049 -13.91491769
0.07017110278 -14.01326778
0.07054845507 -14.11108623
0.07092580737 -14.20837622
0.07130315966 -14.30514092
0.07168051195 -14.40138342
0.07205786425 -14.49710679
0.07243521654 -14.59231406
0.07281256883 -14.68700824
0.07318992113 -14.78119226
0.07356727342 -14.87486906
0.07394462571 -14.96804151
0.074321978 -15.06071247
0.0746993303 -15.15288475
0.07507668259 -15.24456113
0.07545403488 -15.33574438
0.07583138718 -15.42643719
0.07620873947 -15.51664228
0.07658609176 -15.60636228
0.07696344405 -15.69559985
0.07734079635 -15.78435756
0.07771814864 -15.872638
0.07809550093 -15.96044372
0.07847285323 -16.04777722
0.07885020552 -16.13464101
0.07922755781 -16.22103754
0.07960491011 -16.30696926
0.0799822624 -16.39243858
0.08035961469 -16.4774479
0.08073696698 -16.56199958
0.08111431928 -16.64609597
0.08149167157 -16.72973938
0.08186902386 -16.81293211
0.08224637616 -16.89567645
0.08262372845 -16.97797465
0.08300108074 -17.05982893
0.08337843303 -17.14124152
0.08375578533 -17.2222146
0.08413313762 -17.30275036
0.08451048991 -17.38285093
0.08488784221 -17.46251846
0.0852651945 -17.54175506
0.08564254679 -17.62056283
0.08601989909 -17.69894384
0.08639725138 -17.77690016
0.08677460367 -17.85443382
0.08715195596 -17.93154685
0.08752930826 -18.00824126
0.08790666055 -18.08451905
0.08828401284 -18.16038218
0.08866136514 -18.23583261
0.08903871743 -18.3108723
0.08941606972 -18.38550316
0.08979342201 -18.4597271
0.09017077431 -18.53354603
0.0905481266 -18.60696183
0.09092547889 -18.67997636
0.09130283119 -18.75259148
0.09168018348 -18.82480902
0.09205753577 -18.89663082
0.09243488807 -18.96805867
0.09281224036 -19.03909439
0.09318959265 -19.10973975
0.09356694494 -19.17999653
0.09394429724 -19.24986649
0.09432164953 -19.31935136
0.09469900182 -19.38845289
0.09507635412 -19.4571728
0.09545370641 -19.52551279
0.0958310587 -19.59347456
0.09620841099 -19.66105979
0.09658576329 -19.72827017
0.09696311558 -19.79510735
0.09734046787 -19.86157299
0.09771782017 -19.92766872
0.09809517246 -19.99339617
0.09847252475 -20.05875696
0.09884987705 -20.1237527
0.09922722934 -20.18838498
0.09960458163 -20.2526554
0.09998193392 -20.31656552
}\localcurvtab
\pgfplotstableread{
t y
-0.065 1.584494237
-0.06342258692 1.624472152
-0.06188345434 1.665363605
-0.06038167326 1.707187089
-0.05891633724 1.749961433
-0.05748656184 1.793705812
-0.05609148408 1.838439755
-0.05473026192 1.884183145
-0.05340207375 1.930956233
-0.05210611792 1.978779637
-0.0508416122 2.027674355
-0.04960779337 2.077661766
-0.04840391672 2.128763645
-0.04722925562 2.181002159
-0.04608310108 2.234399885
-0.04496476129 2.288979809
-0.04387356125 2.34476534
-0.04280884234 2.401780312
-0.04176996191 2.460048996
-0.04075629292 2.519596105
-0.03976722355 2.580446803
-0.0388021568 2.642626716
-0.03786051019 2.706161934
-0.03694171536 2.771079026
-0.03604521775 2.837405045
-0.03517047624 2.905167537
-0.03431696287 2.974394553
-0.03348416247 3.045114654
-0.03267157238 3.117356923
-0.03187870214 3.191150973
-0.0311050732 3.266526959
-0.03035021859 3.343515585
-0.02961368272 3.422148117
-0.02889502102 3.50245639
-0.02819379973 3.584472822
-0.0275095956 3.668230422
-0.02684199566 3.753762802
-0.02619059697 3.841104186
-0.02555500635 3.930289426
-0.02493484018 4.021354009
-0.02432972413 4.114334071
-0.02373929298 4.209266406
-0.02316319035 4.306188482
-0.02260106851 4.405138453
-0.02205258819 4.506155166
-0.02151741832 4.609278183
-0.02099523591 4.714547786
-0.02048572576 4.822004994
-0.01998858035 4.931691576
-0.01950349961 5.043650066
-0.01903019076 5.157923773
-0.01856836812 5.2745568
-0.01811775294 5.393594058
-0.01767807324 5.515081277
-0.01724906364 5.639065026
-0.0168304652 5.765592724
-0.01642202526 5.894712659
-0.0160234973 6.026474004
-0.01563464078 6.16092683
-0.01525522098 6.298122126
-0.0148850089 6.438111814
-0.01452378109 6.580948768
-0.01417131952 6.726686829
-0.01382741144 6.875380825
-0.0134918493 7.027086587
-0.01316443053 7.181860972
-0.01284495754 7.339761876
-0.01253323747 7.500848257
-0.0122290822 7.665180153
-0.01193230814 7.832818703
-0.01164273615 8.003826168
-0.01136019147 8.178265947
-0.01108450356 8.356202605
-0.010815506 8.53770189
-0.01055303646 8.722830754
-0.01029693649 8.911657378
-0.01004705153 9.104251195
-0.009803230757 9.30068291
-0.009565326997 9.501024526
-0.00933319666 9.705349365
-0.009106699638 9.913732099
-0.008885699221 10.12624876
-0.008670062018 10.3429768
-0.008459657877 10.56399505
-0.0082543598 10.78938384
-0.008054043876 11.01922492
-0.007858589197 11.25360159
-0.007667877791 11.49259865
-0.007481794549 11.73630247
-0.007300227156 11.98480098
-0.007123066021 12.23818377
-0.006950204213 12.49654204
-0.006781537398 12.75996867
-0.00661696377 13.02855826
-0.006456383998 13.30240713
-0.006299701159 13.58161338
-0.006146820682 13.86627691
-0.005997650292 14.15649946
-0.005852099954 14.45238462
-0.005710081815 14.7540379
-0.005571510158 15.06156675
-0.005436301343 15.37508059
-0.005304373761 15.69469085
-0.005175647783 16.020511
-0.005050045714 16.3526566
-0.004927491743 16.69124533
-0.004807911898 17.03639706
-0.004691234004 17.38823382
-0.004577387637 17.7468799
-0.004466304081 18.11246189
-0.004357916289 18.48510869
-0.004252158841 18.86495157
-0.004148967903 19.25212421
-0.004048281192 19.64676276
-0.003950037935 20.04900585
-0.003854178835 20.45899469
-0.003760646033 20.87687305
-0.003669383076 21.30278737
-0.003580334878 21.73688677
-0.003493447693 22.1793231
-0.003408669076 22.63025104
-0.003325947858 23.08982806
-0.00324523411 23.55821456
-0.003166479114 24.03557388
-0.003089635336 24.52207236
-0.003014656395 25.01787941
-0.002941497034 25.52316753
-0.002870113098 26.03811241
-0.002800461499 26.56289296
-0.002732500197 27.09769139
-0.002666188174 27.64269325
-0.002601485403 28.1980875
-0.002538352832 28.76406658
-0.002476752356 29.34082646
-0.002416646794 29.92856672
-0.002357999867 30.5274906
-0.002300776177 31.13780509
-0.002244941186 31.75972097
-0.002190461192 32.3934529
-0.002137303313 33.03921949
-0.002085435464 33.69724336
-0.002034826338 34.36775123
-0.001985445389 35.05097398
-0.001937262812 35.74714675
-0.001890249524 36.45650899
-0.00184437715 37.17930454
-0.001799618002 37.91578174
-0.001755945064 38.6661935
-0.001713331976 39.43079735
-0.001671753018 40.20985558
-0.001631183094 41.0036353
-0.001591597717 41.81240851
-0.001552972993 42.63645223
-0.001515285609 43.47604856
-0.00147851282 44.33148479
-0.001442632428 45.20305349
-0.001407622778 46.09105261
-0.001373462738 46.99578556
-0.001340131691 47.91756135
-0.001307609518 48.85669465
-0.001275876589 49.81350593
-0.001244913752 50.78832153
-0.001214702318 51.78147382
-0.001185224051 52.79330123
-0.00115646116 53.82414845
-0.001128396284 54.8743665
-0.001101012483 55.94431282
-0.001074293229 57.03435146
-0.001048222396 58.14485314
-0.001022784246 59.27619539
-0.0009979634269 60.42876267
-0.0009737449568 61.60294654
-0.0009501142179 62.79914571
-0.0009270569472 64.01776625
-0.000904559228 65.25922167
-0.0008826074809 66.5239331
-0.0008611884566 67.8123294
-0.0008402892268 69.12484729
-0.0008198971774 70.46193154
-0.0008 71.82403509
}\jointpluscurvtab
\pgfplotstableread{
t y
0.0008 170.2916445
0.0008227102751 168.5936246
0.000846065246 166.9035551
0.0008700832141 165.221075
0.0008947830006 163.5458255
0.0009201839608 161.8774507
0.0009463059994 160.2155974
0.0009731695864 158.5599149
0.001000795773 156.9100555
0.001029206207 155.2656743
0.001058423152 153.6264293
0.001088469503 151.9919815
0.001119368806 150.361995
0.001151145273 148.7361372
0.001183823805 147.1140789
0.00121743001 145.4954944
0.001251990223 143.8800617
0.001287531526 142.2674627
0.00132408177 140.6573832
0.001361669597 139.0495136
0.001400324461 137.4435487
0.001440076653 135.839188
0.001480957324 134.2361362
0.00152299851 132.6341033
0.001566233154 131.032805
0.001610695136 129.4319632
0.001656419298 127.8313058
0.001703441471 126.2305679
0.001751798501 124.6294915
0.001801528284 123.0278264
0.001852669787 121.4253304
0.001905263088 119.8217698
0.001959349399 118.2169203
0.002014971104 116.6105668
0.002072171789 115.0025049
0.002130996278 113.3925404
0.002191490668 111.7804911
0.002253702363 110.1661866
0.002317680114 108.5494693
0.002383474055 106.930195
0.002451135745 105.3082338
0.002520718204 103.6834709
0.002592275959 102.0558071
0.002665865084 100.42516
0.002741543246 98.79146433
0.002819369748 97.15467359
0.002899405576 95.51476031
0.002981713449 93.87171725
0.003066357865 92.22555835
0.003153405153 90.57631967
0.003242923526 88.9240604
0.003334983133 87.26886387
0.003429656114 85.61083862
0.003527016656 83.9501194
0.003627141055 82.28686825
0.003730107769 80.62127557
0.003835997486 78.95356114
0.003944893184 77.28397524
0.004056880196 75.61279969
0.004172046277 73.94034883
0.004290481676 72.26697065
0.0044122792 70.59304769
0.004537534293 68.91899806
0.004666345108 67.24527636
0.004798812585 65.57237454
0.004935040527 63.90082275
0.005075135688 62.23119006
0.005219207847 60.56408518
0.005367369905 58.90015703
0.005519737964 57.24009523
0.005676431424 55.5846305
0.005837573073 53.9345349
0.006003289186 52.29062197
0.006173709622 50.65374669
0.006348967927 49.0248053
0.006529201438 47.40473487
0.006714551389 45.79451279
0.006905163026 44.19515593
0.007101185716 42.60771966
0.007302773068 41.03329653
0.00751008305 39.47301475
0.007723278115 37.92803637
0.007942525329 36.39955515
0.008167996498 34.88879412
0.008399868307 33.39700278
0.008638322458 31.92545395
0.008883545807 30.4754403
0.009135730519 29.04827043
0.009395074211 27.64526458
0.009661780111 26.26774989
0.009936057217 24.91705533
0.01021812046 23.5945061
0.01050819087 22.30141763
0.01080649575 21.03908916
0.01111326886 19.80879684
0.0114287506 18.61178645
0.01175318819 17.44926564
0.01208683586 16.32239577
0.01242995507 15.23228337
0.0127828147 14.17997125
0.01314569125 13.1664292
0.01351886908 12.19254446
0.01390264062 11.25911192
0.01429730662 10.36682406
0.01470317632 9.516260808
0.0151205678 8.707879317
0.01554980812 7.942003714
0.01599123364 7.218814974
0.01644519029 6.538340959
0.01691203378 5.900446776
0.01739212996 5.304825525
0.01788585503 4.750989612
0.01839359589 4.238262705
0.01891575042 3.765772551
0.01945272779 3.332444702
0.02000494879 2.936997433
0.02057284615 2.577937906
0.0211568649 2.253559816
0.02175746267 1.961942662
0.02237511013 1.700952833
0.02301029126 1.468246645
0.02366350382 1.261275554
0.02433525967 1.077293631
0.02502608522 0.9133675153
0.02573652183 0.7663889335
0.02646712619 0.6330899175
0.02721847084 0.5100608182
0.02799114454 0.3937711741
0.02878575278 0.2805934786
0.02960291824 0.1668298314
0.03044328126 0.04874145589
0.03130750038 -0.07741902276
0.03219625281 -0.2153726685
0.03311023501 -0.3687768708
0.03405016319 -0.5411857959
0.03501677391 -0.7360089342
0.03601082462 -0.9564681421
0.03703309429 -1.205553578
0.03808438399 -1.485979059
0.03916551754 -1.800137393
0.04027734213 -2.150056305
0.04142072904 -2.537355636
0.04259657423 -2.963206561
0.04380579913 -3.428293592
0.04504935131 -3.932780173
0.04632820527 -4.476278718
0.04764336313 -5.057825909
0.04899585548 -5.675864104
0.05038674218 -6.328229664
0.05181711315 -7.012148953
0.05328808927 -7.724242706
0.05480082323 -8.460539397
0.05635650045 -9.21649806
0.05795633999 -9.987040977
0.05960159552 -10.76659638
0.06129355631 -11.54915126
0.06303354822 -12.32831402
0.06482293475 -13.09738665
0.0666631181 -13.84944583
0.06855554029 -14.57743197
0.07050168427 -15.27424527
0.07250307507 -15.93284727
0.07456128105 -16.54636653
0.07667791506 -17.10820648
0.07885463574 -17.61215362
0.08109314883 -18.05248382
0.08339520849 -18.42406466
0.08576261865 -18.72245137
0.08819723448 -18.94397416
0.0907009638 -19.08581467
0.09327576861 -19.14606945
0.09592366656 -19.12379848
0.09864673264 -19.01905712
0.1014471007 -18.83291006
0.1043269651 -18.56742633
0.1072885827 -18.22565486
0.1103342743 -17.81158048
0.1134664264 -17.33006075
0.1166874936 -16.78674484
0.12 -16.18797555
}\jointminuscurvtab
\pgfplotstableread{
t y e
-0.06001543828 2.068230951 0.05272837001
-0.04001576676 3.454285411 0.06116700118
-0.02001609523 8.469111312 0.08560908907
-0.01001625947 15.66282228 0.1034368751
-0.005016341587 22.90356059 0.1553761132
-1.642370532e-05 32.69384528 0.1499677248
0.004983494176 45.62772042 0.2160902228
0.009983412058 58.21563756 0.2463130028
0.01498332994 61.01808203 0.2563753681
0.01998324782 47.20608261 0.2644740457
0.0249831657 21.85396468 0.2374080602
0.02998308358 1.507362861 0.2037088472
0.03498300146 -7.923978011 0.2155052442
0.03998291935 -9.71682632 0.2073951778
0.05998259087 -12.46677019 0.1819405164
0.0799822624 -18.72990285 0.4933342945
0.09998193392 -19.51350507 0.150591985
0.1199816055 -16.64893238 0.1497733267
}\curvsixteen
\pgfplotstableread{
t y e
-0.06001543828 1.832310588 0.0747351593
-0.04001576676 2.629563089 0.09248002442
-0.02001609523 6.564811437 0.1219104914
-0.0170161445 8.067584931 0.1221451003
-0.01201622662 12.44456161 0.1717823134
-0.007016308739 21.44194827 0.1801863189
-0.002016390858 41.490359 0.2620269168
-1.642370532e-05 54.96053106 0.2517371311
0.002983527024 81.52801417 0.367969301
0.007983444905 105.749153 0.4376741685
0.01298336279 43.47753065 0.4461029526
0.01798328067 -3.728290861 0.4543562654
0.01998324782 -7.367558216 0.4078168381
0.03998291935 -3.956253131 0.2539307337
0.05998259087 -10.76260688 0.2144676691
0.0799822624 -16.70177854 0.272441022
0.09998193392 -19.6760291 0.2315939079
0.1199816055 -16.94773953 0.1904924813
}\curvtwentyfour
\pgfplotstableread{
t y e
-0.06001543828 1.788331575 0.1376010479
-0.04001576676 2.400444327 0.1454425656
-0.02001609523 5.878392573 0.1224703646
-0.0170161445 6.670273828 0.1635901134
-0.01201622662 10.40976626 0.1480342241
-0.007016308739 20.61905992 0.201126987
-0.002016390858 50.72654644 0.28441891
-1.642370532e-05 80.21623742 0.3926372352
0.002983527024 139.1201518 0.6788471206
0.007983444905 71.45608006 0.804438736
0.01298336279 -7.310633636 0.5382868206
0.01798328067 0.3092023913 0.5443627397
0.01998324782 1.652974803 0.5943565115
0.03998291935 -4.339472428 0.3293335853
0.05998259087 -10.61762003 0.2828558967
0.0799822624 -16.45120534 0.322373291
0.09998193392 -19.81205744 0.3017703637
0.1199816055 -16.88956073 0.2655301785
}\curvthirtytwo

\pgfplotstableread{
t y
-0.065 1.5820245572
-0.06265557851 1.6418805171
-0.06039571567 1.7037782017
-0.05821736162 1.7677790071
-0.05611757649 1.8339460068
-0.05409352645 1.9023439971
-0.0521424799 1.9730395434
-0.05026180374 2.0461010284
-0.04844895986 2.121598701
-0.04670150166 2.199604727
-0.04501707083 2.2801932414
-0.04339339409 2.3634404016
-0.04182828016 2.4494244434
-0.04031961679 2.5382257367
-0.03886536793 2.6299268448
-0.03746357095 2.7246125837
-0.03611233402 2.8223700845
-0.03480983353 2.9232888564
-0.03355431165 3.0274608526
-0.03234407397 3.1349805366
-0.03117748717 3.2459449524
-0.03005297685 3.3604537946
-0.0289690254 3.4786094819
-0.02792416992 3.6005172323
-0.02691700032 3.72628514
-0.02594615734 3.856024255
-0.02501033074 3.9898486648
-0.02410825756 4.1278755782
-0.02323872038 4.2702254116
-0.02240054568 4.4170218778
-0.02159260228 4.5683920772
-0.02081379981 4.7244665913
-0.0200630872 4.8853795793
-0.01933945131 5.0512688772
-0.01864191554 5.2222760994
-0.0179695385 5.3985467432
-0.01732141278 5.580230297
-0.01669666367 5.7674803502
-0.01609444802 5.9604547071
-0.0155139531 6.1593155038
-0.01495439548 6.3642293278
-0.01441502001 6.5753673418
-0.01389509873 6.7929054106
-0.01339392999 7.0170242306
-0.01291083742 7.2479094647
-0.01244516904 7.4857518791
-0.0119962964 7.7307474854
-0.01156361371 7.9830976854
-0.01114653702 8.2430094206
-0.01074450347 8.5106953261
-0.01035697047 8.7863738876
-0.009983415025 9.0702696042
-0.009623332983 9.3626131545
-0.009276238389 9.6636415681
-0.00894166281 9.9735984011
-0.008619154711 10.292733917
-0.008308278842 10.621305274
-0.008008615651 10.959576711
-0.007719760718 11.307819751
-0.007441324212 11.666313397
-0.00717293036 12.03534434
-0.006914216943 12.415207174
-0.006664834808 12.806204614
-0.006424447394 13.208647718
-0.006192730278 13.622856122
-0.005969370741 14.049158274
-0.00575406734 14.487891679
-0.005546529508 14.939403152
-0.005346477154 15.40404907
-0.005153640294 15.882195641
-0.004967758678 16.374219174
-0.004788581444 16.88050636
-0.004615866779 17.401454556
-0.004449381591 17.937472082
-0.004288901193 18.488978524
-0.004134209007 19.056405046
-0.003985096262 19.640194707
-0.003841361719 20.240802794
-0.003702811396 20.858697156
-0.00356925831 21.494358552
-0.00344052222 22.148281011
-0.003316429386 22.820972194
-0.003196812335 23.512953774
-0.003081509634 24.22476182
-0.002970365674 24.956947197
-0.002863230457 25.710075974
-0.002759959395 26.484729843
-0.002660413117 27.281506553
-0.002564457275 28.101020349
-0.002471962372 28.943902431
-0.002382803576 29.810801421
-0.002296860562 30.702383845
-0.002214017343 31.619334625
-0.002134162115 32.562357587
-0.002057187107 33.532175987
-0.001982988435 34.529533041
-0.001911465963 35.55519248
-0.001842523165 36.609939115
-0.001776066997 37.694579421
-0.001712007772 38.809942128
-0.001650259037 39.956878845
-0.001590737456 41.136264682
-0.001533362701 42.348998904
-0.00147805734 43.596005596
-0.001424746734 44.878234349
-0.001373358936 46.196660959
-0.001323824595 47.552288156
-0.001276076859 48.946146344
-0.001230051289 50.379294363
-0.001185685771 51.852820277
-0.00114292043 53.367842177
-0.00110169755 54.925509011
-0.001061961497 56.527001433
-0.001023658646 58.173532681
-0.0009867373021 59.866349473
-0.0009511476385 61.60673293
-0.0009168416237 63.395999526
-0.0008837729591 65.235502065
-0.0008518970157 67.126630676
-0.0008211707747 69.070813852
-0.0007915527684 71.0695195
-0.000763003025 73.124256031
-0.0007354830144 75.236573477
-0.0007089555962 77.408064639
-0.0006833849696 79.640366265
-0.0006587366248 81.935160262
-0.0006349772972 84.294174942
-0.0006120749215 86.719186303
-0.0005899985892 89.212019337
-0.0005687185066 91.774549392
-0.0005482059545 94.40870355
-0.0005284332496 97.116462059
-0.000509373707 99.899859798
-0.0004910016045 102.76098778
-0.0004732921474 105.7019947
-0.0004562214354 108.72508855
-0.0004397664302 111.83253819
-0.0004239049245 115.0266751
-0.000408615512 118.30989506
-0.0003938775584 121.68465994
-0.0003796711736 125.15349953
-0.000365977185 128.71901337
-0.0003527771115 132.38387274
-0.0003400531386 136.15082257
-0.0003277880942 140.02268353
-0.0003159654257 144.00235406
-0.0003045691775 148.09281257
-0.0002935839694 152.29711959
-0.0002829949761 156.6184201
-0.0002727879068 161.05994578
-0.0002629489864 165.62501746
-0.0002534649363 170.31704755
-0.0002443229572 175.13954259
-0.0002355107112 180.09610579
-0.0002270163055 185.19043977
-0.0002188282762 190.42634923
-0.0002109355729 195.80774382
-0.0002033275438 201.33864098
-0.0001959939213 207.02316897
-0.0001889248081 212.86556986
-0.0001821106638 218.87020273
-0.0001755422922 225.04154686
-0.0001692108288 231.38420503
-0.0001631077287 237.90290697
-0.0001572247554 244.60251281
-0.0001515539693 251.48801671
-0.0001460877173 258.56455054
-0.0001408186222 265.83738767
-0.0001357395729 273.31194688
-0.0001308437149 280.99379637
-0.0001261244408 288.88865787
-0.0001215753815 297.00241088
-0.0001171903979 305.34109699
-0.000112963572 313.91092441
-0.0001088891993 322.7182725
-0.0001049617811 331.76969651
-0.0001011760172 341.07193243
-9.752679829e-05 350.63190199
-9.40091995e-05 360.45671773
-9.061847354e-05 370.55368832
-8.735004436e-05 380.93032391
-8.419950096e-05 391.59434171
-8.116259143e-05 402.55367172
-7.823521723e-05 413.81646255
-7.541342762e-05 425.39108746
-7.269341439e-05 437.28615058
-7.007150666e-05 449.51049322
-6.754416595e-05 462.07320047
-6.510798143e-05 474.98360787
-6.275966526e-05 488.25130831
-6.049604822e-05 501.88615918
-5.831407537e-05 515.8982896
-5.621080196e-05 530.29810794
-5.418338947e-05 545.09630949
-5.222910174e-05 560.30388441
-5.03453013e-05 575.93212582
-4.852944582e-05 591.99263816
-4.677908466e-05 608.49734579
-4.509185556e-05 625.45850175
-4.346548148e-05 642.88869691
-4.18977675e-05 660.8008692
-4.038659787e-05 679.2083132
-3.892993313e-05 698.12469
-3.752580741e-05 717.56403726
-3.617232573e-05 737.54077959
-3.486766146e-05 758.06973927
-3.361005385e-05 779.16614712
-3.239780565e-05 800.84565385
-3.122928086e-05 823.12434157
-3.010290244e-05 846.0187357
-2.901715027e-05 869.5458172
-2.797055903e-05 893.7230351
-2.696171626e-05 918.56831943
-2.598926046e-05 944.10009444
-2.505187922e-05 970.33729226
-2.414830747e-05 997.29936687
-2.327732576e-05 1025.0063085
-2.243775864e-05 1053.4786584
-2.162847305e-05 1082.7375239
-2.084837679e-05 1112.8045944
-2.009641706e-05 1143.702157
-1.937157903e-05 1175.4531131
-1.867288447e-05 1208.0809953
-1.799939045e-05 1241.609985
-1.735018802e-05 1276.0649301
-1.672440104e-05 1311.4713633
-1.612118496e-05 1347.8555211
-1.55397257e-05 1385.2443632
-1.497923851e-05 1423.6655924
-1.4438967e-05 1463.1476751
-1.3918182e-05 1503.7198623
-1.34161807e-05 1545.4122112
-1.293228558e-05 1588.2556075
-1.246584361e-05 1632.2817882
-1.201622528e-05 1677.5233652
-1.158282379e-05 1724.013849
-1.116505424e-05 1771.7876738
-1.076235281e-05 1820.8802232
-1.037417602e-05 1871.3278557
-1e-05 1923.167932
}\greenpluscurv
\pgfplotstableread{
t y
1e-05 2345.8540023
1.040082296e-05 2279.9591609
1.081771182e-05 2215.9414391
1.125131055e-05 2153.7471274
1.170228891e-05 2093.3240549
1.217134351e-05 2034.6215456
1.265919891e-05 1977.590375
1.316660866e-05 1922.1827292
1.369435657e-05 1868.3521639
1.424325782e-05 1816.0535654
1.48141603e-05 1765.2431126
1.540794585e-05 1715.8782396
1.60255317e-05 1667.9176001
1.66678718e-05 1621.3210319
1.733595837e-05 1576.0495238
1.803082338e-05 1532.0651819
1.875354018e-05 1489.3311979
1.950522513e-05 1447.8118179
2.028703933e-05 1407.4723121
2.110019045e-05 1368.2789458
2.194593453e-05 1330.1989505
2.282557797e-05 1293.2004963
2.374047954e-05 1257.2526653
2.469205246e-05 1222.3254248
2.568176662e-05 1188.3896029
2.671115079e-05 1155.4168629
2.778179504e-05 1123.3796799
2.889535317e-05 1092.2513175
3.005354526e-05 1062.005805
3.125816036e-05 1032.6179155
3.251105919e-05 1004.0631449
3.381417708e-05 976.31769088
3.516952694e-05 949.35843272
3.657920232e-05 923.16291209
3.804538073e-05 897.70931385
3.957032694e-05 872.9764477
4.115639649e-05 848.94373025
4.280603936e-05 825.59116767
4.452180369e-05 802.89933877
4.63063398e-05 780.8493786
4.816240422e-05 759.42296254
5.009286396e-05 738.60229082
5.210070095e-05 718.37007345
5.418901667e-05 698.70951569
5.636103687e-05 679.60430378
5.862011662e-05 661.03859126
6.096974548e-05 642.9969855
6.341355286e-05 625.46453478
6.595531366e-05 608.42671562
6.859895405e-05 591.86942053
7.134855763e-05 575.77894612
7.420837163e-05 560.14198149
7.718281354e-05 544.94559705
8.027647791e-05 530.17723356
8.349414345e-05 515.82469157
8.684078042e-05 501.87612107
9.032155828e-05 488.32001157
9.39418537e-05 475.14518231
9.770725888e-05 462.34077286
0.0001016235901 449.89623396
0.000105696897 437.80131864
0.0001099334713 426.04607352
0.0001143398572 414.62083046
0.0001189228612 403.51619838
0.0001236895625 392.72305539
0.0001286473241 382.23254102
0.0001338038042 372.0360488
0.0001391669679 362.12521901
0.0001447450995 352.4919316
0.0001505468154 343.12829936
0.0001565810774 334.02666128
0.0001628572065 325.17957609
0.0001693848972 316.57981597
0.0001761742328 308.2203605
0.0001832357005 300.09439069
0.0001905802081 292.19528329
0.0001982191004 284.51660518
0.0002061641771 277.05210796
0.0002144277106 269.79572267
0.0002230224656 262.74155474
0.000231961718 255.88387893
0.0002412592762 249.21713461
0.0002509295019 242.73592102
0.0002609873325 236.43499272
0.000271448304 230.30925522
0.0002823285752 224.35376066
0.0002936449527 218.56370365
0.0003054149166 212.93441724
0.0003176566477 207.46136899
0.0003303890554 202.14015715
0.0003436318073 196.96650697
0.0003574053591 191.93626709
0.0003717309864 187.04540607
0.0003866308178 182.29000898
0.0004021278687 177.66627413
0.0004182460769 173.17050984
0.0004350103399 168.79913138
0.0004524465531 164.54865791
0.0004705816497 160.4157096
0.0004894436427 156.39700474
0.0005090616676 152.48935702
0.000529466028 148.68967282
0.000550688242 144.99494861
0.0005727610911 141.40226845
0.0005957186706 137.9088015
0.0006195964426 134.51179962
0.0006444312906 131.20859513
0.0006702615763 127.99659844
0.0006971271991 124.87329599
0.0007250696578 121.836248
0.0007541321144 118.8830865
0.0007843594609 116.01151327
0.000815798389 113.21929788
0.0008484974614 110.50427584
0.0008825071877 107.86434669
0.000917880102 105.29747223
0.0009546708438 102.80167478
0.0009929362431 100.37503545
0.001032735407 98.015692474
0.001074129814 95.721839629
0.001117183403 93.491724604
0.001161962678 91.323647487
0.00120853681 89.215959243
0.00125697774 87.167060246
0.001307360294 85.175398828
0.001359762296 83.239469873
0.001414264691 81.357813419
0.001470951667 79.5290133
0.001529910787 77.751695801
0.001591233124 76.024528336
0.001655013401 74.346218142
0.001721350137 72.715510982
0.001790345803 71.13118987
0.001862106973 69.592073793
0.001936744496 68.097016438
0.002014373662 66.644904934
0.002095114383 65.234658568
0.002179091378 63.865227521
0.002266434363 62.535591571
0.002357278256 61.244758792
0.002451763381 59.991764239
0.002550035686 58.775668592
0.002652246971 57.59555679
0.002758555119 56.450536611
0.002869124341 55.339737226
0.002984125432 54.262307695
0.003103736031 53.217415416
0.003228140897 52.204244503
0.003357532196 51.221994102
0.003492109795 50.269876624
0.003632081573 49.347115895
0.003777663741 48.452945203
0.003929081177 47.586605239
0.004086567771 46.747341928
0.00425036679 45.934404119
0.004420731249 45.147041142
0.004597924308 44.384500205
0.00478221967 43.646023626
0.004973902014 42.930845887
0.005173267427 42.238190483
0.005380623862 41.567266571
0.00559629162 40.917265381
0.005820603837 40.287356399
0.006053907002 39.676683281
0.006296561494 39.084359504
0.006548942135 38.509463727
0.006811438772 37.951034854
0.007084456876 37.408066787
0.007368418173 36.879502856
0.007663761291 36.364229926
0.007970942439 35.861072173
0.008290436112 35.368784531
0.008622735826 34.886045829
0.008968354874 34.411451616
0.009327827128 33.943506719
0.009701707855 33.480617568
0.01009057458 33.021084326
0.01049502798 32.563092924
0.01091569279 32.104707064
0.01135321882 31.643860322
0.0118082819 31.178348493
0.01228158495 30.705822357
0.01277385907 30.223781085
0.01328586467 29.729566541
0.01381839263 29.220358811
0.01437226553 28.693173312
0.01494833893 28.14485992
0.01554750268 27.572104632
0.01617068228 26.971434331
0.01681884035 26.339225305
0.01749297809 25.671716278
0.01819413681 24.96502675
0.01892339959 24.215181557
0.01968189289 23.418142599
0.02047078834 22.569848747
0.02129130454 21.666264964
0.02214470891 20.703441647
0.02303231968 19.677585163
0.02395550794 18.585140388
0.02491569969 17.42288589
0.02591437814 16.188042077
0.02695308591 14.878392205
0.02803342748 13.492415604
0.02915707161 12.02943179
0.03032575399 10.489753252
0.03154127983 8.8748437341
0.03280552674 7.1874776819
0.03412044757 5.4318952602
0.03548807345 3.6139460826
0.03691051691 1.7412134928
0.03838997517 -0.17688988828
0.03992873352 -2.1290655241
0.04152916883 -4.1021218619
0.04319375326 -6.081027279
0.04492505806 -8.0490326975
0.04672575753 -9.9878717034
0.04859863318 -11.878043209
0.05054657797 -13.69917786
0.05257260087 -15.430484596
0.05467983141 -17.051268195
0.05687152459 -18.541502668
0.05915106587 -19.882439388
0.0615219764 -21.057223554
0.06398791846 -22.051488459
0.06655270114 -22.853894879
0.0692202862 -23.45658301
0.0719947942 -23.855507242
0.07488051084 -24.050629605
0.07788189364 -24.045955738
0.08100357874 -23.84940705
0.08425038816 -23.472533588
0.08762733715 -22.930082886
0.091139642 -22.239449677
0.0947927281 -21.420038945
0.09859223828 -20.492579447
0.1025440416 -19.478426399
0.1066542422 -18.39889034
0.1109291891 -17.274624637
0.1153754856 -16.12509743
0.12 -14.968165783
}\greenminuscurv

\begin{figure}[!t]
\centering
\includegraphics[width=.99\columnwidth]{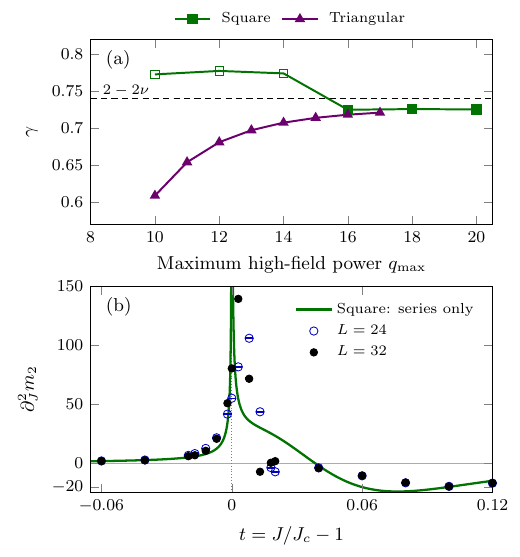}
\caption{Critical singularities. (a) Leading exponents from two-correction fits versus maximum high-field power $q_{\max}$, at fixed $x_c$ and $\deltafit=0.52$. Filled symbols: predictively selected backgrounds; open squares: lower-degree backgrounds (order 10 exactly determined). Dashed line: surface hyperscaling. (b) Square-lattice series-only curvature at fixed $h=3.04438$, with respect to $J$ [Eq.~\eqref{su:chain}], and published QMC~\cite{ding,dingdata} for $L=24,32$.}
\label{fig:critical}
\end{figure}

Figure~\ref{fig:critical}(a) compares the leading exponents extracted independently with confluent ($\deltafit=0.52$) and analytic corrections, selected by coefficient holdouts. Despite their different perturbative structures, the two series yield full-order estimates of $0.725$ and $0.721$, consistent with a common exponent governed by defect hyperscaling (Table~\ref{tab:universality}; individual estimates in \smsec{supp:tritest}{VI E}, Table~\ref{stab:fig2data}). Fixed-location Dlog-Pad\'e estimates near $0.8$ on both lattices illustrate the importance of confluent corrections; free-location approximants locate the triangular transition near $4.77$. The square-lattice fit including confluent corrections predicted the previously unknown $\lambda^{20}$ coefficient from the first nine coefficients to relative accuracy $1.47\times10^{-5}$ (\smsec{supp:highdiag}{VI A}). Beyond the leading exponents, the relative correction amplitudes $-2.93(12)$ and $-2.99(21)$ agree strikingly at the nominal critical fields, despite their microscopic scaling-field factors (\smsec{supp:tritest}{VI E}).

\begin{table}[!t]
\centering
\caption{Critical exponents and relative correction amplitudes of the SRE. Parentheses denote systematic model spread at fixed critical fields; $\widetilde\gamma=\gamma-0.52$. Amplitudes use the theoretical exponents.}
\label{tab:universality}
\setlength{\tabcolsep}{3pt}
\begin{ruledtabular}
\begin{tabular}{lccc}
Quantity & Theory & Square & Triangular\\\hline
$\gamma$ & $2-2\nu$ & $0.725(38)$ & $0.721(85)$\\
$\widetilde\gamma$ & $2-(2+\omega)\nu$ & $0.205(38)$ & $0.201(85)$\\
$\widetilde A_+/A_+$ & Not fixed & $-2.93(12)$ & $-2.99(21)$\\
\end{tabular}
\end{ruledtabular}
\end{table}

At fixed imaginary-time aspect ratio, defect hyperscaling predicts a singular finite-size contribution $L^{-2}\Phi(\tau L^{1/\nu})$. The critical entropy correction therefore scales as $L^{-2}$, while the curvature grows as $L^{2/\nu-2}$. Square-lattice QMC data are consistent with these predictions; a fit including the leading irrelevant correction gives $\gamma\simeq0.738$, conditional on neglecting an analytic curvature offset (\smsec{supp:fss}{VI B}).

In the ordered phase, competing singular terms can account for the curvature crossover and suppress the critical signal in the low-field coefficients. The square-lattice series-only curvature reproduces the outer-region sign change but deviates near criticality, where finite-size effects are stronger [Fig.~\ref{fig:critical}(b)]. The sensitivity of the ordered amplitudes to the continuation background precludes a quantitative determination of the cross-phase amplitude ratios (\smsecs{supp:ordered}{VI C--D} and \smsec{supp:tritest}{VI E}).

\heading{Discussion and conclusions}
Our results reveal complementary aspects of quantum magic: its perturbative structure is organized by microscopic lattice geometry, while its critical singularities reflect collective long-distance physics. The linked-cluster formulation provides a general analytical route to stabilizer R\'enyi entropies in the thermodynamic limit in arbitrary spatial dimensions, and the high-order expansions obtained here connect the two regimes quantitatively. Defect hyperscaling identifies the leading curvature exponent in $d$ spatial dimensions as $2-d\nu$ and explains the emergence of two divergent contributions in the two-dimensional Ising models. The agreement of the exponent estimates on the two lattices supports a common critical scaling law. The close correspondence of the relative correction amplitudes at the nominal critical fields is particularly interesting because these ratios need not be universal. The independent ground-state overlap expansions are consistent with the predicted leading curvature exponent and provide further evidence for ordinary surface criticality at the replica junction (\smsec{supp:overlaphigh}{VII D}). More broadly, our approach brings the methods of many-body perturbation theory and boundary critical phenomena to the study of thermodynamic quantum resources. A particularly interesting direction is the three-dimensional transverse-field Ising model, where the corresponding classical Ising transition lies at its upper critical dimension and logarithmic corrections to defect scaling can be investigated.


\heading{Acknowledgments}
M.A.R. acknowledges partial support from CNPq and FAPERJ (grant number \mbox{E-26/210.062/2023}).

\heading{Data availability}
The QMC comparison uses the dataset of Ref.~\cite{dingdata}. The coefficient ledger, graph catalogues, modular moments, numerical data and continuation code constitute the accompanying reproducibility package. A permanent repository identifier will be added before submission.

\heading{AI-use disclosure}
Generative AI (ChatGPT, OpenAI) assisted with mathematical exploration, code development, numerical analysis, manuscript drafting and editing. The author is responsible for verification of the calculations, interpretation and final text.

\clearpage
\section*{End Matter}
\phantomsection\label{em:recursion}
\heading{A. Perturbative recursion and connected support}
In units of $J$ or $h$, set $g=x$ or $\lambda$, respectively. For perturbation $-g\sum_{b\in\mathcal B}X_b$, $b$ runs over site or bond masks and $X_b=\prod_{i\in b}X_i$. Expand $A_S=\sum_n A_{S,n}g^n$ and $E-E_0=\sum_{n\geq1}\epsilon_ng^n$, with $A_{\varnothing,n}=\delta_{n0}$ and $A_{S,0}=0$ for $S\ne\varnothing$. The recursion is ($S\ne\varnothing$ in the second equation)
\begin{align}
 \epsilon_n&=-\sum_{b\in\mathcal B}A_{b,n-1},\\
 d_c(S) A_{S,n}&=\sum_{b\in\mathcal B}A_{S\triangle b,n-1}
 \nonumber\\ &\quad+\sum_{j=1}^n\epsilon_j A_{S,n-j},
 \label{em:rec}
\end{align}
The dimensionless excitation gap is $d_c(S)=2z_{\rm nn}|S|-4e_c(S)$ for induced site supports with a frozen exterior ($e_c(S)$ counts bonds internal to $S$), and $d_c(S)=2|S|$ for active bond supports after the Hadamard rotation. Write $k=k_c=|V_c|$.

For the real TFIM amplitudes, introduce the graded Pauli moment with $y$ and write
\begin{equation}
 \begin{aligned} R_c(g,y)&=2^{-k_c}\sum_{u,v}y^{|u|}B_{uv}^4,\\
 M_c(g,y)&=4\ln\mathcal N_c-\ln R_c(g,y).\end{aligned}
 \label{em:sector}
\end{equation}
At $g=0$, $R_c=\mathcal N_c=1$. Both factors multiply on disconnected supports, so every grade $[y^r]M_c$ is additive; $M_c(g,1)$ is the physical SRE. Walsh orthogonality gives $2^{-k_c}\sum_v B_{uv}^4=\sum_w(\sum_S f_u(S)f_u(S\triangle w))^2$, where $f_u(S)=A_S A_{S\triangle u}$.

Local Pauli conjugations enforce even site degrees or even vertex incidences, with at least four at each marked site. For connected weights, $[x^{2n}y^r]W_c=0$ if $n<k+r$ or $n<2r$; $[\lambda^q y^r]W_c=0$ if $q<k+r$ or $q<2r$. High-field grades $r$ are even; contributing bond supports admit a closed spanning walk of length $q$. Bipartiteness enforces even $q$, whereas triangular cycles allow odd $q$. Proofs and examples are in \smsec{supp:tfim}{II}.

\phantomsection\label{em:series}
\heading{B. Exact series and arithmetic}
Tables~\ref{tab:coeff} and~\ref{tab:highcoeff} give the square-lattice series in $x^{2n}$ and $\lambda^{2n}$; Tables~\ref{stab:trilow} and~\ref{stab:trihigh} give the triangular series in $x^{2n}$ and $\lambda^q$. The maximum exact powers (low, high field) are $(24,20)$ and $(20,17)$, respectively. The square-lattice $s_{13}$ at power 26 is numerical.


For raw and connected grade vectors $\boldsymbol M_r=C\boldsymbol W_r$, the integer transpose solve $C^{\mathsf T}\boldsymbol w_r=\boldsymbol L$ gives $\boldsymbol L^{\mathsf T}\boldsymbol W_r=\boldsymbol w_r^{\mathsf T}\boldsymbol M_r$. Here $C$ counts subgraphs and $\boldsymbol L$ counts embeddings. For Chinese remainder theorem (CRT) reconstruction, $D_{\rm CRT}$ is a common denominator, $B_{\rm int}$ bounds the scaled integer, and the prime product must exceed $2B_{\rm int}$. At square-lattice power 20 (high field), $D_{\rm CRT}=10080^{20}\operatorname{lcm}(1,\ldots,10)$ and the uniqueness margin is $576.7355\ldots$. The triangular low- and high-field margins at powers 20 and 17 are $3.75\times10^7$ and $6.72\times10^3$. Each modular computation reproduces earlier coefficients. The square-lattice $s_{12}$ is verified modulo 101 and 103 using its recorded denominator and numerator prefix. Bounds, residue checks and graph counts are in \smsec{supp:arithmetic}{III}.

\onecolumngrid
\begingroup
\setlength{\columnwidth}{\textwidth}
\begin{table}[!h]
\caption{Square-lattice low-field coefficients $s_n=P_n/Q_n$ at the indicated power $2n$. Larger denominators are written in prime-factorized form. The last row is the high-precision numerical input, not a certified rational.}
\label{tab:coeff}
\centering
\setlength{\tabcolsep}{6pt}
\renewcommand{\arraystretch}{1.12}
\begin{ruledtabular}
\begin{tabular}{rll}
Power $2n$ & Signed numerator $P_n$ & Denominator $Q_n$ \\\hline
2 & $1$ & $16$ \\
4 & $-1$ & $576$ \\
6 & $-11$ & $1179648$ \\
8 & $-722539$ & $67947724800$ \\
10 & $-9992019979$ & $2^{33}\,3^{6}\,5^{4}\,7$ \\
12 & $-2056714807409471$ & $2^{41}\,3^{7}\,5^{6}\,7^{3}$ \\
14 & $-1169208327755112293231$ & $2^{49}\,3^{10}\,5^{8}\,7^{5}$ \\
16 & $-2831806575114387653583153737$ & $2^{56}\,3^{12}\,5^{10}\,7^{7}\,11$ \\
18 & $-16902313278802384458870231751148431763$ & $2^{67}\,3^{17}\,5^{12}\,7^{9}\,11^{3}$ \\
20 & $-1472619119257930247949338395821254807997931212889$ & $2^{77}\,3^{20}\,5^{14}\,7^{11}\,11^{5}\,13^{2}$ \\
22 & $-20773916597594137607628488847336709911923265691543277902831$ & $2^{85}\,3^{25}\,5^{16}\,7^{13}\,11^{6}\,13^{4}$ \\
24 & $-4731599954374304006192283812956755100328295580384542929592410942720689$ & $2^{93}\,3^{28}\,5^{18}\,7^{15}\,11^{9}\,13^{6}$ \\
26 & \multicolumn{2}{l}{$s_{13}\simeq -1.04583328010923994\times10^{-14}$ (numerical)} \\
\end{tabular}
\end{ruledtabular}
\end{table}
\endgroup
\FloatBarrier
\clearpage
\begingroup
\setlength{\columnwidth}{\textwidth}
\begin{table}[!h]
\caption{Exact square-lattice high-field coefficients $a_n=P_n/Q_n$ through power $2n=20$.}
\label{tab:highcoeff}
\centering
\setlength{\tabcolsep}{6pt}
\renewcommand{\arraystretch}{1.12}
\begin{ruledtabular}
\begin{tabular}{rll}
Power $2n$ & Numerator $P_n$ & Denominator $Q_n$ \\\hline
2 & $1$ & $2$ \\
4 & $11$ & $8$ \\
6 & $1067$ & $192$ \\
8 & $471691$ & $16384$ \\
10 & $3985680551$ & $23592960$ \\
12 & $17510643908513$ & $16307453952$ \\
14 & $14822103865819255$ & $2054739197952$ \\
16 & $8536409633365225193239$ & $169075682574336000$ \\
18 & $1775955410539233569086299527$ & $4869379658140876800000$ \\
20 & $1326084677042069117097241362477521$ & $490833469540600381440000000$ \\
\end{tabular}
\end{ruledtabular}
\end{table}
\endgroup
\FloatBarrier
\twocolumngrid
\phantomsection\label{em:gluing}
\heading{C. Series-only continuations}
Both continuations use $p=2-\gamma$, $\mathcal D=\{0,\deltaw,1\}$, with $\gamma=0.740058$ and $\deltaw=0.52267433928$. Define the Taylor-subtracted singular function
\begin{equation}
 S_{n,p}(z)=(1-z)^p-\sum_{j=0}^n(-1)^j\binom{p}{j}z^j.
 \label{eq:subtracted}
\end{equation}
For $z=z_+=(x_c/x)^\kappa$, let $q_j=2+\kappa j$, $\alpha_q=[\lambda^q]m_2^+$, and $N_{\rm ser}$ be the number of input coefficients. Write
\begin{align}
 F(z)&=\sum_{j=0}^{N_{\rm ser}-1}c_jz^j+\sum_{\delta\in\mathcal D}K_\delta S_{N_{\rm ser}-1,-\gamma+\delta}(z),\nonumber\\
 c_j&=q_j(q_j+1)\alpha_{q_j}x_c^{2-q_j},\qquad F=x^4m_2''(x).
 \label{em:F}
\end{align}
For the square lattice, $\kappa=2$, $N_{\rm ser}=10$, $\alpha_{2n}=a_n$, $x_c=3.044330$; the selected amplitudes are
\begin{align*}
 K_0&=5.97906814363068,\\
 K_{\deltaw}&=-12.2082776184143,\\
 K_1&=-5.00745059680006.
\end{align*}
With $I_a(z)=\int_0^z v^a F(v)\,dv$, the stabilizer endpoint conditions give
\begin{equation}
 \begin{aligned}
 m_2^+(x)&=\frac{I_{2/\kappa-1}(z)-z^{-1/\kappa}I_{3/\kappa-1}(z)}{\kappa x_c^2},\\
 m_2^{+\prime}(x)&=-\frac{I_{3/\kappa-1}(z)}{\kappa x_c^3}.
 \end{aligned}
 \label{em:integrals}
\end{equation}
For the triangular lattice, $\kappa=1$, $N_{\rm ser}=16$, $\alpha_q=a_q^\triangle$, $x_c=4.768$; see \smsec{supp:tricont}{V E} for $K_\delta/x_c^4$ and the ordered branch. The square-lattice regular critical jet in $t=x_c/x-1$ is $R(t)=m_c+b_t t+B_2t^2$, with $m_c=0.09309864363937835$, $b_t=0.857104703082373$, $B_2=-0.094535148464957$.

On the ordered side, set $z=z_-=(x/x_c)^2$, $q=1-z$. Both constructions match a regular critical jet and restore the two singular powers and a rational remainder. The explicit square-lattice (green) branch is:
\begin{align}
 m_2^-(x)&=J_2(q)+B_gq^{p}+D_gq^{p+\deltaw}\nonumber\\
 &\quad+q^3\frac{U_9(z)}{V_4(z)},
 \label{em:greenlow}\\
 J_2(q)&=m_c+\frac{b_t}{2}q+\left(\frac{3b_t}{8}+\frac{B_2}{4}\right)q^2,\nonumber\\
 B_g&=0.579246571806250,\nonumber\\
 D_g&=1.15849314361250.\nonumber
\end{align}
Here $U_9(z)=\sum_{j=0}^9 u_j z^j$ and $V_4(z)=\sum_{j=0}^4 v_j z^j$ have the coefficients in Table~\ref{tab:greenpade}. Equivalently, $U_9/V_4$ is the $[9/4]$ Pad\'e approximant to the Taylor series through $z^{13}$ of
\begin{equation}
 \frac{f(z)-J_2(q)-B_gq^p-D_gq^{p+\deltaw}}{q^3},
 \label{em:greenresidual}
\end{equation}
where $f(z)=\sum_{n=1}^{13}s_n x_c^{2n}z^n$. The branches preserve their input series; the pole-free remainder leaves the matched regular jet unchanged. Matching implies the curvature sum rules [Eq.~\eqref{eq:sumrules}]. These parameters specify a continuation, not unique amplitudes (\smsecs{supp:series}{V--VI}).

\begin{table}[!htbp]
\caption{Polynomial coefficients of the rational remainder in Eq.~\eqref{em:greenlow}. Digits specify the plotted green curve; they do not represent the uncertainty of the physical entropy. Blank entries are zero.}
\label{tab:greenpade}
\setlength{\tabcolsep}{3pt}
\begin{ruledtabular}
\begin{tabular}{crr}
$j$ & $u_j$ & $v_j$\\\hline
0 & $-2.55717118713897$ & $1$\\
1 & $1.6172944052969$ & $-1.91245788469737$\\
2 & $1.91065894410275$ & $0.332890102372398$\\
3 & $-0.544485571367583$ & $1.10424899787377$\\
4 & $0.0184790268932891$ & $-0.506282317530759$\\
5 & $0.0175854341132333$ & \\
6 & $0.0173066240400983$ & \\
7 & $0.00764210840108692$ & \\
8 & $0.00136912154926438$ & \\
9 & $-0.00163252882491349$ & \\
\end{tabular}
\end{ruledtabular}
\end{table}

\ifprintsupplement
\clearpage
\onecolumngrid
\pagenumbering{arabic}
\renewcommand{\thepage}{S\arabic{page}}
\section*{Supplemental Material}
\begin{center}
\textbf{Quantum Magic in the Thermodynamic Limit: Analytical Theory and Critical Singularities in Two Dimensions}
\end{center}
\setcounter{equation}{0}\renewcommand{\theequation}{S\arabic{equation}}
\setcounter{figure}{0}\renewcommand{\thefigure}{S\arabic{figure}}
\setcounter{table}{0}\renewcommand{\thetable}{S\arabic{table}}
\renewcommand{\theHequation}{S\arabic{equation}}
\renewcommand{\theHfigure}{S\arabic{figure}}
\renewcommand{\theHtable}{S\arabic{table}}

\begin{center}\textbf{Contents}\end{center}
\begingroup\small
\setlength{\parskip}{1pt}
\smcontentsline{supp:linked}{\textbf{I. Perturbative linked-cluster theory of the stabilizer R\'enyi entropy}}
\smcontentsline{supp:connect}{\hspace*{1.25em}A. Connected supports and the thermodynamic limit}
\smcontentsline{supp:rec}{\hspace*{1.25em}B. Perturbative wavefunctions and evaluation of the Pauli moment}
\smcontentsline{supp:sectors}{\hspace*{1.25em}C. Graded connected weights}
\smcontentsline{supp:fourth}{\hspace*{1.25em}D. Moment expansion through fourth order}
\smcontentsline{supp:tfim}{\textbf{II. Application to regular-lattice transverse-field Ising models}}
\smcontentsline{supp:low}{\hspace*{1.25em}A. Low-field expansion: induced site supports}
\smcontentsline{supp:high}{\hspace*{1.25em}B. High-field expansion: connected bond supports}
\smcontentsline{supp:triloworder}{\hspace*{1.25em}C. Square- and triangular-lattice examples}
\smcontentsline{supp:arithmetic}{\textbf{III. High-order implementation and exact arithmetic}}
\smcontentsline{supp:graphs}{\hspace*{1.25em}A. Graph enumeration and multiplicities}
\smcontentsline{supp:polynomials}{\hspace*{1.25em}B. Evaluation of the finite-cluster polynomials}
\smcontentsline{supp:transpose}{\hspace*{1.25em}C. Transposed connected subtraction}
\smcontentsline{supp:cert}{\hspace*{1.25em}D. Rational reconstruction and certification}
\smcontentsline{supp:triexact}{\hspace*{1.25em}E. Triangular-lattice exact series and certification}
\smcontentsline{supp:defect}{\textbf{IV. Replica defects and critical scaling}}
\smcontentsline{supp:partition}{\hspace*{1.25em}A. The replica partition function}
\smcontentsline{supp:code}{\hspace*{1.25em}B. Exact local constraint and boundary symmetry}
\smcontentsline{supp:rg}{\hspace*{1.25em}C. Candidate surface fixed points}
\smcontentsline{supp:scaling}{\hspace*{1.25em}D. Defect hyperscaling and irrelevant fields}
\smcontentsline{supp:ampratio}{\hspace*{1.25em}E. Finite-size scaling and amplitude combinations}
\smcontentsline{supp:series}{\textbf{V. Analytic continuation of the thermodynamic series}}
\smcontentsline{supp:highcurv}{\hspace*{1.25em}A. High-field curvature and logarithmic derivatives}
\smcontentsline{supp:matching}{\hspace*{1.25em}B. Integration and critical matching}
\smcontentsline{supp:selection}{\hspace*{1.25em}C. Coefficient-only selection of the two-sided continuation}
\smcontentsline{supp:red}{\hspace*{1.25em}D. Alternative QMC-constrained branch and the curvature sum rules}
\smcontentsline{supp:tricont}{\hspace*{1.25em}E. Explicit triangular-lattice continuation}
\smcontentsline{supp:numerics}{\textbf{VI. Numerical validation and competing critical singularities}}
\smcontentsline{supp:highdiag}{\hspace*{1.25em}A. High-field series diagnostics}
\smcontentsline{supp:fss}{\hspace*{1.25em}B. Finite-size behavior and comparison with published data}
\smcontentsline{supp:ordered}{\hspace*{1.25em}C. Ordered-side singularities}
\smcontentsline{supp:cancel}{\hspace*{1.25em}D. Cancellation in the low-field coefficients}
\smcontentsline{supp:tritest}{\hspace*{1.25em}E. Cross-lattice critical tests and uncertainty analysis}
\smcontentsline{supp:overlap}{\textbf{VII. Ground-state overlaps and tests of ordinary surface criticality}}
\smcontentsline{supp:overlapmapping}{\hspace*{1.25em}A. Overlap as an excess free energy of two free surfaces}
\smcontentsline{supp:overlapmultiplicity}{\hspace*{1.25em}B. Surface multiplicity and cancellation of the leading singularity}
\smcontentsline{supp:overlapseries}{\hspace*{1.25em}C. Linked-cluster calculation of the overlap and difference}
\smcontentsline{supp:overlaphigh}{\hspace*{1.25em}D. Disordered-side tests of surface multiplicity}
\smcontentsline{supp:overlaplow}{\hspace*{1.25em}E. Ordered-side limitations}
\smcontentsline{supp:overlapseam}{\hspace*{1.25em}F. Replica-seam susceptibility}
\endgroup
\medskip
\section*{I. Perturbative linked-cluster theory of the stabilizer R\'enyi entropy}
\label{supp:linked}

We derive the thermodynamic-limit connected-support expansion of the stabilizer R\'enyi entropy (SRE), independently of the Ising Hamiltonian. Moment factorization selects connected contributions; finite-cluster wavefunctions and graded Pauli moments determine their weights.

\subsection*{A. Connected supports and the thermodynamic limit}
\label{supp:connect}

Consider a local Hamiltonian on a finite lattice $\Lambda$,
\begin{equation}
 H(\boldsymbol g)=H_0+\sum_{b\in\mathcal B_\Lambda}g_bV_b,
 \label{su:generalH}
\end{equation}
where each $b$ labels an elementary finite-range perturbation, and the couplings are initially independent and real. We assume a normalized reference state that is a tensor product over sites or over a fixed partition into finite blocks of bounded size. Such blocks may be internally entangled and need not be stabilizer states; active regions must then include entire reference blocks.

Two further assumptions are needed. First, the chosen ground-state branch on every finite restriction admits a power series about $\boldsymbol g=0$. Second, switching off perturbations outside an active set $B$ gives the same branch as the restricted problem on $B$, tensored with inactive reference factors. Restrictions on disconnected components must factorize and must agree under further removal of perturbations. Connectivity here includes shared reference blocks and interactions of $H_0$ between active degrees of freedom, not just overlaps of elementary perturbations; this connectivity must have finite range and bounded degree. These hypotheses hold for the polarized expansions with the boundary prescriptions in Sec.~II. A product reference by itself does not imply them. Generic entangled or gapless references are not covered without a separate construction establishing these properties. For degenerate reference spaces, branch selection is part of the hypotheses rather than a consequence of the linked-cluster theorem.

For integer $\alpha>1$, the Pauli moment in Eq.~\eqref{eq:sre} is real analytic in the couplings on such a branch, also for complex wavefunctions. The identity Pauli string ensures $Q_\alpha(0)\geq 2^{-N}>0$, so its logarithm defines a formal multivariate power series. The essential property is multiplicativity,
\begin{equation}
 Q_\alpha(\psi_A\otimes\psi_B)=Q_\alpha(\psi_A)Q_\alpha(\psi_B),
 \qquad M_\alpha(\psi_A\otimes\psi_B)=M_\alpha(\psi_A)+M_\alpha(\psi_B),
 \label{su:factor}
\end{equation}
which follows by separating the Pauli sums on $A$ and $B$. The logarithm thus removes disconnected perturbative contributions even though the Pauli moment itself contains products of such contributions. This factorization also holds for real noninteger $\alpha>1$. The formal power-series theorem extends to such indices only when the required moments are analytic: at a zero of a Pauli expectation a noninteger power of its modulus need not have an ordinary Taylor expansion. The integer-index convolution below does not extend by this argument to fractional convolution powers.

Let $M(B)$ denote the SRE with only the couplings in $B$ nonzero, including the inactive reference contribution if present. For each nonempty set $B$ of elementary supports define
\begin{equation}
 U(B)=\sum_{A\subseteq B}(-1)^{|B|-|A|}M(A),
 \qquad M(B)=\sum_{A\subseteq B}U(A),\qquad U(\varnothing)=M(\varnothing).
 \label{su:mobius}
\end{equation}
The first relation is M\"obius inversion on the support poset. Its action can be seen directly by expanding $M(B)$ in monomials $\prod_{b\in B}g_b^{n_b}$. A monomial of exact support $D\subseteq B$ occurs in all restrictions $A$ containing $D$ and contributes to $U(B)$ with the factor
\begin{equation}
 \sum_{D\subseteq A\subseteq B}(-1)^{|B|-|A|}=\delta_{D,B}.
 \label{su:select}
\end{equation}
Hence $U(B)$ contains precisely those monomials in which every element of $B$ occurs. If $B=B_1\sqcup B_2$ is disconnected, Eq.~\eqref{su:factor} makes $M(A)-M(\varnothing)$ a sum of functions on $A\cap B_1$ and $A\cap B_2$. No monomial then has support on both components, so $U(B)=0$. This proof does not require the individual Pauli expectation values to be local or additive.

After setting all couplings equal to $g$, classify the connected supports by types $c$ with identical restricted Hamiltonians and entropy weights. Let $C_{cs}$ count the occurrences of a connected subcluster $s$ in $c$, including $C_{cc}=1$. For a stabilizer reference the reference contribution vanishes. Otherwise, in the following equations $M_\alpha(c;g)$ denotes the excess $M_\alpha(\psi_c(g))-M_\alpha(\psi_c(0))$ on the same reference region. This subtraction removes the inactive reference contribution in every restriction. Equation~\eqref{su:mobius} then becomes
\begin{equation}
\begin{aligned}
 M_\alpha(c;g)&=\sum_{s\subseteq c} C_{cs}W_\alpha(s;g),\\
 W_\alpha(c;g)&=M_\alpha(c;g)-\sum_{s\subsetneq c} C_{cs}W_\alpha(s;g),\\
 [g^q]m_\alpha(g)&=\sum_c L(c)[g^q]W_\alpha(c;g)\qquad(q\geq1).
\end{aligned}
 \label{su:cluster}
\end{equation}
Here $L(c)$ counts embeddings per physical lattice site in the infinite-volume limit (not per reference block). For a nonzero reference entropy the full density is $m_\alpha(0)+\sum_c L(c)W_\alpha(c;g)$, where $m_\alpha(0)$ is the reference-block entropy sum per physical site in the thermodynamic limit. The limit presupposes well-defined embedding and reference densities. All proper subclusters in the second line are connected, and the occurrences are counted according to the active-support relation, not necessarily according to induced vertex subgraphs. The distinction between site and bond supports will be important in Sec.~II.

Equation~\eqref{su:select} ensures that $[g^q]W_\alpha(c)=0$ if $c$ contains more than $q$ elementary perturbations. On a bounded-degree lattice with finite-range connectivity, only finitely many connected embeddings per site can occur at fixed $q$. The last line of Eq.~\eqref{su:cluster} therefore follows by dividing the finite-volume connected expansion by $|\Lambda|$ and taking the limit at each order; contributions affected by the exterior have vanishing relative multiplicity for a regular thermodynamic sequence whose boundary-to-volume ratio vanishes. It is an equality of formal coefficients, not an assertion of uniform convergence of the series.

\subsection*{B. Perturbative wavefunctions and evaluation of the Pauli moment}
\label{supp:rec}

To implement the connected expansion, one needs the SRE of a restricted ground state as a formal power series. For a finite cluster with $H=H_0+gV$ and a normalized, nondegenerate reference eigenstate $|\phi_0\rangle$, write the intermediate-normalized eigenstate and energy as
\begin{equation}
 |\phi(g)\rangle=\sum_{n\geq0}g^n|\phi_n\rangle,\qquad
 E(g)=E_0+\sum_{n\geq1}\epsilon_ng^n,\qquad
 \langle\phi_0|\phi_n\rangle=\delta_{n0}.
\end{equation}
With $\mathcal Q=1-|\phi_0\rangle\langle\phi_0|$, projection of the Schr\"odinger equation gives
\begin{align}
 \epsilon_n&=\langle\phi_0|V|\phi_{n-1}\rangle,\nonumber\\
 (H_0-E_0)|\phi_n\rangle&=\mathcal Q\left[-V|\phi_{n-1}\rangle+\sum_{j=1}^{n}\epsilon_j|\phi_{n-j}\rangle\right],\qquad n\geq1.
 \label{su:recgeneral}
\end{align}
The inverse of $H_0-E_0$ exists on the orthogonal complement of this nondegenerate reference and determines $|\phi_n\rangle$ there. For a degenerate reference the reduced inverse must instead exclude the full degenerate eigenspace; an effective eigenvalue problem in that eigenspace must determine the branch and its components. Equation~\eqref{su:recgeneral} alone is not a solver for this problem. The connected-support proof remains valid if the resulting analytic branch satisfies Sec.~I A. The nondegenerate recurrence permits complex Hermitian matrix elements and amplitudes.

For $k$ qubits with vertex set $V_c$, let $|\phi\rangle=\sum_{S\subseteq V_c}A_S|S\rangle$ in the computational basis, and $\mathcal N=\sum_S|A_S|^2$. Pauli strings are indexed by two masks $u,v\in(\mathbb Z_2)^k$, with $P_{uv}=i^{|u\cap v|}X^u Z^v$. Writing $\triangle$ for symmetric difference,
\begin{equation}
 B_{uv}=\sum_S (-1)^{|v\cap S|}A^*_{S\triangle u}A_S,\qquad
 Q_\alpha=\frac{2^{-k}}{\mathcal N^{2\alpha}}\sum_{u,v}|B_{uv}|^{2\alpha}.
 \label{su:complexmoment}
\end{equation}
The phase in $P_{uv}$ drops out of the modulus. The numerator is a polynomial in the amplitudes and their conjugates for integer $\alpha>1$. Define $f_u(S)=A^*_{S\triangle u}A_S$ and the (unnormalized) Walsh transform $\widehat f_u(v)=B_{uv}$~\cite{xiaoryu}. On $(\mathbb Z_2)^k$, define the XOR convolution by
\begin{equation}
 (f*h)(w)=\sum_S f(S)h(S\triangle w),\qquad
 \widehat f(v)=\sum_S(-1)^{|v\cap S|}f(S).
\end{equation}
Writing $f_u^{*\alpha}$ for the $\alpha$-fold convolution (not complex conjugation), the convolution theorem gives $\widehat{f_u^{*\alpha}}=\widehat f_u^{\,\alpha}$. Parseval's identity therefore yields, for any integer $\alpha>1$,
\begin{equation}
 Q_\alpha=\frac{1}{\mathcal N^{2\alpha}}\sum_{u,w}|f_u^{*\alpha}(w)|^2.
 \label{su:xorcomplex}
\end{equation}
For $\alpha=2$ this reduces to
\begin{equation}
 R_u=2^{-k}\sum_v|B_{uv}|^4=\sum_w|(f_u*f_u)(w)|^2,
 \qquad Q_2=\mathcal N^{-4}\sum_u R_u.
 \label{su:xor}
\end{equation}
These identities hold coefficientwise in a truncated perturbative polynomial ring with real couplings and coefficientwise complex conjugation. No assumption of real or positive amplitudes enters the convolution or the linked-cluster subtraction.

For complex amplitudes, $f_u(S\triangle u)=f_u(S)^*$, implying $B_{uv}^*=(-1)^{|u\cap v|}B_{uv}$. Thus a Pauli string with an odd number of $Y$ operators need not have zero expectation. For any real wavefunction, including those used below, $f_u$ is real, the odd-$|u\cap v|$ Walsh components vanish, and for $u\ne0$ the function is constant on cosets of the subgroup $\{0,u\}$. If $\bar f_u$ denotes the corresponding function on the quotient group, each convolution entry in the full group equals twice its quotient value and occurs twice. Consequently,
\begin{equation}
 R_u=8\sum_{\bar w}\big[(\bar f_u*\bar f_u)(\bar w)\big]^2\qquad (u\ne0).
 \label{su:quotient}
\end{equation}
The $u=0$ contribution retains the full group. Graph automorphisms preserving both the restricted Hamiltonian and the chosen state up to phase preserve $R_u$ under the corresponding permutation of masks; these orbits can thus be included with their multiplicities. Equations~\eqref{su:xor} and \eqref{su:quotient} are the moment identities used in the high-order calculation.

\subsection*{C. Graded connected weights}
\label{supp:sectors}

The transverse content of a Pauli string provides a second organizing principle~\cite{khassehfugacity}. We introduce a formal variable $y$ counting the sites on which the Pauli operator is $X$ or $Y$, in the polarized reference basis. For $\alpha=2$ (including complex amplitudes), define
\begin{equation}
 R_c(g,y)=\sum_u y^{|u|}R_u(g),\qquad
 M_c(g,y)=4\ln\mathcal N_c(g)-\ln R_c(g,y).
 \label{su:graded}
\end{equation}
At $y=1$ this gives the physical SRE. The norm and graded moment factorize on disconnected clusters, since transverse masks form disjoint unions; Eq.~\eqref{su:cluster} therefore applies coefficientwise in $y$. For a polarized reference $R_c(0,y)=\mathcal N_c(0)=1$. For other reference blocks the ungraded theorem remains valid under Sec.~I A. The graded logarithm exists for real $y\geq0$ near $g=0$ by the identity contribution. For a formal expansion in $y$, first factor out $R_c(0,y)$ and expand its inverse about $y=0$ (nonzero constant). The resulting coefficients need not be polynomials, so finite-grade truncations are not automatic; evaluate the physical entropy at $y=1$ using the underlying moment, not assumed convergence in $y$.

The grade is assigned before taking the logarithm. In particular, an individual Pauli string marks at most $k$ sites, whereas a monomial in $\ln R_c$ can contain repeated occurrences of the same marked sites and have grade exceeding $k$. The series logarithm must therefore be evaluated with the grade retained. For any $G(g,y)=1+\sum_{n\geq1}G_n(y)g^n$, write $\ln G=\sum_{n\geq1}\ell_n(y)g^n$. From $G(\ln G)'=G'$ one obtains
\begin{equation}
 n\ell_n=nG_n-\sum_{j=1}^{n-1}j\ell_jG_{n-j}.
 \label{su:log}
\end{equation}
This recurrence applies to both logarithms in Eq.~\eqref{su:graded}. Sector restrictions can thus be imposed on the formal coefficients, not by truncating the physical Pauli sum before taking its logarithm.

\subsection*{D. Moment expansion through fourth order}
\label{supp:fourth}

For use in the explicit real-amplitude calculations below, we derive a compact expression through fourth perturbative power, including a possible cubic term. Suppose the unperturbed state is $|\varnothing\rangle$, $A_{\varnothing}=1$, and the real amplitudes for $S\ne\varnothing$ are
\begin{equation}
 A_S=g\,b_S+g^2 c_S+g^3 d_S+O(g^4).
\end{equation}
Define $n_2=\sum_{S\ne\varnothing}b_S^2$, $n_3=2\sum_{S\ne\varnothing}b_Sc_S$, $n_4=\sum_{S\ne\varnothing}(c_S^2+2b_Sd_S)$ and $T=\sum_{S\ne\varnothing}b_S^4$. Then $\mathcal N=1+n_2g^2+n_3g^3+n_4g^4+O(g^5)$. For the diagonal Pauli sector,
\begin{equation}
 B_{0v}=1+\sum_{S\ne\varnothing}(-1)^{|v\cap S|}A_S^2.
\end{equation}
The linear term in $B_{0v}^4-1$ vanishes after averaging over $v$; the quadratic term survives only for equal masks. It follows that $R_0=1+6Tg^4+O(g^5)$. For $u\ne0$, $B_{uv}=g b_u[1+(-1)^{|v\cap u|}]+O(g^2)$. Half the $v$ have even intersection with $u$, giving $R_u=8b_u^4g^4+O(g^5)$. Together,
\begin{equation}
 R_c(g,y)=1+g^4\sum_{S\ne\varnothing}(6+8y^{|S|})b_S^4+O(g^5).
 \label{su:R4}
\end{equation}
Inserting the norm and moment into Eq.~\eqref{su:graded} gives
\begin{align}
 M_c(g,y)&=4n_2g^2+4n_3g^3+(4n_4-2n_2^2)g^4\nonumber\\
 &\quad-g^4\sum_{S\ne\varnothing}(6+8y^{|S|})b_S^4+O(g^5),\\
 M_c(g,1)&=4n_2g^2+4n_3g^3+\left(4n_4-2n_2^2-14T\right)g^4+O(g^5).
 \label{su:M4}
\end{align}
For complex amplitudes about the computational-basis vacuum, replace $b_S^2$ by $|b_S|^2$ in $n_2$, use $n_3=2\operatorname{Re}\sum_{S\ne\varnothing} b_S^*c_S$ and $n_4=\sum_{S\ne\varnothing}(|c_S|^2+2\operatorname{Re}(b_S^*d_S))$. The diagonal fourth-order term is $6\sum_S|b_S|^4$, while the marked contribution in Eq.~\eqref{su:R4} becomes $8\sum_S y^{|S|}[(\operatorname{Re} b_S)^4+(\operatorname{Im} b_S)^4]$ (sums over $S\ne\varnothing$). Indeed the first-order Walsh components are $b_u^*+(-1)^{|v\cap u|}b_u$, times $g$. Equation~\eqref{su:M4} is their real-amplitude specialization.

When a product of $Z$ operators reverses the coupling and preserves the vacuum, the norm and every graded moment are even, so $n_3=0$ and the remainders are $O(g^6)$. Without this symmetry the displayed $O(g^5)$ remainders apply. Only amplitudes through third order are needed to obtain the entropy through fourth order. Equation~\eqref{su:M4} also illustrates why the norm and the full Pauli moment must be retained together: both terms contribute to the connected fourth-order coefficient.

\FloatBarrier
\section*{II. Application to regular-lattice transverse-field Ising models}
\label{supp:tfim}

We apply Sec.~I to Eq.~\eqref{eq:ham} on an infinite connected regular simple lattice with uniform ferromagnetic nearest-neighbor bonds and coordination $z_{\rm nn}$. The site and bond restrictions are different in the two polarized limits. We derive their selection rules and fourth-order weights without specifying the lattice, then evaluate the embedding sums for the square and triangular lattices in Sec.~II C. Closed bond loops contribute at their perimeter, beginning at cubic order when triangles are present.

\subsection*{A. Low-field expansion: induced site supports}
\label{supp:low}

Let $x=h/J$, and select the ferromagnetic vacuum with all spins polarized in $+Z$. For an active set of sites $c$ the inactive spins are fixed in this reference orientation. Throughout this section $k=k_c=|V_c|$ counts vertices (qubits), and $b_c=|E_c|$ counts bonds. The restriction of the Hamiltonian, up to an exterior constant, is
\begin{equation}
 \frac{H_c^-}{J}=-\sum_{(ij)\in E_c} Z_iZ_j-\sum_{i\in V_c}(z_{\rm nn}-d_i)Z_i-x\sum_{i\in V_c}X_i,
 \label{su:frozen}
\end{equation}
where $z_{\rm nn}$ is the coordination number, $E_c$ contains every lattice bond between active sites and $d_i$ is the degree of $i$ in the induced graph. The exterior field maintains the coordination of each active site and fixes the symmetry-broken branch, removing the finite-cluster ferromagnetic degeneracy. If $c$ separates into nonadjacent components, Eq.~\eqref{su:frozen} separates into precisely their individual restrictions. The hypotheses of Sec.~I A thus hold. Subtraction is over connected induced site subgraphs, with the frozen exterior included anew for each restriction. The comparison to the finite-volume thermal SRE of Ref.~\cite{ding} assumes that global symmetry-sector effects do not change the ordered-phase density; additivity alone does not establish this equivalence.

A mask $S$ denotes the spins reversed relative to the vacuum. If $e_c(S)$ counts bonds internal to $S$, the number of broken bonds is $z_{\rm nn}|S|-2e_c(S)$, giving the excitation denominator in units of $J$,
\begin{equation}
 D_-(S)=2z_{\rm nn}|S|-4e_c(S).
 \label{su:Dlow}
\end{equation}
It is strictly positive for nonempty finite $S$ on an infinite connected lattice, since every such set has an exterior bond. For a single reversed spin the gap is $2z_{\rm nn}$, and for an adjacent pair it is $4(z_{\rm nn}-1)$. Writing $A_S(x)=\sum_n A_{S,n}x^n$, Eq.~\eqref{su:recgeneral} becomes
\begin{equation}
\begin{aligned}
 \epsilon_n&=-\sum_{i\in V_c}A_{\{i\},n-1},\\
 D_-(S) A_{S,n}&=\sum_{i\in V_c}A_{S\triangle\{i\},n-1}+\sum_{j=1}^{n}\epsilon_jA_{S,n-j},\qquad S\ne\varnothing,
\end{aligned}
 \label{su:lowrec}
\end{equation}
with $A_{\varnothing,n}=\delta_{n0}$ and $A_{S,0}=0$ for $S\ne\varnothing$. The reference component is fixed, not obtained by dividing by a zero denominator.

\textit{Support restriction.} Restore independent transverse fields $x_i$. Conjugation by $Z_i$ sends $x_i\to-x_i$ and multiplies $|S\rangle$ by $(-1)^{1_{i\in S}}$. Intermediate normalization fixes the reference phase; every amplitude monomial therefore has local degree congruent to $1_{i\in S}$ modulo two. In $A_S A_{S\triangle u}$ the local degree is odd at a marked site $i\in u$ and even elsewhere. A term in $R_u$ contains four such factors and has local degree at least four at every marked site. Normalization monomials have even local degree at all sites.

In a product of moment terms contributing to $\ln R_c$, let $r_i$ count the number of constituent masks marking site $i$. Its grade is $r=\sum_i r_i$. At a marked site the degree is at least $4r_i$; an unmarked site that belongs to the exact active support has degree at least two. The connected subtraction selects terms supported on all $k$ sites of $c$ by Eq.~\eqref{su:select}. Since $4r_i\geq2+2r_i$ whenever $r_i\geq1$, the total degree is at least $2k+2r$. Independently, the marked sites alone require degree at least $4r$. The norm logarithm lies entirely in grade zero and obeys the same connected bound. Thus
\begin{equation}
 [x^{2n}y^r]W_c=0\quad(n<k+r),\qquad
 [x^{2n}y^r]M_c=0\quad(n<2r).
 \label{su:weakbound}
\end{equation}
Every contribution is even in each $x_i$. At maximal power $x^{2n_{\max}}$ one needs only clusters with $k\leq n_{\max}$ and logarithmic grades $0\leq r\leq\min(\lfloor n_{\max}/2\rfloor,n_{\max}-k)$ on a $k$-site connected graph. These bounds concern the coefficients of the logarithm, not the number of distinct sites in a single Pauli mask.

\textit{Single-site and adjacent-pair weights.} By Eq.~\eqref{su:weakbound}, only a single site and an adjacent pair can contribute through $x^4$. For brevity write $z=z_{\rm nn}$ and $\eta=1/(2z)$. The one-site recurrence gives $A_{\{i\},1}=\eta$, $\epsilon_2=-\eta$, and $A_{\{i\},3}=-\eta^3$. Thus $n_2=\eta^2$, $n_4=-2\eta^4$ and $T=\eta^4$. From Eq.~\eqref{su:M4},
\begin{equation}
 W_\bullet^-(x)=M_\bullet^-(x)=\frac{x^2}{z^2}-\frac{3x^4}{2z^4}+O(x^6).
 \label{su:lowone}
\end{equation}
As a check, $-z Z_i-xX_i$ gives $Q_2=1-z^2x^2/(z^2+x^2)^2$ exactly.

For two neighboring sites, the first-order one-flip amplitudes are both $\eta$. With $\xi=1/[4z(z-1)]$, the two-flip and third-order one-flip amplitudes are
\begin{equation}
 A_{\{1,2\},2}=\frac{2\eta}{4(z-1)}=\xi,\qquad
 \epsilon_2=-2\eta,\qquad A_{\{i\},3}=\eta(\xi-2\eta^2).
\end{equation}
It follows that $n_2=2\eta^2$, $n_4=\xi^2+4\eta^2(\xi-2\eta^2)$ and $T=2\eta^4$. Subtracting the two one-site entropies gives
\begin{equation}
\begin{aligned}
 W_{\bullet\!-\!\bullet}^-&=(4\xi^2+16\eta^2\xi-20\eta^4)x^4+O(x^6)\\
 &=\frac{6z-5}{4z^4(z-1)^2}x^4+O(x^6).
\end{aligned}
 \label{su:lowpair}
\end{equation}
There are $z/2$ nearest-neighbor pair embeddings per site on a regular simple lattice. The thermodynamic sum is therefore
\begin{equation}
 m_2^-(x)=\frac{x^2}{z^2}+\left[-\frac{3}{2z^4}+\frac{6z-5}{8z^3(z-1)^2}\right]x^4+O(x^6).
 \label{su:lowgeneral4}
\end{equation}
The positive connected pair contribution partially cancels the negative fourth-order single-site term. It cannot be obtained from independent single-spin entropies in an effective longitudinal field.

\subsection*{B. High-field expansion: connected bond supports}
\label{supp:high}

For the complementary limit set $\lambda=J/h=1/x$. A sitewise Hadamard transformation, which preserves the SRE, takes the high-field reference into the same computational-basis vacuum. For an active bond set $c$ the restricted Hamiltonian becomes
\begin{equation}
 \frac{H_c^+}{h}=-\sum_{i\in V_c}Z_i-\lambda\sum_{(ij)\in E_c}X_iX_j.
 \label{su:highH}
\end{equation}
Only the chosen bonds occur, even if additional lattice bonds connect their endpoints. Isolated inactive spins have zero SRE; disconnected bond components factorize. The proper subclusters are therefore connected bond subgraphs rather than exclusively induced site subgraphs. The excitation denominator is $D_+(S)=2|S|$, and a bond $e$ toggles its two endpoint bits. The recursions are
\begin{equation}
\begin{aligned}
 \epsilon_n&=-\sum_{e\in E_c}A_{e,n-1},\\
 2|S|A_{S,n}&=\sum_{e\in E_c}A_{S\triangle e,n-1}+\sum_{j=1}^{n}\epsilon_j A_{S,n-j},\qquad S\ne\varnothing.
\end{aligned}
 \label{su:highrec}
\end{equation}
Only even-cardinality masks are reachable from the reference.

\textit{Support restriction.} With independent couplings $\lambda_e$, conjugation by $Z_i$ reverses the signs of all bonds incident to $i$. A monomial $\prod_e\lambda_e^{n_e}$ in $A_S$ therefore has incidence degree $D_i^{\rm inc}=\sum_{e\ni i}n_e$ congruent to $1_{i\in S}$ modulo two. The corresponding degree in an amplitude pair of difference $u$ is odd on $u$ and even elsewhere. In a fourth-moment term each marked vertex requires at least four incidences, and an unmarked active vertex requires at least two. The same logarithm-product argument as in the low-field proof applies with incidence degree in place of local degree. A connected bond support on $k$ vertices and grade $r$ must have at least $2k+2r$ incidences, whereas its perturbative degree $q$ supplies exactly $2q$. We obtain
\begin{equation}
 [\lambda^q y^r]W_c=0\quad(q<k+r),\qquad
 [\lambda^q y^r]M_c=0\quad(q<2r).
 \label{su:strongbound}
\end{equation}
All grades are even, since nonzero raw transverse masks have even cardinality. The uniform series is even in $\lambda$ on a bipartite lattice: conjugating by $Z_i$ on one sublattice reverses every nearest-neighbor bond coupling. On the triangular lattice odd powers are allowed by the same incidence rule.

An additional restriction follows from the same incidence parity. Regard a contributing monomial as a connected multigraph on the active bond support, with each bond repeated according to its multiplicity $n_e$. Every vertex has even degree. Euler's theorem implies that its support is covered by a closed walk of length $q=\sum_e n_e$. Conversely, the absence of such a walk of length at most the target order rules out the support. A tree with $b$ bonds requires at least $2b$ steps, while a simple cycle can contribute at its perimeter. The latter observation prevents replacing the high-field catalogue by a catalogue of trees, or truncating it at half the perturbative order in the number of vertices. For a target power $q_{\max}$, it suffices to retain $k\leq q_{\max}$ and even grades $r\leq\min(\lfloor q_{\max}/2\rfloor,q_{\max}-k)$, with the further closed-walk filter.

\textit{Bond-topology weights through fourth power.} The closed-walk condition leaves a single bond at second power, a three-cycle at third power, and a single bond, a two-bond path or a four-cycle at fourth power. A three-cycle is also included in the catalogue through fourth power, although its fourth-order weight will vanish below. A three-bond tree requires six steps. These are abstract active bond graphs, independent of the embedding lattice; in particular a chord of a cycle is absent unless it is an active bond.

For one bond the only nonvacuum mask is its endpoints, with gap 4. Equation~\eqref{su:highrec} gives $A_{e,1}=1/4$, $\epsilon_2=-1/4$, $A_{e,3}=-1/64$. From $n_2=1/16$, $n_4=-1/128$, $T=1/256$, Eq.~\eqref{su:M4} gives
\begin{equation}
 W_e^+(\lambda)=M_e^+(\lambda)=\frac{\lambda^2}{4}-\frac{3\lambda^4}{32}+O(\lambda^6).
 \label{su:highone}
\end{equation}
This also follows by mapping the even subspace $\{|00\rangle,|11\rangle\}$ by a Clifford to a logical qubit with Hamiltonian $-2Z-\lambda X$ and a stabilizer ancilla, yielding $Q_2=1-4\lambda^2/(4+\lambda^2)^2$.

For the two-bond path $P$ (vertices $1,2,3$), the first-order masks are $\{1,2\}$ and $\{2,3\}$, with amplitudes $1/4$. The two flips in either order reach $\{1,3\}$, whose denominator is also 4. The recurrence gives $A_{\{1,3\},2}=1/8$, $\epsilon_2=-1/2$, and $A_{e,3}=[1/8-(1/2)(1/4)]/4=0$ for either bond. Hence $n_2=1/8$, $n_4=1/64$, $T=1/128$. After subtracting the two one-bond subclusters,
\begin{equation}
\begin{aligned}
 M_P^+(\lambda)&=\frac{\lambda^2}{2}-\frac{5\lambda^4}{64}+O(\lambda^6),\\
 W_P^+(\lambda)&=M_P^+(\lambda)-2W_e^+(\lambda)=\frac{7\lambda^4}{64}+O(\lambda^6).
\end{aligned}
 \label{su:highpath}
\end{equation}
Each two-bond path has a unique central vertex. Its number of embeddings per site is $L(P)=\binom{z_{\rm nn}}2$; this counts active paths even when an inactive bond joins their endpoints.

For a three-cycle $\triangle$ every first-order bond amplitude is $1/4$. The other two bonds toggle a given bond mask into the other first-order masks. Hence $A_{e,2}=1/8$, $\epsilon_2=-3/4$, and $A_{e,3}=[2(1/8)-(3/4)(1/4)]/4=1/64$. This gives $n_2=3/16$, $n_3=3/16$, $n_4=9/128$ and $T=3/256$. Equation~\eqref{su:M4} and connected subtraction yield
\begin{equation}
\begin{aligned}
 M_\triangle^+&=\frac34\lambda^2+\frac34\lambda^3+\frac3{64}\lambda^4+O(\lambda^5),\\
 W_\triangle^+&=M_\triangle^+-3W_e^+-3W_P^+=\frac34\lambda^3+O(\lambda^5).
\end{aligned}
 \label{su:hightriangle}
\end{equation}
In particular the irreducible triangle weight has no fourth-order contribution.

Finally, consider a four-cycle (denoted $\square$ as an abstract bond graph) with vertices $1,2,3,4$ in cyclic order. There are four first-order bond masks with amplitude $1/4$. At second order the two opposite-corner masks can each be reached by two paths, with two orderings on each path. The full four-spin mask is reached by the two pairs of disjoint bonds, each in either order. The respective amplitudes are
\begin{equation}
 A_{\{1,3\},2}=A_{\{2,4\},2}=\frac{4(1/4)}4=\frac14,\qquad
 A_{\{1,2,3,4\},2}=\frac{4(1/4)}8=\frac18.
\end{equation}
For a first-order bond mask, toggling either neighboring bond accesses one opposite-corner mask, and toggling the opposite bond accesses the four-spin mask. The energy correction is $\epsilon_2=-1$, so
\begin{equation}
 A_{e,3}=\frac{1/4+1/4+1/8-1/4}{4}=\frac3{32},\qquad e\in\square.
\end{equation}
Thus $n_2=1/4$, $n_4=2(1/4)^2+(1/8)^2+8(1/4)(3/32)=21/64$, and $T=1/64$. Equation~\eqref{su:M4} gives $M_\square^+=\lambda^2+31\lambda^4/32+O(\lambda^6)$. There are four bonds and four two-bond paths; the three-bond subgraphs are trees contributing only from sixth power onward. Hence
\begin{equation}
 W_\square^+(\lambda)=M_\square^+(\lambda)-4W_e^+(\lambda)-4W_P^+(\lambda)+O(\lambda^6)=\frac{29\lambda^4}{32}+O(\lambda^6).
 \label{su:highsquare}
\end{equation}
Let $\mathcal L_\triangle$ and $\mathcal L_4$ be the numbers of distinct active three- and four-cycles per site, respectively, including distinct lattice orientations, but identifying different starting vertices and traversal directions of the same cycle. Combining Eqs.~\eqref{su:highone}, \eqref{su:highpath}, \eqref{su:hightriangle} and \eqref{su:highsquare},
\begin{equation}
\begin{aligned}
 m_2^+(\lambda)&=\frac{z_{\rm nn}}8\lambda^2+\frac34\mathcal L_\triangle\lambda^3\\
 &\quad+\left[-\frac{3z_{\rm nn}}{64}+\frac7{64}\binom{z_{\rm nn}}2+\frac{29}{32}\mathcal L_4\right]\lambda^4+O(\lambda^5).
\end{aligned}
 \label{su:highgeneral4}
\end{equation}
On bipartite lattices the remainder starts at $\lambda^6$. This formula separates coordination and loop-density dependence from lattice-independent finite-bond-graph weights.

\subsection*{C. Square- and triangular-lattice examples}
\label{supp:triloworder}

The square lattice has $z_{\rm nn}=4$, $\mathcal L_\triangle=0$ and $\mathcal L_4=1$. The triangular lattice has $z_{\rm nn}=6$, $\mathcal L_\triangle=2$ and $\mathcal L_4=3$. The latter counts elementary rhombi as active four-cycles, irrespective of an inactive diagonal. The bond and path multiplicities are respectively $(2,6)$ and $(3,15)$. Figure~\ref{sfig:smallclusters} illustrates the site and bond support conventions for the square lattice; the triangular example differs in its coordination and cycle counts, not in these conventions.

\begin{figure}[!htbp]
 \centering
 \begin{tikzpicture}[x=1cm,y=1cm,line width=.65pt, every node/.style={font=\small}]
  \tikzset{active/.style={circle,fill=black,inner sep=2.1pt},site/.style={circle,draw=black,fill=white,inner sep=1.9pt}}
  \node[anchor=west] at (-.65,1.34) {(a) Low field};
  \node[active] at (0,0) {}; \node at (0,-.55) {$L=1$};
  \draw (1.55,0)--(2.15,0); \node[active] at (1.55,0) {}; \node[active] at (2.15,0) {}; \node at (1.85,-.55) {$L=2$};
  \draw[gray!45,line width=.4pt] (3.15,-.75)--(3.15,1.47);
  \node[anchor=west] at (3.55,1.34) {(b) High field};
  \draw (3.9,0)--(4.5,0);\node[site] at (3.9,0) {};\node[site] at (4.5,0) {};\node at (4.2,-.55) {$L=2$};
  \draw (5.35,0)--(5.95,0)--(6.55,0);\node[site] at (5.35,0) {};\node[site] at (5.95,0) {};\node[site] at (6.55,0) {};
  \draw (5.65,.42)--(6.25,.42)--(6.25,1.02);\node[site] at (5.65,.42) {};\node[site] at (6.25,.42) {};\node[site] at (6.25,1.02) {};\node at (5.95,-.55) {$L=2+4$};
  \draw (7.55,0) rectangle (8.25,.7);\foreach \a/\b in {7.55/0,8.25/0,7.55/.7,8.25/.7}{\node[site] at (\a,\b) {};}
  \node at (7.9,-.55) {$L=1$};
 \end{tikzpicture}
 \caption{Square-lattice connected supports contributing through fourth order. (a) In the low-field expansion the active elements are sites (filled circles); all bonds between active sites enter the unperturbed Hamiltonian, and exterior bonds are represented by frozen fields. (b) In the high-field expansion the active elements are bonds (solid lines), and the vertices are their endpoints. The straight and bent two-bond paths have identical restricted Hamiltonians but different embedding counts. $L$ denotes embeddings per square-lattice site, with distinct rotations counted.}
 \label{sfig:smallclusters}
\end{figure}
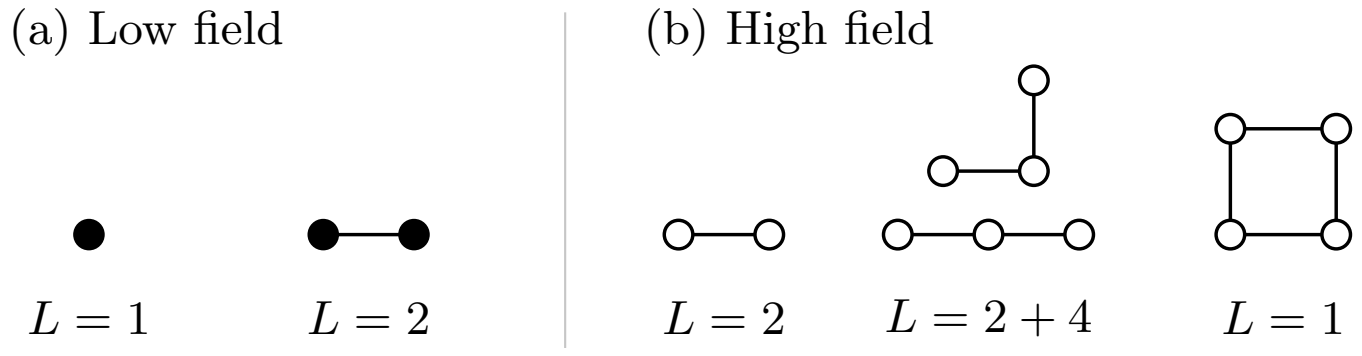

\textit{Ordered phase.} Inserting $z_{\rm nn}=4,6$ into Eq.~\eqref{su:lowgeneral4} (two and three pair embeddings per site) gives
\begin{align}
 m_{2,\square}^-(x)&=\frac{x^2}{16}-\frac{x^4}{576}+O(x^6),\label{su:lowfourth}\\
 m_{2,\triangle}^-(x)&=\frac{x^2}{36}-\frac{19x^4}{43200}+O(x^6).
 \label{su:trilowfourth}
\end{align}
Thus the leading low-field coefficient is reduced by the factor $4/9$ on the triangular lattice.

\textit{Disordered phase.} Substituting the bond and loop counts in Eq.~\eqref{su:highgeneral4} gives
\begin{align}
 m_{2,\square}^+(\lambda)&=\frac{\lambda^2}{2}+\frac{11\lambda^4}{8}+O(\lambda^6),\label{su:highfourth}\\
 m_{2,\triangle}^+(\lambda)&=\frac34\lambda^2+\frac32\lambda^3+\frac{261}{64}\lambda^4+O(\lambda^5).
 \label{su:trihighfourth}
\end{align}
The plaquette contributes $29/32$ to the square-lattice fourth-order coefficient $11/8$; without it the coefficient would be $15/32$. The triangular rhombi contribute $87/32$, exactly two-thirds of $261/64$. The cubic term $3\lambda^3/2$ detects the two triangular cycles per site. The leading high-field coefficient is enhanced by a factor $3/2$ on the triangular lattice. These results reproduce the first two even low-field and the first available high-field coefficients through fourth power in the exact tables of End Matter B and Sec.~III E. They also exhibit why the support enumeration must distinguish induced sites from active bonds and why bipartite parity cannot be imposed on the triangular high-field expansion.

\FloatBarrier
\section*{III. High-order implementation and exact arithmetic}
\label{supp:arithmetic}
The selection rules of Sec.~II reduce the calculation of each thermodynamic coefficient to a finite set of graphs. We describe their enumeration, the calculation of graded moments, and the integer aggregation that replaces repeated connected subtraction. We then derive the numerator and denominator bounds for exact rational reconstruction, giving the lattice-specific certificates separately. Throughout this section $Q$ is the maximum perturbative power, not the number of input coefficients. None of these operations involves information about the critical point or numerical simulations of the bulk system.

\subsection*{A. Graph enumeration and multiplicities}
\label{supp:graphs}

We first describe the construction of the complete families of active supports. In the low-field expansion the supports are induced site animals. Starting with one site, a connected animal is enlarged by adjoining a nearest neighbor outside the animal. Translation to a common origin and removal of duplicates produce fixed animals, i.e., shapes identified under translations but not under rotations or reflections. The restricted Hamiltonian \eqref{su:frozen} depends on the abstract induced adjacency graph, since the total coordination $z_{\rm nn}$ is fixed for the chosen lattice. Thus graph-isomorphic animals can be grouped, with $L(G)$ equal to the number of fixed animals of type $G$. Connected induced subgraphs are counted by vertex subsets; each occurrence, rather than each isomorphism class alone, contributes to $C_{HG}$ in Eq.~\eqref{su:cluster}. The site-growth procedure is exhaustive by induction: every connected finite graph with at least two vertices has a vertex whose removal leaves a connected graph (take a leaf of a spanning tree). Canonical translations and exact graph-isomorphism tests, not the graph hashes used to accelerate them, determine equality. For Bravais lattices each translation class has one placement per site, so grouping the classes gives the thermodynamic multiplicity.

For the high-field expansion a site animal only specifies the vertices available to a bond support. Let $H=(V,E)$ denote its induced adjacency graph, and $Q$ the maximum degree in $\lambda$. By the incidence-parity argument in Sec.~II B, every contributing monomial defines a connected even multigraph. Its distinct edges with odd multiplicity form an element $O$ of the binary cycle space of $H$; the remaining occupied edges form a set $T\subseteq E\setminus O$. The necessary and sufficient condition for the existence of an even multigraph of length at most $Q$ on a prescribed connected support is
\begin{equation}
 G=O\cup T,\qquad |O|+2|T|\leq Q,\qquad G\text{ connected and spanning on }V.
 \label{su:Euler}
\end{equation}
Necessity follows by reducing positive odd and even multiplicities to one and two, respectively. Conversely these multiplicities give even incidence at every vertex, so Euler's theorem provides a closed walk covering $G$. This criterion concerns eligibility, not the nonvanishing of the resulting entropy weight. Enumerating the cycle space and the complementary edge sets, and removing duplicate $G$, avoids generating bond supports whose minimum closed-walk length exceeds $Q$. Each distinct support on a fixed site animal contributes once to the embedding multiplicity of its abstract bond graph.

An equivalent construction, used for the larger triangular-lattice censuses, avoids repeated enumeration of individual tours. For a connected bond graph $G$, let $\partial G$ be the set of its odd-degree vertices and let $\partial T$ be the corresponding set for an edge subset $T\subseteq E_G$. A minimum covering tour has length
\begin{equation}
 \ell_{\min}(G)=|E_G|+\min_{T\subseteq E_G:\,\partial T=\partial G}|T|.
 \label{su:mincover}
\end{equation}
Indeed each edge is used once or twice in a minimum even multigraph, by the reduction leading to Eq.~\eqref{su:Euler}. The doubled edges supply precisely the parity correction $T$; the undoubled edges form an even subgraph and decompose into edge-disjoint simple cycles. Conversely the union of such cycles and doubled bonds, with connected support, supplies an admissible tour. A particular parity correction plus the binary cycle space generates all possible corrections, so minimizing cardinality with an edge-order tie break gives a unique doubled set. A deterministic cycle decomposition of the remainder makes the covering representation unique. The canonical representation is generated by growing ordered cycle unions at unprocessed vertices; connectivity ensures that unused cycles or doubled edges meet the occupied union until it is complete. Counting only this representation prevents duplicates. Parallel partition details are in the code.

For the triangular Bravais lattice the three axial coordinate widths can be ordered using the point group of order 12. A closed tour of length at most $Q$ has total variation at most $2Q$ in the three coordinates, at least twice the sum of their widths; the smallest width is consequently at most $\lfloor Q/3\rfloor$. Each width is also at most $\lfloor Q/2\rfloor$. These bounds justify the coordinate-window pruning in the cycle enumeration. After translation and point-group canonicalization, a representative with stabilizer of size $s$ contributes $12/s$ distinct translated shapes; graph-isomorphic bond sets are then aggregated. Thus neither the choice of a particular tour nor the use of spatial symmetry changes the embedding count.

For the square lattice at $Q=20$, the induced-site census through 15 vertices is used directly. Larger site supports are obtained from all length-20 closed lattice walks rooted at the lexicographically smallest occupied site, retaining backtracking steps and deduplicating the visited site sets. This enumeration is exhaustive for eligible supports: a shorter even walk may be extended to length 20 by inserting immediate reversals without changing the support. Applying Eq.~\eqref{su:Euler} yields 34,338 eligible bond graph types. The independent enumeration of bond sets at 18, 19, and 20 vertices gives $1\,340\,646$, $472\,484$, and $81\,826$ embeddings per site, respectively, in agreement with the walk-based construction. The induced-site census through 15 vertices is an input to this calculation, rather than an independently repeated enumeration.

The grade selection in Eqs.~\eqref{su:weakbound} and \eqref{su:strongbound} must be applied to the logarithm, not to the individual Pauli masks. For example, at $x^{26}$ the low-field calculation requires grades $0\leq r\leq\min(6,13-k)$ for each $k$-site graph. There are 8,740 connected graph types and 14,111 graph-grade pairs at this order. The restriction to even grades on the high-field side follows from bond-flip parity on both lattices. It does not imply even perturbative powers on the triangular lattice. The grade restriction is applied in addition to the Eulerian-support filter, before computing the aggregate weights. The corresponding triangular-lattice censuses are reported in Sec.~III E.

\subsection*{B. Evaluation of the finite-cluster polynomials}
\label{supp:polynomials}

The purpose of the polynomial evaluation is to obtain $[g^q y^r]M_G$ without constructing the full tensor of Pauli expectation values. The wavefunction recursions of Sec.~II are evaluated in the spin-mask basis. For a bond graph let $d_G(S)$ denote the shortest number of bond flips whose net mask is $S$; masks outside the reachable sector are omitted. Every amplitude satisfies $A_{S,n}=0$ for $n<d_G(S)$. A stronger truncation follows from the moment structure. Every term in the fourth Pauli moment contains eight amplitudes with masks $S_1,\ldots,S_8$ whose XOR is zero. Since $d_G$ is a word metric on the reachable mask group,
\begin{equation}
 d_G(S_i)\leq\sum_{j\ne i}d_G(S_j),\qquad
 \sum_{j=1}^8 n_j\geq n_i+d_G(S_i).
 \label{su:distancecut}
\end{equation}
The same bound holds for the norm, where the masks occur in identical pairs. Consequently $A_{S,n}$ is needed through degree $Q$ only if $n+d_G(S)\leq Q$. The recurrence respects this truncation: a bond flip changes the word distance by at most one, and energy terms lower the perturbative degree without changing the mask. No needed amplitude is thereby removed.

For the real TFIM amplitudes the raw sector polynomial is obtained from the quotient convolution in Eq.~\eqref{su:quotient}. If $q_u(w;g)=(\bar f_u*\bar f_u)(w;g)$, its squared sum through degree $Q$ requires the pairings of coefficient arrays $q_{u,i}$ and $q_{u,j}$ with $i+j\leq Q$. High-degree arrays need only be evaluated on masks having a nonzero complementary low-degree coefficient. The grade restriction also limits the transverse masks needed before expanding the logarithm \eqref{su:log}. For graph automorphisms preserving the restricted Hamiltonian, the $R_u$ are constant on the mask orbits and are multiplied by their orbit sizes. These reductions preserve the exact coefficient of every retained grade. Dense Walsh transforms and uncompressed scalar modular recursions on representative graphs provide checks independent of the sparse convolution and orbit reductions.

\subsection*{C. Transposed connected subtraction}
\label{supp:transpose}

The connected-subtraction problem is triangular, but its explicit matrix can be much larger than the raw moment catalogue. For a fixed grade $r$ write $M_r(G)=[y^r]M_G$ and let $C_{HG}$ count the connected occurrences of $G$ in $H$. Restrict the matrix to the eligible supports at the target order and grade. The connected weights satisfy $\boldsymbol M_r=C\boldsymbol W_r$ modulo powers above the target. For the embedding vector $\boldsymbol L=(L(G))_G$ one may instead solve
\begin{equation}
 C^{\mathsf T}\boldsymbol w_r=\boldsymbol L,\qquad
 \boldsymbol L^{\mathsf T}\boldsymbol W_r=\boldsymbol w_r^{\mathsf T}\boldsymbol M_r .
 \label{su:transpose}
\end{equation}
Unit triangularity makes $\boldsymbol w_r$ an integer vector. This is the dual form of connected subtraction: the thermodynamic-limit coefficient is evaluated as a single weighted sum of raw cluster coefficients. The fourth-order ungraded example of Sec.~II B illustrates the identity. For a bond $e$, path $P$, and square $\square$, ordered by edge count, the subgraph matrix and embedding vector are
\begin{equation}
 C=\begin{pmatrix}1&0&0\\2&1&0\\4&4&1\end{pmatrix},\qquad
 \boldsymbol L=\begin{pmatrix}2\\6\\1\end{pmatrix},\qquad
 \boldsymbol w=\begin{pmatrix}-6\\2\\1\end{pmatrix}.
\end{equation}
Subgraphs whose weights start above fourth order have been suppressed. The result $m_2^+=-6M_e+2M_P+M_\square+O(\lambda^6)$ gives the same $11/8$ coefficient as explicit connected subtraction.

At high order the transpose weights can be constructed without storing $C$. Let $\mathcal C_j(H)$ be the formal sum of connected $j$-bond subgraphs of $H$, with isomorphic occurrences added. If $m_H=|E_H|>j$, then
\begin{equation}
 (m_H-j)\mathcal C_j(H)=\sum_{e\in E_H}\sum_{K\in\mathrm{comp}(H-e)}\mathcal C_j(K).
 \label{su:delete}
\end{equation}
Indeed each connected $j$-bond occurrence survives exactly $m_H-j$ edge deletions; after a deletion it belongs to a unique connected component. At $m_H=j$, the formal sum consists of $H$ itself. This recurrence generates an acyclic graph of successive deletions, including intermediate supports that are not eligible at the target order but have eligible descendants.

In descending target edge count $j$, the weights on larger graphs are already determined by Eq.~\eqref{su:transpose}. Their contributions to $\mathcal C_j$ can be propagated along the deletion graph. Multiplication by $(Q-j)!$ permits the propagation to be carried out in integer arithmetic: every descending path encounters distinct factors $m_H-j$ between 1 and $Q-j$, whose product divides this factorial. At edge count $j$ the factorial is removed and the accumulated contributions are subtracted from the corresponding entries of $\boldsymbol L$. This implements the triangular back substitution of $C^{\mathsf T}\boldsymbol w_r=\boldsymbol L$ for either lattice. For the square-lattice high-field calculation at $Q=20$ the deletion graph has 176,976 nodes. Of the 34,338 eligible graph types, 32,450 have a nonzero weight in at least one grade, giving 119,715 graph-grade pairs in the final aggregate. All required pairs are included; the transpose equation is checked independently modulo $2^{61}-1$ in each grade.

\subsection*{D. Rational reconstruction and certification}
\label{supp:cert}

We distinguish exact evaluation of a truncated polynomial from numerical estimation of its coefficients. In a prime field the recursions, convolutions, logarithmic series and connected subtraction are algebraic operations, provided every denominator is invertible. Let $c_q$ denote a thermodynamic coefficient, $D_q$ a common denominator and $B_q$ an integer bound with $N_q=D_q c_q\in\mathbb Z$ and $|N_q|\leq B_q$. For distinct reconstruction primes $p_i$ coprime to $D_q$ and to all intermediate divisors, compute $r_{q,i}=c_q\bmod p_i$. The Chinese remainder theorem determines $N_q$ modulo $P=\prod_i p_i$ from $N_q\equiv D_q r_{q,i}\pmod{p_i}$. If $P>2B_q$, there is at most one allowed signed representative: any two representatives would differ by a nonzero multiple of $P$, yet by at most $2B_q$. Reducing $N_q/D_q$ gives the exact fraction. An additional prime tests the calculation but does not replace either the bound or completeness of the support sum.

For either TFIM limit, take $D_0$ to be the least common multiple of the positive excitation gaps on the retained graphs. The amplitude recursion gives a denominator dividing $D_0^n$ at degree $n$ and an energy denominator dividing $D_0^{n-1}$. Walsh orthogonality leaves integer combinatorial prefactors in the norm and raw fourth moment. Their nonconstant parts start at degree two, including when odd powers are allowed. The logarithm at degree $q$ thus uses denominators $j\leq\lfloor q/2\rfloor$. A sufficient common denominator is $D_0^q\operatorname{lcm}(1,\ldots,\lfloor q/2\rfloor)$; tighter bounds are obtained below by retaining information about the excitation mask. The connected subtraction only uses integer weights.

\textit{Square-lattice certificate.}

For the square-lattice computation at $Q=20$ on a bond graph, every reachable nonempty mask has even cardinality, and the gaps $2|S|$ divide $D_0=\operatorname{lcm}(4,8,\ldots,40)=10080$. Induction in Eq.~\eqref{su:highrec} gives $\operatorname{den}(A_{S,n})\mid D_0^n$, with $\operatorname{den}(\epsilon_n)\mid D_0^{n-1}$. A product of amplitudes of total degree $q$ therefore has denominator dividing $D_0^q$. After Walsh orthogonality the raw moment polynomials have integer combinatorial prefactors, and the logarithmic expansion at degree 20 contains at most ten factors because the norm and raw moments are even in $\lambda$ and $\mathcal N(0)=R(0,y)=1$ for every grade variable $y$. Integer cluster multiplicities preserve these bounds. A common denominator for $a_{10}$ is thus
\begin{equation}
 D_{\rm CRT}=D_0^{20}\operatorname{lcm}(1,2,\ldots,10).
 \label{su:denominator}
\end{equation}

For the numerator bound, let $E$ be the number of bonds of a graph and $\ell_n$ an integer majorant of $\sum_S|A_{S,n}|$. Since the smallest nonzero gap is four and $|\epsilon_j|\leq\ell_{j-1}$, the recurrence implies the coefficientwise bound
\begin{equation}
 \ell_0=1,\qquad \ell_n=\left\lceil\frac{E\ell_{n-1}+\sum_{2\leq j<n,\;j\,\mathrm{even}}\ell_{j-1}\ell_{n-j}}{4}\right\rceil .
 \label{su:majorant}
\end{equation}
The term $j=n$ does not contribute to nonempty masks, and odd energy corrections vanish by bipartiteness. Set $\mathcal L(\lambda)=\sum_{n=0}^{20}\ell_n\lambda^n$. The norm is majorized by $\mathcal L^2$ and the raw fourth moment, with absolute coefficients summed over transverse masks, by $\mathcal L^8$. In the latter bound each ordered eight-amplitude tuple can fix at most one common transverse mask and survives the normalized Walsh sum with coefficient at most one. For $U_j$ the positive even-degree part of $\mathcal L^j$ with its constant removed, the logarithms then give
\begin{equation}
 B_E=[\lambda^{20}]\sum_{i=1}^{10}\frac{4U_2^i+U_8^i}{i},\qquad
 \sum_r\left|[\lambda^{20}]M_r(G)\right|\leq B_{E_G}.
\end{equation}
The convolution in grade is bounded here by summing absolute coefficients, so the estimate also applies when logarithmic grades exceed the number of sites. The sector-dependent transpose weights sharpen the global bound to
\begin{equation}
 |D_{\rm CRT}a_{10}|\leq B_{\rm int}=\left\lceil D_{\rm CRT}\sum_G B_{E_G}\max_r|w_r(G)|\right\rceil .
 \label{su:bound}
\end{equation}
All bounds in Eqs.~\eqref{su:denominator}--\eqref{su:bound} use integers or rationals, with no floating-point estimate of a cancellation.

The eight prime fields and residues are supplied in the reproducibility package (square high-field CRT certificate). All are coprime to $D_{\rm CRT}$. Applying the signed reconstruction above gives $a_{10}$ in Table~\ref{tab:highcoeff}, with uniqueness margin $P_{\rm CRT}/(2B_{\rm int})=576.7355\ldots$. All nine lower coefficients agree in each field, and two independent summation implementations reproduce the residue vector. These checks complement the bound and presume completeness of the graph catalogue and correctness of the raw moments.

For the square-lattice low-field series, exact rational connected subtraction supplies the coefficients through $s_{12}$ in Table~\ref{tab:coeff}. In particular the reported $s_{12}$ has reduced denominator $2^{93}3^{28}5^{18}7^{15}11^9 13^6$. Independent modular evaluation of all 3,290 graph types and 5,391 grade records at order $x^{24}$ gives $s_{12}\equiv98\pmod{101}$ and $80\pmod{103}$, reproducing the lower eleven coefficients and all support zeros in both fields. For this coefficient the previously retained numerator prefix and denominator leave only a finite set of candidate fractions; these checks identify the unique candidate in that set, not an unrestricted rational reconstruction from the two small primes. At order $x^{26}$ the amplitude and moment polynomials are evaluated in binary128 arithmetic, followed by higher-precision accumulation and subtraction. The independently known lower coefficients provide a numerical consistency check, but no rigorous interval bound is available for $s_{13}$; the distinction between the rational and numerical entries is maintained in Table~\ref{tab:coeff}. The exact series and its verification data thus do not depend on the continuation developed below.

\subsection*{E. Triangular-lattice exact series and certification}
\label{supp:triexact}
The same site and bond restrictions apply with $z_{\rm nn}=6$ and a triangular Bravais lattice. Odd cycles are retained, and the high-field energy recurrence includes odd orders. The nonconstant norm and raw moment start at degree two but need not be even. We use the enumeration in Sec.~III A and the integer aggregation in Sec.~III C; the following bounds specialize the common reconstruction method to the final triangular-lattice calculations.

\textit{Low field.} For $Q=20$, site supports have at most ten vertices. The gap census $2z_{\rm nn}|S|-4e_c(S)$ gives $D_0=931170240$ and minimum gap 12. The integer majorant in Eq.~\eqref{su:majorant} applies with $E$ replaced by 10 (the maximum number of site flips available at a step) and the denominator 4 replaced by 12. Only even energy coefficients occur. Use the positive even-degree parts $U_2,U_8$ of $\mathcal L^2,\mathcal L^8$ to form
\begin{equation}
 B(q)=[x^q]\sum_{j=1}^{\lfloor q/2\rfloor}\frac{4U_2^j+U_8^j}{j},\qquad
 D_q=2^{10}D_0^q\operatorname{lcm}(1,\ldots,q/2)
 \quad(q\text{ even}).
\end{equation}
The extra $2^{10}$ is a conservative factor in the stored denominator, not needed after exact Walsh normalization. The sum of the maximum absolute grade weights is $W=\sum_G\max_r|w_r(G)|=7250896$; hence $B_q=\lceil D_q W B(q)\rceil$. All gap and grade-weight sums are evaluated on the archived catalogue. The reconstruction uses 24 primes and two additional prime checks.

\textit{High field.} A tighter common denominator for the larger bond graphs is obtained by keeping track of the half-cardinality $h_S=|S|/2$. By Eq.~\eqref{su:distancecut}, an amplitude of degree $n$ can be retained only for $h_S\leq\min(n,Q-n)$, since each bond flip changes at most two spins. Write $v_{n,h}$ for an upper bound on the exponent of a prime $p_0$ in the amplitude denominator at degree $n$ and half-cardinality $h$. Initialize $v_{0,0}=0$ and all absent entries to $-\infty$ (the zero amplitude). For $h>0$ the recurrence is
\begin{equation}
 v_{n,h}=v_{p_0}(4h)+\max\left\{\max_{j=h-1,h,h+1}v_{n-1,j},\ \max_{2\leq j<n}(v_{j-1,1}+v_{n-j,h})\right\}.
 \label{su:padictri}
\end{equation}
Here $v_{p_0}(k)$ is the prime valuation of the integer $k$; entries outside the retained range are omitted. This follows because bond flips change $h$ by at most one, the energy coefficient at order $j$ is a sum of half-cardinality-one amplitudes at order $j-1$, and the nonzero gap is $4h$. Products add denominator exponents and sums take their maximum. Let $v_n=\max_h v_{n,h}$. The denominator exponents for the norm and fourth moment are bounded by the twofold and eightfold max-plus convolutions of $v_n$ over perturbative degree, respectively. Remove their degrees zero and one and take successive max-plus powers through $\lfloor q/2\rfloor$, adding $v_{p_0}(j)$ for the $j$th logarithm term. The largest resulting exponent is used for $p_0$ in $D_q$. Repeating over the prime factors of the gaps and logarithm divisors gives the denominator in the stored certificate. All these operations are integer operations.

For the numerator, the Euclidean norms of the intermediate-normalized amplitude vectors give a sharper bound than the sum of their absolute entries. For a graph with $E$ bonds choose a rational $u_E\geq\sqrt E$ (the implementation uses $(1+\lfloor1000\sqrt E\rfloor)/1000$). Let $\ell_n$ now majorize the Euclidean norm of the degree-$n$ vector. Since $\|A_1\|_2=\sqrt E/4$, $|\epsilon_j|\leq\sqrt E\,\ell_{j-1}$, the perturbation norm is at most $E$, and the inverse excited-state gap norm is at most $1/4$, it suffices to set
\begin{equation}
 \ell_0=1,\quad\ell_1=u_E/4,\qquad
 \ell_n=\frac E4\ell_{n-1}+\frac{u_E}4\sum_{j=2}^{n-1}\ell_{j-1}\ell_{n-j}\quad(n\geq2).
 \label{su:l2majorant}
\end{equation}
The sum includes odd $j$. For any vectors $a,b$ on $k$ qubits, Pauli orthogonality and Cauchy--Schwarz give
\begin{equation}
 \frac1{2^k}\sum_P|\langle a|P|b\rangle|^4\leq\|a\|_2^4\|b\|_2^4.
\end{equation}
H\"older's inequality over the four amplitude pairs bounds each eight-linear Pauli term, summed in absolute value over transverse grades, by the product of the eight vector norms. Put $S(\lambda)=\sum_{n\geq1}\ell_n\lambda^n$. Orthogonality to the vacuum makes the norm minus one majorized by $U_2=S^2$. Terms linear in the nonvacuum amplitude vanish also in the raw moment: only diagonal Paulis have a nonzero vacuum expectation and their vacuum-to-excited matrix elements vanish. Its nonconstant part is therefore majorized by $U_8=\sum_{i=2}^{8}\binom8i S^i$. Define $B_E(q)=[\lambda^q]\sum_{j=1}^{\lfloor q/2\rfloor}(4U_2^j+U_8^j)/j$. The global bound is
\begin{equation}
 B_q=\left\lceil D_q\sum_G B_{E_G}(q)\max_r|w_r(G)|\right\rceil .
 \label{su:tribound}
\end{equation}
The degree bounds, sums and rational square-root upper bounds are evaluated without floating-point cancellations. The order-17 modular sum uses 16 disjoint graph batches in 15 prime fields (14 for reconstruction and one held out). Some batches evaluate products of distinct primes in composite rings; reduction to each constituent prime is exact because every divisor is a unit. The archived batch manifests distinguish the two integer implementations and require every graph batch exactly once. The reconstructed fractions reproduce all earlier coefficients in every field and the held-out residue at the new power.

The counts below refer to translated supports before graph-isomorphism grouping. At order 17 the catalogue contains all 26,705 order-16 graph classes with unchanged covering lengths and embedding multiplicities. At order 12 the independent walk and cycle constructions agree. These are regression tests of the implementation, not a second enumeration of the entire final catalogue. The certificates establish uniqueness of the fractions conditional on the support rules, the bounds, and the correctness of the computed residues.

\begin{table}[!htbp]
\centering
\caption{Triangular-lattice computational census at the final certified powers. CRT margins are $P_{\rm CRT}/(2B_{\rm int})$ at the indicated power.}
\label{stab:tricert}
\begin{tabular}{lrr}
\hline\hline
 & Low field & High field\\\hline
Maximum power & 20 & 17\\
Nonzero coefficients & 10 & 16\\
Connected graph classes & 2129 & 70637\\
Translated supports & 461430 & 560046801\\
Reconstruction primes & 24 & 14\\
CRT margin & $3.75\times10^7$ & $6.72\times10^3$\\
Held-out prime check & passed & passed\\\hline\hline
\end{tabular}
\end{table}
Tables~\ref{stab:trilow} and \ref{stab:trihigh} give the exact coefficients, with $m_{2,\triangle}^- =\sum_{n=1}^{10}s_n^\triangle x^{2n}+O(x^{22})$ and $m_{2,\triangle}^+=\sum_{q=2}^{17}a_q^\triangle\lambda^q+O(\lambda^{18})$. The high-field index $q$ is the actual power, not an even-order index. Table~\ref{stab:tricert} summarizes the census and reconstruction at the maximum powers. Power 18 on the high-field side is not included: enumeration is complete but the modular sum is not. No approximated coefficient is used in the triangular series.

\begin{table}[!htbp]
\centering
\caption{Exact triangular-lattice low-field coefficients $s_n^\triangle$ at power $2n$. For long numerators concatenate the digit strings on consecutive lines within the same entry.}
\label{stab:trilow}
\small
\setlength{\tabcolsep}{5pt}
\begin{tabular}{rll}
\hline\hline
Power & Signed numerator & Denominator\\\hline
2 & $1$ & $2^{2}\,3^{2}$\\
4 & $-19$ & $2^{6}\,3^{3}\,5^{2}$\\
6 & $3047$ & $2^{8}\,3^{7}\,5^{3}\,7^{2}$\\
8 & $-2680698437$ & $2^{18}\,3^{9}\,5^{4}\,7^{4}$\\
10 & $-948132260339590283$ & $2^{28}\,3^{14}\,5^{6}\,7^{6}\,11^{2}$\\
12 & $-41790665665946243511666986893$ & $2^{38}\,3^{18}\,5^{8}\,7^{7}\,11^{4}\,13^{2}$\\
14 & $-746155685690417281683456192537690062897$ & $2^{48}\,3^{21}\,5^{9}\,7^{10}\,11^{6}\,13^{4}$\\
16 & $\begin{gathered}-10000374965794054710006916778286323724993329751\\[-2pt]499013527\end{gathered}$ & $2^{58}\,3^{26}\,5^{12}\,7^{12}\,11^{8}\,13^{6}\,17^{3}$\\
18 & $\begin{gathered}-22123557705783031293684100669082746750638512515\\[-2pt]4423814034871029427481901\end{gathered}$ & $2^{68}\,3^{30}\,5^{13}\,7^{14}\,11^{10}\,13^{8}\,17^{5}\,19^{3}$\\
20 & $\begin{gathered}-13409919884420273985268934146792959586763264698\\[-2pt]26250024637107967372773111573858831783\end{gathered}$ & $2^{78}\,3^{30}\,5^{16}\,7^{16}\,11^{11}\,13^{9}\,17^{7}\,19^{5}$\\
\hline\hline
\end{tabular}
\end{table}
\begin{table}[!htbp]
\centering
\caption{Exact triangular-lattice high-field coefficients $a_q^\triangle$ at power $q$.}
\label{stab:trihigh}
\small
\setlength{\tabcolsep}{5pt}
\begin{tabular}{rll}
\hline\hline
Power & Signed numerator & Denominator\\\hline
2 & $3$ & $2^{2}$\\
3 & $3$ & $2$\\
4 & $261$ & $2^{6}$\\
5 & $387$ & $2^{5}$\\
6 & $321$ & $2^{3}$\\
7 & $71511$ & $2^{9}$\\
8 & $1039627$ & $2^{11}$\\
9 & $46703359$ & $2^{13}\,3$\\
10 & $86006330477$ & $2^{18}\,3^{2}\,5$\\
11 & $67300365851$ & $2^{18}\,3^{2}$\\
12 & $308359054103935$ & $2^{25}\,3^{4}$\\
13 & $3730481601215161$ & $2^{25}\,3^{5}$\\
14 & $51148556563423306087$ & $2^{30}\,3^{6}\,5\,7$\\
15 & $1204967311943820112687$ & $2^{33}\,3^{6}\,5^{2}$\\
16 & $1804478331956548387521277$ & $2^{36}\,3^{8}\,5^{3}$\\
17 & $16140614016278850877620917$ & $2^{41}\,3^{7}\,5^{2}$\\
\hline\hline
\end{tabular}
\end{table}

\FloatBarrier
\section*{IV. Replica defects and critical scaling}
\label{supp:defect}
The exact Pauli-moment representation makes the entropy an excess free energy of a planar junction between Ising replicas. We derive the local junction constraint and its symmetry, then discuss candidate boundary fixed points and the resulting scaling laws.

\subsection*{A. The replica partition function}
\label{supp:partition}

For the second SRE the four copies of each Pauli operator have trivial overall phase in the Pauli product. In particular $X^{\otimes4}$ and $Z^{\otimes4}$ commute, and their product is $Y^{\otimes4}$. It follows that
\begin{equation}
 \sum_{P=I,X,Y,Z}P^{\otimes4}=4\Pi,
 \qquad \Pi=\frac{(1+X^{\otimes4})(1+Z^{\otimes4})}{4},
 \qquad \Pi^2=\Pi.
 \label{su:localprojector}
\end{equation}
With $\mathcal P=\prod_i\Pi_i$, the pure-state moment is $Q_2=2^N\langle\psi^{\otimes4}|\mathcal P|\psi^{\otimes4}\rangle$. This identity holds for any normalized pure qubit state, including complex amplitudes. Neither the local projector nor its normalization depends on the spatial lattice. The factor $2^N$ is essential for the normalization.

To construct the Euclidean representation, take a boundary state $|b\rangle$ with nonzero overlap with the ground-state branch under consideration and define $|\psi_T\rangle=e^{-TH}|b\rangle/\sqrt{\langle b|e^{-2TH}|b\rangle}$. With $H^{(4)}=\sum_{a=1}^4 H_a$, the partition functions
\begin{equation}
 Z_\Pi(T)=\langle b^{\otimes4}|e^{-TH^{(4)}}\mathcal P e^{-TH^{(4)}}|b^{\otimes4}\rangle,
 \qquad Z_{\rm ref}(T)=\langle b|e^{-2TH}|b\rangle^4
\end{equation}
 give the entropy as
\begin{equation}
 m_2=-\ln2-\lim_{N\to\infty}\frac{1}{N}\lim_{T\to\infty}\ln\frac{Z_\Pi(T)}{Z_{\rm ref}(T)} .
 \label{su:seamfreeenergy}
\end{equation}
For a fixed finite-volume Hamiltonian the projection selects its ground state. To obtain the symmetry-broken branch one instead uses a compatible symmetry-breaking prescription, as in Sec.~II A, before taking the thermodynamic limit; a change of $|b\rangle$ alone does not generally select that branch in an unmodified finite system. The bulk free energies cancel in the ratio, leaving an excess free energy associated with the area of the projector plane rather than the Euclidean volume. This is the two-spatial-dimensional counterpart of the replica boundary construction in Ref.~\cite{hoshino}.

For either spatial lattice in the ferromagnetic TFIM, a Trotter time step $\delta$ gives ferromagnetic spatial bonds $K_s=\delta J$ and temporal bonds $K_t=\tfrac12\ln\coth(\delta h)$, since the one-spin transfer matrix element of $e^{\delta hX}$ is proportional to $e^{K_t ss'}$. In the limit $\delta\to0$ this gives four anisotropic three-dimensional classical Ising replicas, with one common insertion at imaginary time zero. We use $\tau=(x-x_c)/x_c$ only for the reduced field; the Euclidean time coordinate is denoted $t_E$. The unperturbed reference seam is transparent, not a set of independent free surfaces. The ratio subtracts the bulk and outer-boundary contributions with the same bulk Hamiltonian and boundary-sector prescription; it is the excess due to changing the central constraint. Folding the numerator and reference geometries at $t_E=0$ gives eight half-spaces, with different boundary constraints in the two partition functions. A cross section of the construction is shown in Fig.~\ref{sfig:fold}.

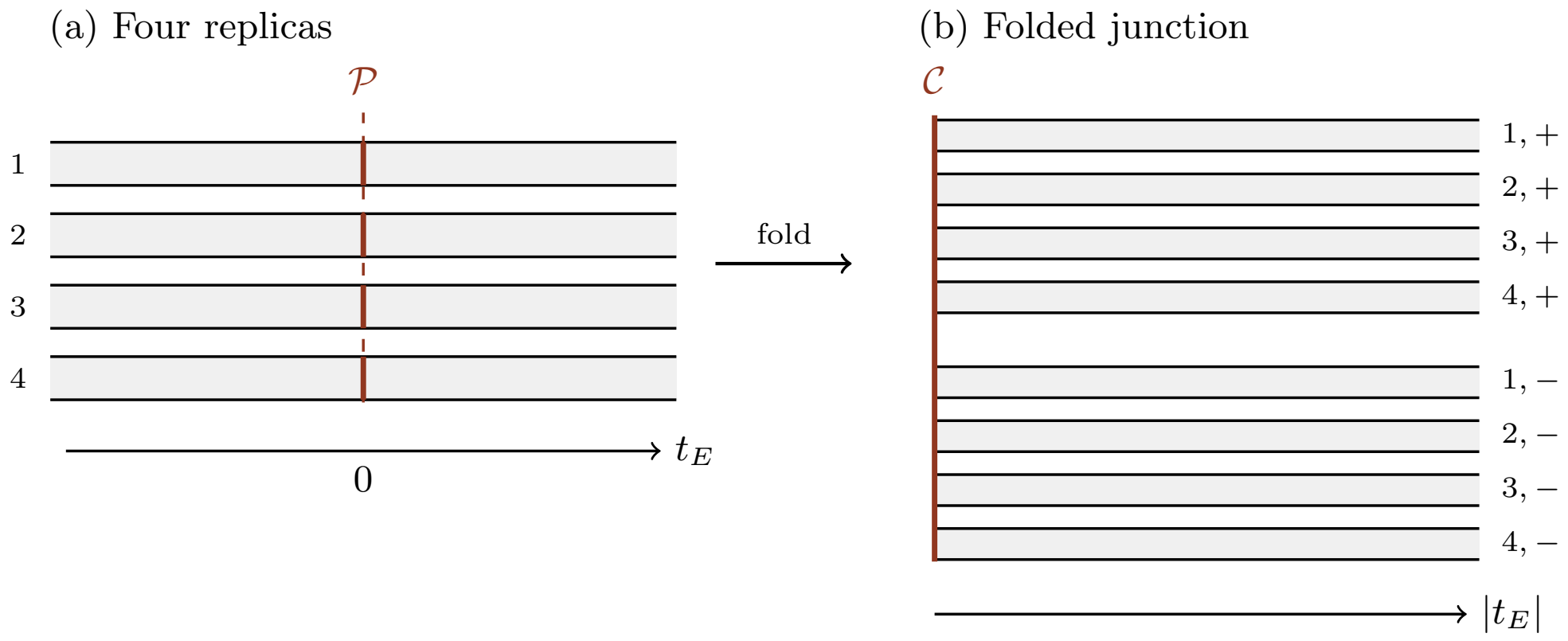
\begin{figure}[!htbp]
 \centering
 \begin{tikzpicture}[x=1.30cm,y=1.12cm,line width=.65pt,every node/.style={font=\small}]
  \definecolor{seam}{RGB}{145,55,32}
  \node[anchor=west] at (-.1,2.52) {(a) Four replicas};
  \node[anchor=west] at (5.45,2.52) {(b) Folded junction};
  \foreach \k in {1,2,3,4}{
    \pgfmathsetmacro{\yy}{2.05-.53*\k}
    \fill[black!6] (0,\yy-.16) rectangle (4.0,\yy+.16);
    \draw (0,\yy-.16)--(4,\yy-.16) (0,\yy+.16)--(4,\yy+.16);
    \draw[seam,line width=1.3pt] (2,\yy-.16)--(2,\yy+.16);
    \node[anchor=east,font=\scriptsize] at (-.06,\yy) {$\k$};
  }
  \draw[seam,dashed] (2,-.25)--(2,1.90);
  \node[seam,anchor=south] at (2,1.94) {$\mathcal P$};
  \draw[->] (.1,-.61)--(3.9,-.61) node[right] {$t_E$};
  \node[anchor=north] at (2,-.62) {$0$};
  \draw[->,line width=.8pt] (4.25,.78)--(5.12,.78);
  \node[font=\scriptsize,above] at (4.69,.82) {fold};
  \foreach \k in {1,2,3,4}{
    \pgfmathsetmacro{\ya}{2.13-.40*\k}
    \pgfmathsetmacro{\yb}{.30-.40*\k}
    \foreach \yy in {\ya,\yb}{
      \fill[black!6] (5.65,\yy-.115) rectangle (9.13,\yy+.115);
      \draw (5.65,\yy-.115)--(9.13,\yy-.115) (5.65,\yy+.115)--(9.13,\yy+.115);
    }
    \node[anchor=west,font=\scriptsize] at (9.18,\ya) {$\k,+$};
    \node[anchor=west,font=\scriptsize] at (9.18,\yb) {$\k,-$};
  }
  \draw[seam,line width=1.3pt] (5.65,-1.43)--(5.65,1.88);
  \node[seam,anchor=south] at (5.65,1.94) {$\mathcal C$};
  \draw[->] (5.65,-1.82)--(9.05,-1.82) node[right] {$|t_E|$};
 \end{tikzpicture}
 \caption{Imaginary-time cross sections of the replica geometry. (a) Four bulk replicas are independent away from the projector plane at $t_E=0$. (b) Folding sends the negative-time half of each replica to a second copy on the positive half-space. The signs on the copy labels distinguish the original positive- and negative-time halves. The eight boundary spin variables at each spatial site obey the binary code constraint $\mathcal C$ of Eq.~\eqref{su:codeword}. The strips denote bulk half-spaces with the two spatial coordinates suppressed; the junction is two-dimensional.}
 \label{sfig:fold}
\end{figure}

\subsection*{B. Exact local constraint and boundary symmetry}
\label{supp:code}

Let $\boldsymbol s$ and $\boldsymbol s'$ be the four Ising spins immediately before and after the projector. The first factor in Eq.~\eqref{su:localprojector} either preserves or reverses all four spins, whereas the second projects onto even binary parity. Thus the local matrix element \eqref{eq:code} is $1/2$ on the configurations with $\prod_a s_a=1$ and $\boldsymbol s'=\pm\boldsymbol s$, and zero otherwise. Writing the two sets of signs as $(-1)^{v_a}$ and $(-1)^{v'_a}$, the allowed folded boundary vectors are
\begin{equation}
 \mathcal C=\{(v,v+\eta\mathbf 1): v\in\mathbb F_2^4,\ v\cdot\mathbf 1=0,\ \eta\in\mathbb F_2\} .
 \label{su:codeword}
\end{equation}
The constraint is linear over $\mathbb F_2$ with four independent bits. The scalar product of two codewords vanishes, since both $v\cdot\mathbf 1$ and $w\cdot\mathbf 1$ vanish and $\mathbf 1\cdot\mathbf 1=0$ over this field. Thus $\mathcal C\subseteq\mathcal C^\perp$, and equality follows from the dimensions. For $\eta=0$ the weights 0, 4 and 8 have multiplicities 1, 6 and 1; for $\eta=1$ all eight words have weight 4. The weight enumerator is $1+14z^4+z^8$. This identifies the constraint as the self-dual extended binary Hamming code $[8,4,4]$. It is a property of the local four-copy Pauli moment, independent of coordination and bipartiteness. The square and triangular lattices therefore have the identical microscopic junction constraint, but different spatial couplings and potentially different RG trajectories.

An equivalent character expansion makes the allowed boundary interactions explicit. For eight folded Ising signs $S=(S_1,\ldots,S_8)$, the local weight is
\begin{equation}
 W(S)=\frac12\,1_{\{b\in\mathcal C\}}=\frac1{32}\sum_{\mathbf c\in\mathcal C}\prod_{a:(\mathbf c)_a=1}S_a,\qquad S_a=(-1)^{b_a}.
 \label{su:codecharacter}
\end{equation}
This follows from character orthogonality and self-duality; it is a hard constraint rather than a weak perturbative interaction. Under a global flip by any codeword $\mathbf c$, a product of distinct boundary spin operators with mask $b$ transforms as $(-1)^{b\cdot\mathbf c}$. Its invariance requires $b\in\mathcal C^\perp=\mathcal C$. Single-spin and inter-copy bilinear spin terms are forbidden. The first nontrivial spin products involve four distinct copies, with fourteen possible masks. Couplings made of symmetry-even operators are not forbidden by this argument. These symmetry statements refer to the defect action; an ordered boundary or a choice of ordered bulk sectors may break the symmetry spontaneously.

The strength of the microscopic constraint can also be seen by representing the code as the values of affine binary functions on $\mathbb F_2^3$. With labels $a\in\mathbb F_2^3$ write $S_{a,i}=\eta_{0,i}\prod_{j=1}^3\eta_{j,i}^{a_j}$, where $\eta_{j,i}=\pm1$. For equal in-plane couplings of the folded copies, the spin interaction of neighboring seam sites $i,j$ is proportional to
\begin{equation}
 \sum_{a\in\mathbb F_2^3} S_{a,i} S_{a,j}
 =8\eta_{0,i}\eta_{0,j}\prod_{j'=1}^3\delta_{\eta_{j',i},\eta_{j',j}} .
 \label{su:codeexchange}
\end{equation}
This is an eight-axis discrete cubic interaction coupled to the bulk half-spaces. In particular the boundary degrees of freedom can order collectively. The microscopic code constraint alone does not determine the infrared boundary condition.

\subsection*{C. Candidate surface fixed points}
\label{supp:rg}

The decoupled ordinary surface fixed point offers a useful reference for the RG analysis. At a product of eight ordinary boundaries the lowest odd spin field has dimension $\widehat\Delta_\sigma^{\rm ord}=1.2751(6)$~\cite{boundary,przetakiewicz,fuzzysurface}. Since operators in distinct copies have additive dimensions, the quartic spin perturbation allowed by Eq.~\eqref{su:codecharacter} has boundary eigenvalue
\begin{equation}
 y_4^{\rm ord}=2-4\widehat\Delta_\sigma^{\rm ord}\simeq-3.10 .
 \label{su:ordinaryRG}
\end{equation}
The allowed four-spin coupling is strongly irrelevant at this fixed point. This eigenvalue tests a particular symmetry-allowed perturbation of a candidate fixed point; it is not the RG eigenvalue of the full hard projector. At a decoupled special boundary~\cite{hasenbuschspecial}, by contrast, $\widehat\Delta_\sigma^{\rm sp}=0.3531(3)$~\cite{przetakiewicz}, giving $y_4^{\rm sp}\simeq0.588>0$. Hence the product of special boundaries is unstable to this coupling. The ordinary product is a plausible infrared candidate, but its local stability does not fix the basin of attraction of the hard projector. An ordered boundary or a coupled-replica fixed point cannot be excluded by Eq.~\eqref{su:ordinaryRG}. A direct distinction would be provided by the critical boundary spin correlation $G_{\mathcal D}(r)=\langle S_a(0)S_a(r)\rangle_{\mathcal D}$: it decays as $r^{-2\widehat\Delta_\sigma^{\rm ord}}$ at the ordinary product, whereas its large-distance limit is nonzero for an ordered junction.

A different reference is the transparent seam of the four unfolded bulk replicas. At that point a four-replica spin product has eigenvalue $2-4\Delta_\sigma\simeq-0.0726$, using the bulk value $\Delta_\sigma\simeq0.51815$~\cite{kos,rychkov}. The plane energy perturbation, however, has eigenvalue $2-\Delta_\epsilon=1/\nu-1\simeq0.5874>0$ and is symmetry allowed. Thus a weakly irrelevant four-spin product does not imply stability of the transparent seam. Its small eigenvalue could affect crossover behavior if the RG trajectory passes close to that point. The asymptotic scaling theory below does not require identification of the ordinary fixed point; it requires hyperscaling at the actual defect fixed point. Agreement of the powers on two lattices tests that scaling form but does not in itself distinguish different defect fixed points obeying the same hyperscaling law.

\subsection*{D. Defect hyperscaling and irrelevant fields}
\label{supp:scaling}

The cancellation of the bulk free energy in Eq.~\eqref{su:seamfreeenergy} is the basis for using a defect rather than a bulk hyperscaling law. Let $d$ be the spatial dimension of the quantum system, equal to the dimension of the Euclidean seam, and let $u_t=a_t\tau+O(\tau^2)$ be the bulk thermal scaling field with $a_t>0$. Assume that the seam is in the basin of a scale-invariant defect, that no relevant defect scaling variable introduces an independent competing crossover length along the chosen thermal path, and that there are no dangerous irrelevant variables for the singular free energy. Its excess density then satisfies
\begin{equation}
 m_{\rm sing}(u_t,u_\omega,\{u_j\})=b^{-d}m_{\rm sing}(b^{1/\nu}u_t,b^{-\omega}u_\omega,\{b^{-\omega_j^{\mathcal D}}u_j\}) .
 \label{su:RGhomogeneity}
\end{equation}
Here $-\omega$ is the leading bulk irrelevant eigenvalue and $-\omega_j^{\mathcal D}$ are the defect irrelevant eigenvalues. Choosing $b=|u_t|^{-\nu}$ and allowing for a common spatial metric $\ell_0$ gives
\begin{equation}
 m_{\rm sing}^\pm=\ell_0^{-d}|u_t|^{d\nu}\mathcal F_\pm\left(u_\omega|u_t|^{\omega\nu},\{u_j|u_t|^{\omega_j^{\mathcal D}\nu}\}\right).
 \label{su:RG}
\end{equation}
A regular expansion of the scaling functions in their irrelevant arguments gives, for $d=2$,
\begin{equation}
 m_2^\pm(\tau)=R_\pm(\tau)+C_\pm|\tau|^p+D_\pm|\tau|^{p+\deltaw}+\cdots,
 \qquad p=2\nu,\quad \deltaw=\omega\nu .
 \label{su:singansatz}
\end{equation}
The displayed correction is the contribution of the bulk Wegner field~\cite{wegner,hasenbusch}; it is the leading correction only if no defect field with a smaller exponent contributes. Both displayed amplitudes must be nonzero for both powers to be observed. A vanishing $C_\pm$ does not itself rule out an additive correction from the derivative of the scaling function with respect to an irrelevant field. Nonlinearities of $u_t$ and the metric also generate corrections analytic relative to the leading power. A common linear background is an additional matching assumption: $p>1$ makes the singular slope vanish but does not by itself prove equality of the regular slopes.

Differentiating Eq.~\eqref{su:singansatz} twice with respect to $x$ gives
\begin{align}
 m_2^{\pm\prime\prime}(x)&=A_\pm|\tau|^{-\gamma}+\widetilde A_\pm|\tau|^{-\widetilde\gamma}+B_\pm(x)+\cdots,\nonumber\\
 A_\pm&=\frac{p(p-1)}{x_c^2}C_\pm,\qquad
 \widetilde A_\pm=\frac{(p+\deltaw)(p+\deltaw-1)}{x_c^2}D_\pm,\nonumber\\
 \gamma&=2-p,\qquad \widetilde\gamma=2-p-\deltaw .
 \label{su:amplitudes}
\end{align}
Here $B_\pm(x)=d^2R_\pm(\tau(x))/dx^2$ denotes the regular curvature background. For the three-dimensional Ising reference exponents $\nu=0.629971$ and $\omega=0.82968$~\cite{kos,rychkov}, the predicted powers are
\begin{equation}
 \gamma\simeq0.7401,\qquad \deltaw\simeq0.5227,\qquad \widetilde\gamma\simeq0.2174 .
 \label{su:exponents}
\end{equation}
The leading value is the surface excess specific-heat exponent $\alpha_s=\alpha_{\rm bulk}+\nu=2-2\nu$~\cite{diehl,krech}, not the bulk susceptibility or specific-heat exponent. In general spatial dimension the same argument gives the curvature exponent $2-d\nu$ when the singular defect amplitude is nonzero and the indicated hyperscaling assumptions hold.

At the ordinary product boundary, the displacement operator of dimension three gives a possible correction exponent $\nu$~\cite{surfacecorrections,fuzzysurface}, and Eq.~\eqref{su:ordinaryRG} gives $\nu(4\widehat\Delta_\sigma^{\rm ord}-2)\simeq1.95$ for the four-spin perturbation. The bulk correction $\deltaw$ is smaller than these two candidate powers. An additional displacement contribution to the curvature, if present, would have exponent $2-3\nu\simeq0.1101$. The actual defect spectrum need not coincide with that of the ordinary product; in particular a nearly marginal defect perturbation could lead to a much slower crossover. This is why the bulk Wegner value is a motivated hypothesis rather than an identity specific to the microscopic projector.

\subsection*{E. Finite-size scaling and amplitude combinations}
\label{supp:ampratio}

The RG homogeneity also fixes the powers required to analyze finite-size data. With fixed spatial shape and fixed temporal aspect ratio $\rho=v_{\rm s}\beta/L$ ($v_{\rm s}$ is the velocity metric), the leading bulk correction to the defect free-energy density has the form
\begin{equation}
 m_{2,L}(\tau)=R(\tau)+L^{-2}\Phi(\tau L^{1/\nu};\rho)
 +L^{-2-\omega}\Psi(\tau L^{1/\nu};\rho)+\cdots .
 \label{su:fss}
\end{equation}
Here $u_{\rm FS}=\tau L^{1/\nu}$ is the finite-size scaling argument. Scaling-field metric factors are absorbed into the functions. The expression is for the defect free-energy observable; its application to finite-temperature SRE estimates presumes the appropriate normalized replica ratio and the subtraction used to approach the pure-state density. At criticality the singular finite-size parts of the density and its first two $x$ derivatives therefore have powers $-2$, $1/\nu-2\simeq-0.413$ and $2/\nu-2\simeq1.175$, respectively. Analytic slope and curvature backgrounds remain, and the correction functions have their own derivatives. In particular convergence of the critical slope is much slower than that of the density. The large-argument behavior $\Phi(u_{\rm FS};\rho)\sim C_\pm|u_{\rm FS}|^{2\nu}$ recovers the thermodynamic singularity if the scaling regime is reached. These relations will be used to distinguish finite-size rounding from confluent corrections in the thermodynamic branches.

For a fixed lattice the leading and subleading phase ratios follow from expanding $\mathcal F_\pm(v,\ldots)=q_\pm+q_{\omega,\pm}v+\cdots$ in the single bulk irrelevant field. If $u_\omega=a_\omega+O(\tau)$, then
\begin{equation}
 C_\pm=\ell_0^{-2}a_t^{2\nu}q_\pm,\qquad
 D_\pm=\ell_0^{-2}a_\omega a_t^{2\nu+\deltaw}q_{\omega,\pm}.
\end{equation}
When the same fixed point and metrics govern both phases, with a single irrelevant field responsible for the correction and nonzero denominator amplitudes, the nonuniversal normalizations cancel:
\begin{equation}
 R_A=\frac{A_+}{A_-}=\frac{q_+}{q_-},\qquad
 R_{\widetilde A}=\frac{\widetilde A_+}{\widetilde A_-}=\frac{q_{\omega,+}}{q_{\omega,-}}.
 \label{su:ratios}
\end{equation}
The second ratio has the stronger requirement that the correction field be the same in both phases. If several operators supply the same effective power, their nonuniversal combination need not have this property. Equivalently, using a consistently defined spatial correlation length $\xi_\pm=\xi_{0,\pm}|\tau|^{-\nu}$, write $\mathcal Q_\pm=C_\pm\xi_{0,\pm}^2$. The leading ratio is
\begin{equation}
 R_A=\frac{\mathcal Q_+}{\mathcal Q_-}\left(\frac{\xi_{0,-}}{\xi_{0,+}}\right)^2 .
 \label{su:xiRatio}
\end{equation}
The correlation-length ratio is a bulk Ising quantity, whereas the ratio of $\mathcal Q_\pm$ depends on the defect fixed point. If the junction flows to eight independent ordinary surfaces, with compatible bulk sectors and no additional singular junction contribution, the leading excess free energy in Eq.~\eqref{su:seamfreeenergy} reduces to eight ordinary surface free energies relative to the transparent reference. The multiplicity cancels in $R_A$, allowing comparison with conventional ordinary surface amplitudes~\cite{diehl,krech,surfaceamplitudes}. Without the fixed-point identification, neither this equality nor equality with a conventional bulk amplitude ratio follows. The scaling predictions of this section are used as constraints and tests in the principal continuations; separate tests vary the cross-phase ratios to assess their sensitivity to the continuation background (Sec.~VI E). In contrast, on a single side of the transition the normalization of the irrelevant scaling field does not cancel. With the convention $\tau=(x-x_c)/x_c$, Eqs.~\eqref{su:amplitudes} and \eqref{su:RG} yield
\begin{equation}
 \frac{\widetilde A_+}{A_+}=
 \frac{(p+\deltaw)(p+\deltaw-1)}{p(p-1)}\,a_\omega a_t^{\deltaw}\frac{q_{\omega,+}}{q_+}.
 \label{su:sameside}
\end{equation}
The ratio is not fixed by conventional scaling even at a common defect fixed point: under $\tau'=c\tau$ it rescales by $c^{-\deltaw}$, while $A_+/A_-$ is unchanged. The close same-side ratios in Table~\ref{tab:universality} are conditional estimates in the specified reduced-field convention. Section VI E quantifies their model and critical-field sensitivity and examines the unresolved cross-phase ratios.

\FloatBarrier
\section*{V. Analytic continuation of the thermodynamic series}
\label{supp:series}
The exact series in Tables~\ref{tab:coeff}, \ref{tab:highcoeff}, \ref{stab:trilow}, and \ref{stab:trihigh} are continued using the singularities of Sec.~IV. We first analyze the high-field curvature, then match the two branches while preserving the input coefficients. The series-only selections and the separate QMC-constrained comparison are specified below.

\subsection*{A. High-field curvature and logarithmic derivatives}
\label{supp:highcurv}

For $x>x_c$ choose $z=z_+=(x_c/x)^\kappa$, with $\kappa=2$ on the square lattice and $\kappa=1$ on the triangular lattice. Let $\alpha_q=[\lambda^q]m_2^+$, so that $\alpha_{2n}=a_n$ for square and $\alpha_q=a_q^\triangle$ for triangular. Write $q_j=2+\kappa j$. Differentiation of the high-field entropy series gives
\begin{equation}
 F(z)=x^4m_2^{+\prime\prime}(x)=\sum_{j=0}^{N_{\rm ser}-1}c_jz^j+O(z^{N_{\rm ser}}),\qquad
 c_j=q_j(q_j+1)\alpha_{q_j}x_c^{2-q_j}.
 \label{su:Fseries}
\end{equation}
Here $N_{\rm ser}$ counts the input entropy coefficients ($10$ and $16$ at full order), and $F(0)=3$ and $9/2$ for square and triangular, respectively. We use $F$ or the normalized curvature $\mathcal F=F/x_c^4$ interchangeably for exponent fits, since a constant normalization cancels in relative residuals and logarithmic derivatives. A curvature divergence with $0<\gamma<1$ corresponds to $F(z)\sim K_0(1-z)^{-\gamma}$, where $K_0=\kappa^\gamma x_c^4 A_+$. Given a rational approximant $[l/m]_G$ to the series of $G=F'/F$ (prime here denotes differentiation in $z$), a candidate critical point is a positive pole $z_*$, with
\begin{equation}
 x_* = x_c/z_*^{1/\kappa},\qquad \gamma=-\mathop{\rm Res}_{z=z_*}[l/m]_G .
\end{equation}
The corresponding fixed-location analysis approximates $(1-z)G$ by a rational function and evaluates it at $z=1$. Both constructions use $l+m=N_{\rm ser}-2$. In the biased case the amplitude is obtained from the nonsingular part of the logarithmic derivative,
\begin{equation}
 K_0=F(0)\exp\left\{\int_0^1\left[G(z)-\frac{\gamma}{1-z}\right]dz\right\}.
\end{equation}
In the free-location case the same expression applies after rescaling the pole to unity and expressing the amplitude in the associated reduced field. Approximants with additional real poles on the integration interval are discarded. Series algebra is performed with 65 decimal digits. The pole criterion is not a bound on the error due to complex singularities or confluent corrections.

To include the latter explicitly we also approximate the curvature by
\begin{equation}
 F(z)=P_b(z)+\sum_{\delta\in\mathcal D}K_\delta(1-z)^{-\gamma+\delta},
 \qquad \mathcal D=\{0,\Delta,1\},
 \label{su:correction}
\end{equation}
where $P_b$ is a polynomial of degree $b$, and $\Delta$ denotes a general trial correction exponent (equal to $\deltaw$ in the series-only continuation). The term $\delta=1$ incorporates an analytic correction relative to the leading divergence, and $\delta=\Delta$ represents a confluent correction. For each trial exponent, the first $b+1$ coefficients determine $P_b$ in terms of the $K_d$. The latter are determined by minimizing
\begin{equation}
 \sum_{j=b+1}^{N_{\rm ser}-1}\left[1-\frac{\sum_{\delta\in\mathcal D}K_\delta(\gamma-\delta)_j/j!}{c_j}\right]^2,
 \label{su:coefficientLS}
\end{equation}
with $(a)_j$ the rising factorial. The nonlinear exponents can thus be varied with the linear parameters eliminated. We require positive leading amplitude and check positivity of the reconstructed curvature on a real grid. Omitting one correction gives a control for the dependence on the assumed singularity structure. Since $1-z=\kappa\tau+O(\tau^2)$, the curvature amplitudes in the physical field are
\begin{equation}
 A_+=\frac{K_0}{\kappa^\gamma x_c^4},\qquad \widetilde A_+=\frac{K_\Delta}{\kappa^{\gamma-\Delta}x_c^4}.
 \label{su:Kamp}
\end{equation}
These relations are valid for $0<\Delta<1$; the analytic change of variable affects higher corrections. A further control is the transformation $w=1-(1-z)^\Delta$. A pure confluent term becomes analytic in $w$, and a logarithmic-derivative residue gives $\gamma/\Delta$ rather than $\gamma$. At fixed $\gamma$, rational approximation of $(1-z)^\gamma F$ in $w$ instead preserves the input series identically. These transformed approximants are restricted to those without poles or zeros on the physical interval.

\subsection*{B. Integration and critical matching}
\label{supp:matching}

The high-field endpoint fixes both integration constants. Directly in the physical field,
\begin{equation}
 m_2^+(x)=\int_x^\infty (u-x)m_2^{+\prime\prime}(u)\,du,
 \qquad m_2^{+\prime}(x)=-\int_x^\infty m_2^{+\prime\prime}(u)\,du.
 \label{su:curvintegral}
\end{equation}
Writing $I_a(z)=\int_0^z v^a F(v)\,dv$ gives Eq.~\eqref{em:integrals}. For the polynomial and power form of Eq.~\eqref{su:correction} the integrals are
\begin{equation}
 I_a(z)=\sum_j[P_b]_j\frac{z^{a+j+1}}{a+j+1}+\sum_{\delta\in\mathcal D}K_\delta B_z(a+1,1-\gamma+\delta),
 \label{su:beta}
\end{equation}
where $B_z(a,b)$ is the incomplete beta function. The integrability of the singularity is crucial: for $0<\gamma<1$, both $m_c$ and $m'_c$ remain finite, although $m''$ diverges.

For the coefficient-preserving construction of Eq.~\eqref{em:F}, write $n_*=N_{\rm ser}-1$ and denote the truncated binomial polynomial in Eq.~\eqref{eq:subtracted} by $\mathcal T_{n,a}(z)=\sum_{j=0}^n(-1)^j\binom{a}{j}z^j$. The regular polynomial in Eq.~\eqref{su:correction} is then
\begin{equation}
 P_F(z)=\sum_{j=0}^{n_*}c_jz^j-\sum_{\delta\in\mathcal D}K_\delta\mathcal T_{n_*,-\gamma+\delta}(z).
 \label{su:glueF}
\end{equation}
Since $S_{n_*,a}=O(z^{N_{\rm ser}})$, all $N_{\rm ser}$ entropy coefficients are preserved for any choice of the $K_d$. In Eq.~\eqref{su:beta} one now uses $P_F$ in place of $P_b$. It is convenient to express the regular critical background in the coupling variable $t=J/J_c-1=-\tau/(1+\tau)$, where $J_c=h/x_c$. Separating the analytic contribution from the noninteger powers gives the quadratic Taylor jet $R(t)=m_c+b_t t+B_2t^2$,
\begin{equation}
 \begin{aligned}
 m_c&=\frac{I_{2/\kappa-1}(1)-I_{3/\kappa-1}(1)}{\kappa x_c^2},\qquad b_t=\frac{I_{3/\kappa-1}(1)}{\kappa x_c^2},\\
 B_2&=\frac{P_F(1)}{2x_c^2}-b_t.
 \end{aligned}
 \label{su:jet}
\end{equation}
For example, the last relation follows from $\partial_t^2m=x_c^2(1+t)^{-4}m_{xx}+2x_c(1+t)^{-3}m_x$, with the singular powers separated before taking $t\to0$. Equivalently, $\partial_t^2m=F(z)/x_c^2+2x_c(1+t)^{-3}m_x$ on the high-field branch. The second derivative itself has no finite limit; $B_2$ is the analytic Taylor coefficient, not half the full critical curvature.

\subsection*{C. Coefficient-only selection of the two-sided continuation}
\label{supp:selection}

In either lattice, the three singular amplitudes can be fixed from the high-field tail and the remaining coefficients restored by Taylor subtraction. For the square-lattice construction of Eq.~\eqref{em:F}, we minimize the relative coefficient residual of Eq.~\eqref{su:coefficientLS} over $j=j_0,\ldots,N_{\rm ser}-1$ at the fixed bulk Wegner exponent, and then retain the entire polynomial $P_F$ of Eq.~\eqref{su:glueF} so that no known coefficient is changed. The starting index $j_0\in\{2,3,4\}$ is selected by the RMS relative error in extrapolating the ninth and tenth coefficients from eight and nine inputs, respectively. The three errors are $2.18\times10^{-4}$, $2.24\times10^{-4}$ and $9.71\times10^{-5}$; hence $j_0=4$. Refitting with all ten coefficients gives the amplitudes in \emsec{em:gluing}{C} and determines the critical jet in Eq.~\eqref{su:jet}.

The ordered branch is obtained by subtracting the matched regular jet and two singular powers, then approximating the remaining analytic background by a rational function. Specifically, for $N_{\rm ser}$ low-field coefficients, let $f_n=s_n x_c^{2n}$, $f_0=0$ and
\begin{equation}
 E_{N_{\rm ser},r_{\rm m}}(z)=\frac{\sum_{n=1}^{N_{\rm ser}} f_nz^n-J_{r_{\rm m}-1}(1-z)-B_g(1-z)^p-D_g(1-z)^{p+\deltaw}}{(1-z)^{r_{\rm m}}},
\end{equation}
where $J_{r_{\rm m}-1}$ is the Taylor jet of the high-field regular background expressed in $q=1-z$, through degree $r_{\rm m}-1$. We approximate its Taylor coefficients at $z=0$ by $[N_{\rm ser}-M\,/\,M]_{E_{N_{\rm ser},r_{\rm m}}}$. Multiplication by $(1-z)^{r_{\rm m}}$ and restoration of the subtracted terms gives the low-field entropy. The Pad\'e denominator is normalized to unity at $z=0$.

For the square lattice, selection uses $r_{\rm m}\in\{2,3\}$, $1\leq M\leq6$ and the amplitude grid
\begin{align*}
 B_g/f_1&\in\{0,1/8,1/4,1/2,1,2,4,8\},\\
 D_g/f_1&\in\{0,\pm1/4,\pm1/2,\pm1,\pm2,\pm4,\pm8\}.
\end{align*}
 At each training order $N_{\rm ser}=9,10,11,12$, the high-field jet uses $\min(10,N_{\rm ser}-1)$ coefficients. We discard candidates having a denominator zero within distance $0.015$ of the physical interval $[0,1]$ or violating $0\leq m_2\leq\ln 2$ (tolerance $10^{-8}$) on the grid $z=j/250$ and $z=1-10^{-k}$ for $k=2,\ldots,6$, including the refit at $N_{\rm ser}=13$. For the remaining 401 candidates we minimize the RMS relative error of the four next-coefficient predictions. The selected parameters are $B_g=f_1$, $D_g=2f_1$, $r_{\rm m}=3$, $M=4$; the signed relative errors for $s_{10},s_{11},s_{12},s_{13}$ are $6.11\%$, $-11.49\%$, $-4.16\%$, $1.77\%$ (RMS $6.89\%$). With all thirteen coefficients the result is Eq.~\eqref{em:greenlow}. Its denominator zeros are approximately $-1.324$, $1.596$, and $0.9544\pm0.1555i$, outside the physical interval. These coefficient holdouts are a model-selection diagnostic, not independent test data for the final refit. QMC measurements do not enter this selection; the subsequent comparison is not prospective, since the published data were already known. The finite series constrain the disordered branch more strongly than the ordered branch; in particular this procedure does not uniquely determine the latter's critical amplitudes.

\subsection*{D. Alternative QMC-constrained branch and the curvature sum rules}
\label{supp:red}

For the separate square-lattice QMC-constrained comparison the high-field branch ($N_{\rm ser}=10$) uses Eq.~\eqref{em:F} with $\deltaw$ replaced by $\deltafit$ and with the trial exponent and amplitudes in Table~\ref{stab:thermopar}. On the ordered branch let $z=z_-=(x/x_c)^2$, $q=1-z$, and $p=2-\gamma$, with $\deltafit=0.52$ ($\widetilde\gamma_{\rm fit}=\gamma-\deltafit=0.220058$). The entropy is constructed as
\begin{align}
 P(z)&=\sum_{n=1}^{13}s_nx_c^{2n}z^n-2^{-p}C_-\mathcal T_{13,p}(z)-2^{-p-\deltafit}D_-\mathcal T_{13,p+\deltafit}(z),\nonumber\\
 m_2^-(z)&=P(z)+z^{14}H_2(q)+z^{14}q^3\sum_{j=0}^{n_{\rm Ch}-1}r_j T_j(2q-1)\nonumber\\
 &\hspace{1em}+2^{-p}C_-q^p+2^{-p-\deltafit}D_-q^{p+\deltafit}.
 \label{su:glueM}
\end{align}
Here $n_{\rm Ch}$ counts Chebyshev terms, $T_j$ is a Chebyshev polynomial of the first kind, and $H_2(q)$ is the Taylor polynomial through degree two of $z^{-14}[R(z^{-1/2}-1)-P(z)]$ about $q=0$. The factors of two follow from $1-z=2|\tau|+O(\tau^2)$. The terms proportional to $z^{14}$ do not change the low-field input coefficients, while $H_2$ makes the regular Taylor jet common to the two branches. The construction imposes more than continuity: it assumes a common analytic quadratic term. Terms proportional to $r_j$ can change the curve away from the join without changing this jet. No pole has been introduced on either physical branch.

The stabilizer endpoints give $m_2(0)=m_2'(0)=0$ and $m_2(\infty)=m_2'(\infty)=0$, with $xm_2'(x)\to0$ at infinity. Integrating $m_2''$ and integrating $xm_2''$ by parts separately on the two branches, the internal boundary terms cancel by continuity of $m_2$ and $m_2'$ at $x_c$. Thus
\begin{equation}
 \int_0^\infty m_2''(x)\,dx=\int_0^\infty x m_2''(x)\,dx=0.
 \label{eq:sumrules}
\end{equation}
These moments are consistency conditions, not independent amplitude constraints (Sec.~VI E).

\begin{table}[!htbp]
\centering
\caption{Parameters defining the QMC-constrained (red) continuation in Fig.~\ref{fig:entropy}. The exponents are $\gamma=0.740058$, $\deltafit=0.52$, and $n_{\rm Ch}=4$. Digits specify the interpolating function, not the physical accuracy of its amplitudes.}
\label{stab:thermopar}
\begin{tabular}{lr@{\qquad}lr@{\qquad}lr}
\hline\hline
$K_0$&6.13534947790&$C_-$&0.328071427732&$r_0$&107.303568233\\
$K_{\deltafit}$&$-14.3139984805$&$D_-$&24.0058591027&$r_1$&302.312820329\\
$K_1$&$-7.52377348724$&&&$r_2$&135.559641177\\
&&&&$r_3$&106.047102630\\\hline\hline
\end{tabular}
\end{table}
For the QMC-constrained comparison in Fig.~\ref{fig:entropy}, Table~\ref{stab:thermopar} specifies the nine thermodynamic parameters. They yield $m_c=0.09313638$, $m_2'(x_c)=-0.28448429$ and numerical residuals below $10^{-9}$ for Eq.~\eqref{eq:sumrules}. The earlier high-field-only approximation, based on the un-subtracted powers of Eq.~\eqref{su:correction}, is documented in the reproducibility package (historical entropy comparison). Both two-sided square-lattice continuations, unlike that approximation, preserve all 23 input coefficients algebraically; the matching jet and scaling exponents are not additional exact perturbative information.

\subsection*{E. Explicit triangular-lattice continuation}
\label{supp:tricont}
The purple curve in Fig.~\ref{fig:entropy} is specified by the following two branches. Use $x_c=4.768$, $\gamma=0.740058$, $\deltaw=0.52267433928$, and $p=2-\gamma$.

\textit{Disordered branch.} With $y=x_c/x$ and $\mathcal F(y)=F(y)/x_c^4$, Eq.~\eqref{em:F} at $\kappa=1$ gives
\begin{align}
 \mathcal F(y)&=\sum_{j=0}^{15}\frac{(j+2)(j+3)a_{j+2}^\triangle}{x_c^{j+4}}y^j\nonumber\\
 &\quad+\sum_{\delta\in\{0,\deltaw,1\}}\mathcal K_\delta S_{15,-\gamma+\delta}(y),
 \label{su:purplehighF}\\
 m_{2,\triangle}^+(x)&=x_c^2\int_0^y v\left(1-\frac{v}{y}\right)\mathcal F(v)\,dv.
 \label{su:purplehigh}
\end{align}
Here $S_{n,a}$ is defined in Eq.~\eqref{eq:subtracted}, the exact $a_q^\triangle$ are in Table~\ref{stab:trihigh}, and the normalized amplitudes $\mathcal K_\delta=K_\delta/x_c^4$ are
\begin{align*}
 \mathcal K_0&=0.016358683151695766,\\
 \mathcal K_{\deltaw}&=-0.04884914315329724,\\
 \mathcal K_1&=-0.02999737251174008.
\end{align*}
The density integral is the $\kappa=1$ specialization of Eq.~\eqref{em:integrals}; Eq.~\eqref{su:beta} gives its evaluation in incomplete beta functions. The corresponding critical entropy and derivative are $m_c=0.08012585998980438$ and $m'_c=-b_t/x_c\simeq-0.170703$, with $b_t=0.8139141697930145$. The regular quadratic coefficient in $t$ is $B_2=-0.027643948659830553$. All digits specify the numerical function rather than physical accuracy.

\textit{Ordered branch.} Put $z=(x/x_c)^2$, $q=1-z$, and $D_g=0.07893688888888888$. The density is
\begin{equation}
 m_{2,\triangle}^-(x)=m_c+\frac{b_t}{2}q+D_gq^{p+\deltaw}+q^2\frac{U_7(z)}{V_3(z)},
 \label{su:purplelow}
\end{equation}
with the ascending-power polynomial coefficients in Table~\ref{stab:purplepade}. Thus the purple continuation can be evaluated directly without repeating model selection. It matches entropy and slope, but not the full regular quadratic jet. Its vanishing leading ordered amplitude is a property of the selected interpolant, not evidence that the physical amplitude vanishes. The cross-phase ratio sensitivity tests in Sec.~VI E refer to different continuations.

\begin{table}[!htbp]
\centering
\caption{Polynomial coefficients of the rational remainder of the triangular ordered branch, Eq.~\eqref{su:purplelow}. Missing entries are zero; digits specify the interpolation.}
\label{stab:purplepade}
\begin{tabular}{r rr}
\hline\hline
$j$ & $[z^j]U_7$ & $[z^j]V_3$ \\\hline
0 & $-0.56601983377520049$ & $1$ \\
1 & $0.67879158875701384$ & $-1.1159765695514556$ \\
2 & $0.66764367242644718$ & $-0.6048081198297427$ \\
3 & $-0.1703565354621811$ & $0.76896936189855358$ \\
4 & $-0.031723339521998906$ &  \\
5 & $-0.030267004947777565$ &  \\
6 & $-0.012434068323459391$ &  \\
7 & $-0.0065183404198054795$ &  \\
\hline\hline
\end{tabular}
\end{table}
\textit{Coefficient-only selection.} The high-field selection uses the RMS relative next-coefficient error at $N_{\rm ser}=12,13,14,15$ for each tail starting index $j_0=2,\ldots,8$. At the theoretical exponents the best scores for the leading power, leading plus Wegner power, and both corrections are $3.085\%$, $0.1001\%$, and $0.00325\%$, respectively. The last model selects $j_0=7$ (zero based). Refitting all sixteen inputs and Taylor subtracting through degree 15 gives the amplitudes above.

With $f_n=s_n^\triangle x_c^{2n}$, the construction of Sec.~V C uses the grids
\begin{align*}
 B_g/f_1&\in\{0,1/16,1/8,1/4,1/2,1,2,4,8\},\\
 D_g/f_1&\in\{0,\pm1/8,\pm1/4,\pm1/2,\pm1,\pm2,\pm4,\pm8\},
\end{align*}
with $r_{\rm m}=2,3$ and $M=1,\ldots,5$. In contrast to the square selection, the full high-field critical jet is held fixed during the ordered-branch holdouts; the last four low-field coefficients ($x^{14}$ through $x^{20}$) are predicted successively from $6,7,8,9$ inputs. The pole and entropy screening of Sec.~V C is used for every training order and the full refit. Of 520 admitted continuations the selected curve has $r_{\rm m}=2$, $M=3$, $B_g=0$, $D_g=0.07893688888888888$, and a $10.06\%$ RMS holdout error. The resulting $[7/3]$ rational remainder is tabulated above.
\FloatBarrier

\section*{VI. Numerical validation and competing critical singularities}
\label{supp:numerics}
We test the scaling form of Sec.~IV using the high-field series, finite-size QMC data, and ordered-side curvature. The high-field coefficient sequences test extrapolation and confluent corrections without any numerical simulation input. The original finite-size data provide an independent test of the entropy and the critical scaling powers. Finally we examine the ordered-side curvature, where two singular terms can nearly cancel and the available field range does not isolate the asymptotic regime. The high-field diagnostics and amplitude analyses compare both lattices; the finite-size analysis below is specific to the square lattice and uses the published data of Refs.~\cite{ding,dingdata}; no new QMC simulations are performed.

\subsection*{A. High-field series diagnostics}
\label{supp:highdiag}

\begin{table}[!htbp]
\centering
\caption{Square-lattice high-field continuation with ten entropy coefficients (power 20). Free-location fits determine $x_*$; biased fits use $x_c=3.044330$. In the explicit-power fits, $b$ is the regular polynomial degree and $\deltafit=0.52$. Ranges represent variation across the indicated approximants, not statistical error bars.}
\label{stab:highanalysis}
\begin{tabular}{lccc}
\hline\hline
Method & $x_*$ & $\gamma_+$ & $A_+$\\\hline
Dlog-Pad\'e, free, [3/5], [4/4] & $3.0363$--$3.0374$ & $0.873$--$0.882$ & $0.021$--$0.022$\\
Dlog-Pad\'e, biased, [3/5]--[5/3] & $x_c$ & $0.791$--$0.793$ & $0.028$--$0.029$\\
Two corrections, $b=1,2,3$ & $x_c$ & $0.725$--$0.750$ & $0.039$--$0.046$\\
Two corrections, free location, $b=1$ & $3.0360$ & $0.851$ & $0.025$\\
Two corrections, free location, $b=2$ & $3.0444$ & $0.724$ & $0.046$\\
Correction variable, biased & $x_c$ & $0.681$--$0.739$ & $0.040$--$0.059$\\\hline\hline
\end{tabular}
\end{table}
Table~\ref{stab:highanalysis} summarizes the sensitivity of the high-field critical estimates to the treatment of confluent corrections. At fixed location, the ordinary logarithmic-derivative estimates drift toward the proposed $\gamma=2-2\nu$; inclusion of both corrections moves the fitted exponent close to that value. Free-location estimates are more sensitive to the analytic background. In particular, the accuracy of the quadratic-background free-location fit is not shared by the linear-background fit. For $\gamma=0.740$ fixed, the explicit two-correction fits with $b=1,2,3$ give $A_+=0.04168,0.04185,0.04172$; the coefficient-matching factored rational alternatives give $0.03953$--$0.03959$. Thus a leading amplitude near $0.04$ is supported conditional on hyperscaling, while the entropy at the critical point is much more stable ($m_c\simeq0.0931$).

A useful extrapolation test is available independently of QMC. Before the tenth coefficient was computed, the first nine were fitted to Eq.~\eqref{su:correction}. The free-$\gamma$ quadratic-background model predicted $a_{10}=2701739.45$, with $\gamma=0.72561$. Against the exact rational coefficient in Table~\ref{tab:highcoeff}, $a_{10}=2701699.7807489\ldots$, the relative error is $1.47\times10^{-5}$. With fixed $\gamma=0.740$, the corresponding linear- and quadratic-background errors are $1.20\times10^{-4}$ and $2.57\times10^{-4}$. The holdout test is evidence for the usefulness of the power-correction ansatz, not an independent determination of its exponents.

For the bulk Wegner value $\Delta=\deltaw$ (with $\Delta$ the trial power in Eq.~\eqref{su:correction}), the two-correction fits at $N_{\rm ser}=10$ give $A_+=0.0416$--$0.0418$ and $\widetilde A_+$ between $-0.126$ and $-0.122$. Omitting the analytic correction changes the latter range to $-0.082$ to $-0.069$. At fixed $\gamma=2-2\nu$, optimization over $0.15\leq\Delta\leq0.70$ gives $\Delta=0.445$ for $b=1$ but approximately $0.646$ for $b=2,3$. Thus a negative correction is supported within these high-field fits, whereas the exponent and magnitude of that correction are less well determined. These fits are distinct from the critical-location tests and from the joint continuation below.

The triangular series independently probes the critical region. Free-location Dlog-Pad\'e and differential approximants~\cite{confluentseries} (first and second order, Euler and ordinary derivatives) are obtained from the two curvature representations $\partial_\lambda^2m_2$ and $\lambda^{-4}\partial_x^2m_2$. Polynomial matching uses the rational input series. We screen near cancellations, nondivergent exponents, near-multiple leading roots and competing closer roots; the spreads measure approximation dependence, not confidence intervals. At power 17, the screened second-order ordinary differential approximants give median $x_*=4.77809$ and $\gamma=0.57261$, whereas at power 16 they give $4.76826$ and $0.74325$. First-order ordinary approximants at power 17 give $4.77220$ and $0.79551$. Thus the critical region is located near $4.77$, but the free leading exponent is unstable. The fixed-$x_c$ logarithmic-derivative estimate at full order is near $0.800$; resolving both corrections moves it toward the predicted value. At $\Delta=\deltaw$ the correction-variable transformation gives leading exponents $0.720$--$0.767$ (three near-diagonal approximants), with $x_c$ fixed. The correction exponent itself is not independently determined. For the differential approximants we match the series of $\sum_{k=0}^{K}Q_k(v)\mathsf D^kF(v)=B(v)$ through the available order ($K=1,2$), with $\mathsf D=d/dv$ or $v\,d/dv$ and $v=\lambda$. At a simple leading-polynomial root $v_*$, the nonanalytic exponent of an Euler approximant is $\gamma=Q_{K-1}(v_*)/[v_*Q_K'(v_*)]-(K-1)$; for ordinary derivatives the factor $v_*$ is omitted. The complete approximant records retain rejected as well as accepted models. The full-order physical-curvature diagnostics are summarized in Table~\ref{stab:triDA}; their spread is a warning against interpreting any single free-location exponent as asymptotic.

\begin{table}[!htbp]
\centering
\caption{Triangular-lattice free-location diagnostics at power 17, using $\lambda^{-4}\partial_x^2m_2$. Entries are medians of screened approximants; no critical field or exponent is imposed.}
\label{stab:triDA}
\begin{tabular}{lcc}
\hline\hline
Method & $x_*$ & $\gamma$ \\\hline
Dlog-Pad\'e & 4.84431 & 0.39579 \\
First-order Euler & 4.84247 & 0.80325 \\
First-order ordinary & 4.77220 & 0.79551 \\
Second-order Euler & 4.75432 & 0.88290 \\
Second-order ordinary & 4.77809 & 0.57261 \\
\hline\hline
\end{tabular}
\end{table}

\subsection*{B. Finite-size behavior and comparison with published data}
\label{supp:fss}

The two-dimensional QMC data are tabulated at fixed $h=3.04438$, varying $J$, and $\beta=L$ in the units of Ref.~\cite{ding}. The entropy is available at $L=8,12,16,24$ and its first two $J$ derivatives at $L=8,16,24,32$. The purity-subtracted finite-temperature observable approaches the pure-state SRE in the pure ground-state limit. At fixed $\beta/L$, finite-temperature and finite-spatial-size effects can both contribute to the scaling function in Eq.~\eqref{su:fss}. We therefore compare the finite-size measurements with a thermodynamic continuation rather than identify the measurements with it. For ground-state quantities, differentiation gives
\begin{equation}
 m_J=-\frac{x}{J}m_x,\qquad m_{JJ}=\frac{x^2}{J^2}m_{xx}+\frac{2x}{J^2}m_x.
 \label{su:chain}
\end{equation}
The high-field branch corresponds to $J<J_c$ and the leading amplitude in the $J$ curvature is $(x_c/J_c)^2A_+$. For finite-temperature measurements, the dependence of the dimensionless temperature on $J$ must not be dropped; we differentiate the finite-size ansatz directly in $t$, with $\partial_J^k=J_c^{-k}\partial_t^k$. The external benchmark gives $J_c=1.000016424\ldots$, slightly different from the simulated nominal critical coupling $J=1$.

At that coupling the predictions of Eq.~\eqref{su:fss} are an entropy correction proportional to $L^{-2}$ and a singular curvature proportional to $L^{2/\nu-2}$. The weighted fit of the entropy to $m_c+b L^{-2}$ gives $m_c=0.093241$, $b=0.69966$ (residual sum $1.29$ for two degrees of freedom under diagonal reported errors). It is consistent with the independent high-field prediction $m_c\simeq0.09310$. The critical curvature data grow more rapidly than the asymptotic power before corrections are included. A pure power fit has effective $\gamma\simeq0.86$, but including $\omega=0.83$ gives, at fixed hyperscaling,
\begin{equation}
 m_{JJ,L}(J\simeq1)= L^{2/\nu-2}(1.50363-2.50776 L^{-0.83}).
 \label{su:critfit}
\end{equation}
The weighted residual sum is $4.72$ for two degrees of freedom; freeing the leading power gives $\gamma\simeq0.738$. With an additional analytic curvature offset the free-power fit runs to the imposed upper bound $0.97$. Figure~\ref{sfig:fsscheck} illustrates the two tests. Four sizes cannot separate an offset, the leading power and the correction reliably; the agreement with the proposed exponent is a compatibility check. The critical slope converges even more slowly, with leading singular correction $L^{1/\nu-2}$. Reported measurement errors do not include the uncertainty from the small offset in critical coupling or the choice of finite-size ansatz.

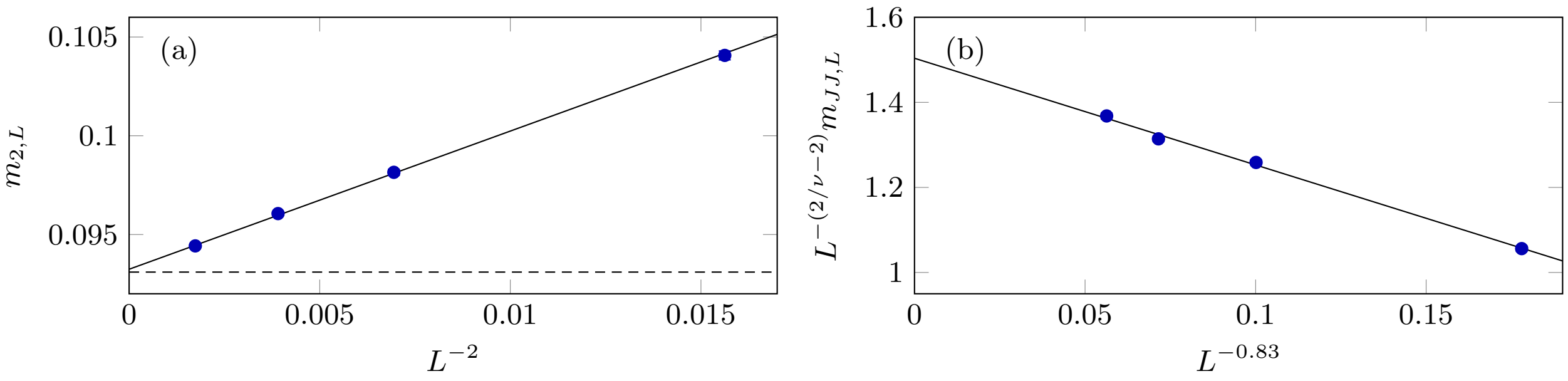
\begin{figure}[!htbp]
\centering
\begin{tikzpicture}
\begin{groupplot}[group style={group size=2 by 1,horizontal sep=1.45cm},width=.47\textwidth,height=4.5cm,scale only axis=false,axis line style={black},tick align=inside,tick label style={font=\small},label style={font=\small},legend style={font=\scriptsize,draw=none,fill=none},clip=true]
\nextgroupplot[xlabel={$L^{-2}$},ylabel={$m_{2,L}$},xmin=0,xmax=.017,ymin=.092,ymax=.106,scaled y ticks=false,yticklabel style={/pgf/number format/fixed,/pgf/number format/precision=3},scaled x ticks=false,xtick={0,.005,.01,.015},xticklabel style={/pgf/number format/fixed,/pgf/number format/precision=3}]
\addplot[black,solid,no marks] coordinates {(0,0.09324116323) (0.017,0.1051354149)};
\addplot[black,densely dashed,no marks] coordinates {(0,.093097)(.017,.093097)};
\addplot[blue!70!black,only marks,mark=*,mark size=1.8pt,error bars/.cd,y dir=both,y explicit] coordinates {(0.015625,0.1040692678) +- (0,0.0002247300539) (0.006944444444,0.09814895411) +- (0,0.0001552673028) (0.00390625,0.09605904305) +- (0,0.0001010170511) (0.001736111111,0.09442351528) +- (0,6.247690047e-05)};
\node[anchor=north west] at (rel axis cs:.03,.97) {(a)};
\nextgroupplot[xlabel={$L^{-0.83}$},ylabel={$L^{-(2/\nu-2)}m_{JJ,L}$},xmin=0,xmax=.19,ymin=.95,ymax=1.6,scaled x ticks=false,xticklabel style={/pgf/number format/fixed,/pgf/number format/precision=2}]
\addplot[black,solid,no marks] coordinates {(0,1.503634498) (0.19,1.0271597)};
\addplot[blue!70!black,only marks,mark=*,mark size=1.8pt,error bars/.cd,y dir=both,y explicit] coordinates {(0.1780062744,1.056129743) +- (0,0.005883954403) (0.1001337347,1.25871347) +- (0,0.00577375936) (0.0715195329,1.314161414) +- (0,0.006019287253) (0.05632815391,1.3680072) +- (0,0.006696032897)};
\node[anchor=north west] at (rel axis cs:.03,.97) {(b)};
\end{groupplot}
\end{tikzpicture}
\caption{Critical finite-size tests at the nominal coupling $J=1$ (nearest tabulated value for each size). (a) Entropy against $L^{-2}$; the solid line is a two-parameter fit, and the dashed line is the independent high-field estimate at $x_c$. (b) Curvature divided by the predicted leading power, against $L^{-0.83}$; the line implements Eq.~\eqref{su:critfit} at fixed hyperscaling. Points and error bars are the published measurements and their reported errors, without extrapolation.}
\label{sfig:fsscheck}
\end{figure}

For the joint reconstruction of Sec.~V, the dense entropy grids are thinned by choosing the nearest original observations to a grid with spacing 0.025 in $J$ on $[0.2,1.2]$ and to $J=1+u_0L^{-1/\nu}$ with $u_0=-6,-5.5,\ldots,10$, removing duplicates and restricting to the same interval. The derivative grids are retained. The resulting sample contains 584 rows; within each observable-size dataset every fifth row (index $2$ modulo five) is withheld, except at $|J-1|\leq10^{-4}$. The selected fit uses $L\geq16$, retaining the near-critical rows and the outer rows with $|u_t^{(L)}|=|t|L^{1/\nu}\geq4$. The intermediate crossover is not fitted in this prescription. In this numerical ansatz $u_t^{(L)}=t L^{1/\nu}$ uses the coupling variable rather than the reduced field. In the central and outer regions we use, respectively,
\begin{align}
 m_L^{\rm center}(t)&=R(t)+\sum_{w\in\{0,\omega_f\}}L^{-2-w}\left(\phi_{w,0}+\phi_{w,1}u_t^{(L)}+\tfrac12\phi_{w,2}(u_t^{(L)})^2\right),\nonumber\\
 m_L^{\pm,\rm outer}(t)&=m_2^\pm(t)+L^{-2}\sum_{j=0}^2 b_{\pm,j}t^j+L^{-2}(d_{\pm,0}+d_{\pm,1}|u_t^{(L)}|)e^{-|u_t^{(L)}|^\nu},
 \label{su:fsregions}
\end{align}
with $\omega_f=0.83$. The exponential is motivated by $L/\xi\propto|u_t^{(L)}|^\nu$, not a derived scaling function. The central jet is differentiated only in its domain of use; the two expressions do not define a smooth interpolation through the excluded crossover. The finite-size coefficients are determined together with Table~\ref{stab:thermopar} by minimizing the weighted squared residual of entropy and both derivatives, using effective errors $e_i^2=\sigma_i^2+f_{k_i}^2$, $f_{0,1,2}=(0.00018,0.002,0.22)$. A penalty $\sum_{j=3}^9([P_F]_j/0.005)^2$ limits the high-order analytic background. Both leading amplitudes are constrained nonnegative; correction amplitudes may have either sign. For fixed exponents this is a linear (or bounded linear) least-squares problem. The chosen model has 224 training and 56 withheld rows, with mean squared weighted residuals $2.36$ and $1.86$. The floors and regularization are numerical choices, not independent observations. Since the covariance of the measurements is not provided, these residuals are descriptive and not likelihood-based confidence levels. The sixteen numerical finite-size parameters are supplied in the reproducibility package (finite-size fit parameter table).

For the square lattice in Fig.~\ref{fig:entropy}, the truncated low- and high-field series at $x_c$ give $0.04046$ and $0.08846$, respectively. The green series-only continuation gives $0.0930986$, and the red QMC-constrained continuation gives $0.0931364$. Evaluating all three prescriptions at the 23,962 original $L=24$ observations in $2.537\leq x\leq3.8$ gives RMS differences from QMC of $0.01247$, $0.002624$, and $0.000783$, respectively. On the disordered side the last two values are $0.000201$ and $0.000195$, compared with $0.003700$ and $0.001089$ on the ordered side. These comparisons use finite-size data without a covariance model, and the dense measurements are not independent samples. The series-only result is not fitted to these observations, whereas the red curve is a QMC-constrained interpolation; the two residuals therefore have different evidentiary meanings. The enlarged critical-region view and earlier high-field-only comparison are retained in the reproducibility package.

\subsection*{C. Ordered-side singularities}
\label{supp:ordered}

The ordered curvature changes sign outside the immediate critical region. At $J=1.02$, the values of $m_{JJ}$ for $L=16,24,32$ are approximately $47.21,-7.37,1.65$, whereas at $J=1.10$ they are $-19.51,-19.68,-19.81$. The field range where finite-size effects are small is therefore not necessarily the range where the leading critical power dominates. To test the competing-power interpretation independently of the low-field series, put $\rho_-=1-J_c/J=|\tau|$ and consider the local entropy
\begin{equation}
 m^-(\rho_-)=\sum_{j=0}^b B_j\rho_-^j+\frac{A_-x_c^2}{p(p-1)}\rho_-^p+\frac{\widetilde A_- x_c^2}{(p+\Delta)(p+\Delta-1)}\rho_-^{p+\Delta}.
 \label{su:local}
\end{equation}
Here $p=2-\gamma$, $\Delta$ denotes the trial correction exponent, and $B_j$ are regular polynomial coefficients. The same function is differentiated for all three observables. In $1.04\leq J\leq1.10$ we use the largest available lattices, with entropy sampled at 0.01 spacing in $J$ and derivative observations at their original couplings. Effective errors are the maximum of the reported error, the difference between the two largest lattices, and floors $(0.00035,0.003,0.35)$ for the three observables. Soft anchors $m_c=0.09317\pm0.00020$ and $m_J(J_c)=0.855\pm0.035$ reflect the preceding high-field and QMC analyses, not additional independent Gaussian observations. Withholding all observables at one nominal coupling tests interpolation more stringently than removing individual dense entropy rows.

The QMC-constrained continuation and the separate high-field and local ordered-side fits are compared with the same curvature data in the archived alternative curvature comparison (former Fig.~S4, reproducibility package). The independent two-sided curvature in Fig.~\ref{fig:critical}(b) is obtained from the same unaltered function as Fig.~\ref{fig:entropy}. Its ordered branch does not reproduce the finite-size curvature near the critical point, so these entropy predictions alone do not establish the ordered amplitudes.

\begin{table}[!htbp]
\centering
\caption{Local ordered-side fits of Eq.~\eqref{su:local}, with $\gamma=0.740058$, $\deltafit=0.52$. The final column is the mean squared weighted residual under leave-one-coupling-out validation. Its variation is not a confidence interval.}
\label{stab:local}
\begin{tabular}{lrrr}
\hline\hline
Regular background and powers & $A_-$ & $\widetilde A_-$ & Validation\\\hline
Cubic, leading only & 0.075 & 0 & 2.04\\
Cubic, both & 0.092 & $-1.15$ & 1.28\\
Cubic, both, fixed $A_-$ & 0.085 & $-0.71$ & 1.10\\
Quartic, both & 0.096 & $-1.56$ & 7.35\\
Quintic, both & 0.007 & 10.4 & 21.0\\
Quintic, subleading only & 0 & 11.3 & 2.95\\\hline\hline
\end{tabular}
\end{table}
The two-power cubic model in Table~\ref{stab:local} predicts withheld data better than the corresponding single-power fit. Its curvature in the $x$ convention is
\begin{equation}
 m_{xx}\simeq0.09203\,\rho_-^{-0.740058}-1.15160\,\rho_-^{-0.220058}+3.29645-52.7770\rho_-.
 \label{su:representative}
\end{equation}
The singular contributions have opposite signs and equal magnitudes at $\rho_{-,*}=(A_-/|\widetilde A_-|)^{1/\deltafit}\simeq0.00776$. This lies inside the strongly rounded region and well outside the fit interval on its critical side. Figure~\ref{sfig:cancel} illustrates how the negative correction can obscure the leading positive divergence. A tentative $L^{-2}$ extrapolation of the two largest sizes changes the amplitudes to $(0.0965,-1.56)$ at the same $\deltafit$. At $\Delta=\deltaw$ the cubic fit gives $(0.092,-1.18)$, but varying $\Delta$ up to $0.70$ changes the correction amplitude to about $-12$ with nearly unchanged validation score. The projected singular fitting directions have normalized overlap $0.946$ at $\deltafit=0.52$ after removal of the regular background. Their near-collinearity accounts for the amplitude ambiguity, particularly as $\Delta\to\gamma$ when the second curvature power approaches an analytic constant.

The local model is not a global series-preserving continuation. In outer-region joint fits with fixed hyperscaling, varying the ordered background and correction moves $A_-$ from near zero to about $0.11$, while $A_+$ stays near $0.04$. At $|u_t^{(L)}|\geq4$ the four-shape two-power fit gives $(A_-,\widetilde A_-)\simeq(0.012,3.60)$, opposite in correction sign to the local fit; the five-shape fit gives $A_-\simeq0.045$. Free common or separate exponents, alternative crossover fits and profiling $\Delta$ do not give stable estimates of the exponents or amplitudes. The detailed alternative-fit diagnostics are retained in the reproducibility package. These tests support compatibility with leading hyperscaling, not determination of the ordered amplitudes.

A complementary series-matched continuation of Sec.~V C fixes $A_-=0.085$, $\gamma=0.740058$, $B_g=A_-x_c^2/[2^pp(p-1)]$, $D_g=0$ and $r_{\rm m}=2$, with the high-field entropy and slope as matching data. A representative $[7/6]$ fit to 13 low-field coefficients gives an entropy RMS difference of $0.00240$ over nine points at $1.04\leq J\leq1.20$, but a curvature RMS difference of $5.41$ in the $J$ convention and the wrong curvature sign at $J=1.04$. Thus series preservation and good entropy agreement do not determine the ordered singularity.

\begin{table}[!htbp]
\centering
\caption{Representative conditional curvature amplitudes in the $x$ convention. The green continuation and local ordered fit use $\deltaw$; the red continuation uses $\deltafit=0.52$. All impose $\gamma=0.740058$.}
\label{tab:amplitudes}
\begin{tabular}{lrr}
\hline\hline
Model & $A$ & $\widetilde A$\\\hline
Green, disordered & $0.0417$ & $-0.122$\\
Green, ordered & $0.0490$ & $+0.600$\\
Local ordered QMC fit & $0.0920$ & $-1.177$\\
Red, disordered & $0.0428$ & $-0.143$\\
Red, ordered & $0.0116$ & $+3.596$\\\hline\hline
\end{tabular}
\end{table}
The amplitude variation in Table~\ref{tab:amplitudes} is model dependence rather than statistical precision. Agreement of the entropy curves alone cannot determine the signs or magnitudes of the ordered-side confluent singularity.

\subsection*{D. Cancellation in the low-field coefficients}
\label{supp:cancel}

The effect of the two singularities on the series itself can be estimated without analytically continuing the regular background. With $f_n=s_n x_c^{2n}$ and $z=z_-$, retain the two branch powers in the local expansion about $z=1$, using the trial exponent $\Delta=\deltafit$ for the representative cubic model:
\begin{equation}
 m_{\rm sing}^-(z)\simeq B_1(1-z)^p+B_2^{\rm sing}(1-z)^{p+\Delta},
 \quad B_1=\frac{A_-x_c^2}{2^pp(p-1)},\quad B_2^{\rm sing}=\frac{\widetilde A_-x_c^2}{2^{p+\Delta}(p+\Delta)(p+\Delta-1)}.
\end{equation}
For these two functions their Taylor coefficients are known exactly, and have the large-order form
\begin{equation}
 [z^n](1-z)^a=(-1)^n\binom an\sim \frac{n^{-a-1}}{\Gamma(-a)},\qquad
 f_n^{\rm sing}\sim\frac{B_1}{\Gamma(-p)}n^{-p-1}+\frac{B_2^{\rm sing}}{\Gamma(-p-\Delta)}n^{-p-\Delta-1}.
 \label{su:darboux}
\end{equation}
For $1<a<2$, $\Gamma(-a)>0$. Opposite amplitudes therefore imply opposite Taylor-coefficient contributions. Using the local cubic model at $\deltafit=0.52$, at $n=13$ these contributions are approximately $+9.80\times10^{-4}$ and $-7.34\times10^{-4}$, whereas $f_{13}\simeq-0.03893$. The combined branch signal is only $0.63\%$ of the actual coefficient. Figure~\ref{sfig:cancel}(b) shows the comparison over the last six calculated orders. This estimate uses the Taylor coefficients of the two isolated branch functions; analytic prefactors and additional singularities are not determined by the local fit. The roughly constant negative tail of the full low-field coefficients is much larger than either contribution, and is not explained by this cancellation alone. For comparison, a logarithmic curvature would give $[z^n](1-z)^2\ln(1-z)=-2/[n(n-1)(n-2)]$ for $n\geq3$, another decaying contribution not isolated by the available coefficients. Rational approximants of the ordered curvature also encounter zeros of the curvature, which become poles of its logarithmic derivative without implying a physical singularity. Hence the accessible coefficients do not by themselves distinguish the leading critical power from preasymptotic and other analytic-continuation contributions.

\begin{figure}[!htbp]
\centering
\begin{tikzpicture}
\begin{groupplot}[group style={group size=2 by 1,horizontal sep=1.65cm},width=.44\textwidth,height=5.1cm,tick align=inside,tick label style={font=\small},label style={font=\small},legend style={font=\scriptsize,draw=none,fill=none},clip=true]
\nextgroupplot[xmode=log,ymode=log,xlabel={$\rho_-=|\tau|$},ylabel={Magnitude of curvature term},xmin=.0008,xmax=.12,ymin=.3,ymax=22]
\addplot[draw=none,fill=black!8,forget plot] coordinates {(0.03844574617782526,.3)(0.09089416002267126,.3)(0.09089416002267126,22)(0.03844574617782526,22)} \closedcycle;
\addplot[blue!70!black,solid,thick,no marks] coordinates {(0.0008,18.02347097) (0.0008602556655,17.08043047) (0.0009250497624,16.1867326) (0.0009947241237,15.33979561) (0.001069646329,14.53717282) (0.001150211643,13.7765456) (0.001236845103,13.0557166) (0.001330003759,12.37260348) (0.001430179086,11.72523283) (0.001537899576,11.1117345) (0.001653733529,10.53033619) (0.001778292047,9.979358325) (0.001912232261,9.457209231) (0.002056260795,8.962380499) (0.002211137498,8.493442647) (0.00237767945,8.049040989) (0.002556765271,7.62789172) (0.002749339763,7.228778208) (0.002956418884,6.850547477) (0.003179095118,6.49210688) (0.003418543233,6.152420939) (0.003676026479,5.830508355) (0.003952903256,5.525439176) (0.004250634277,5.236332104) (0.004570790273,4.962351957) (0.004915060285,4.702707249) (0.00528526057,4.456647908) (0.005683344186,4.223463109) (0.006111411294,4.002479218) (0.006571720236,3.793057847) (0.007066699457,3.594594013) (0.007598960304,3.406514384) (0.008171310817,3.22827563) (0.00878677053,3.059362846) (0.009448586412,2.899288071) (0.01016024999,2.747588874) (0.01092551577,2.603827022) (0.01174842105,2.467587208) (0.01263330721,2.338475858) (0.01358484263,2.21611999) (0.01460804729,2.100166137) (0.0157083193,1.990279328) (0.01689146335,1.886142116) (0.0181637213,1.787453667) (0.01953180519,1.693928885) (0.02100293259,1.605297592) (0.02258486469,1.521303746) (0.02428594726,1.441704703) (0.02611515465,1.366270514) (0.02808213718,1.294783261) (0.030197272,1.22703643) (0.0324717179,1.16283431) (0.03491747412,1.101991432) (0.03754744367,1.04433203) (0.04037550142,0.9896895367) (0.0434165673,0.9379060975) (0.046686685,0.8888321187) (0.05020310659,0.8423258334) (0.05398438358,0.7982528924) (0.05805046478,0.756485976) (0.06242280151,0.7169044263) (0.06712446082,0.6793938987) (0.07218024714,0.643846031) (0.07761683317,0.6101581314) (0.08346290058,0.5782328808) (0.08974929135,0.5479780523) (0.09650917044,0.5193062445) (0.1037782008,0.4921346292) (0.1115947315,0.466384712) (0.12,0.4419821054)};
\addplot[red!70!black,densely dashed,thick,no marks] coordinates {(0.0008,5.530974973) (0.0008602556655,5.443291623) (0.0009250497624,5.35699833) (0.0009947241237,5.272073058) (0.001069646329,5.188494118) (0.001150211643,5.106240167) (0.001236845103,5.025290199) (0.001330003759,4.945623544) (0.001430179086,4.867219855) (0.001537899576,4.790059112) (0.001653733529,4.714121609) (0.001778292047,4.639387954) (0.001912232261,4.565839063) (0.002056260795,4.493456153) (0.002211137498,4.42222074) (0.00237767945,4.352114632) (0.002556765271,4.283119927) (0.002749339763,4.215219004) (0.002956418884,4.148394525) (0.003179095118,4.082629424) (0.003418543233,4.017906906) (0.003676026479,3.954210445) (0.003952903256,3.891523772) (0.004250634277,3.82983088) (0.004570790273,3.769116015) (0.004915060285,3.709363671) (0.00528526057,3.65055859) (0.005683344186,3.592685754) (0.006111411294,3.535730385) (0.006571720236,3.479677938) (0.007066699457,3.424514098) (0.007598960304,3.370224778) (0.008171310817,3.316796115) (0.00878677053,3.264214465) (0.009448586412,3.212466399) (0.01016024999,3.161538702) (0.01092551577,3.11141837) (0.01174842105,3.062092602) (0.01263330721,3.013548804) (0.01358484263,2.965774577) (0.01460804729,2.918757721) (0.0157083193,2.872486231) (0.01689146335,2.82694829) (0.0181637213,2.782132268) (0.01953180519,2.738026721) (0.02100293259,2.694620385) (0.02258486469,2.651902177) (0.02428594726,2.609861186) (0.02611515465,2.568486678) (0.02808213718,2.527768085) (0.030197272,2.487695011) (0.0324717179,2.44825722) (0.03491747412,2.409444643) (0.03754744367,2.371247367) (0.04037550142,2.333655638) (0.0434165673,2.296659856) (0.046686685,2.260250574) (0.05020310659,2.224418493) (0.05398438358,2.189154464) (0.05805046478,2.15444948) (0.06242280151,2.120294679) (0.06712446082,2.08668134) (0.07218024714,2.053600877) (0.07761683317,2.021044844) (0.08346290058,1.989004927) (0.08974929135,1.957472943) (0.09650917044,1.92644084) (0.1037782008,1.895900693) (0.1115947315,1.865844704) (0.12,1.836265197)};
\addplot[black,dotted,no marks,forget plot] coordinates {(0.0077570947928673585,.3)(0.0077570947928673585,22)};
\node[anchor=north east] at (rel axis cs:.97,.97) {(a)};
\nextgroupplot[ymode=log,xlabel={$n$},ylabel={Coefficient magnitude},xmin=7.6,xmax=13.4,xtick={8,9,10,11,12,13},ymin=.00005,ymax=.10]
\addplot[black,mark=*,thick] coordinates {(8,0.04550062915) (9,0.03412131286) (10,0.03978153998) (11,0.03671396398) (12,0.04069113363) (13,0.03892668047)};
\addplot[blue!70!black,mark=triangle*,thick] coordinates {(8,0.003171724883) (9,0.002375289963) (10,0.001838488208) (11,0.001460772143) (12,0.001185667116) (13,0.0009795487384)};
\addplot[red!70!black,densely dashed,mark=square*,thick] coordinates {(8,0.003259029341) (9,0.002252372392) (10,0.001626225931) (11,0.001215242861) (12,0.0009337174719) (13,0.0007340497476)};
\addplot[black,dashdotted,mark=o] coordinates {(8,8.730445874e-05) (9,0.0001229175713) (10,0.0002122622775) (11,0.0002455292819) (12,0.0002519496445) (13,0.0002454989908)};
\node[anchor=north east] at (rel axis cs:.97,.97) {(b)};
\end{groupplot}
\end{tikzpicture}
\caption{Illustration of the competing singularities in the local cubic model, Eq.~\eqref{su:representative}. (a) Magnitudes of its positive leading (blue solid) and negative confluent (red dashed) curvature terms. The shaded region is the fitting window $1.04\leq J\leq1.10$; the dotted line is their extrapolated equality of magnitudes. Neither curve represents the full curvature, which also contains the regular background. (b) Magnitudes of the Taylor coefficients of the two assumed branch functions (triangles and squares), their sum (open circles), and the full calculated normalized low-field coefficients (filled circles). The two branch contributions have opposite signs; the full coefficients are negative over these orders. The plotted $s_{13}$ is numerical, not rationally certified.}
\label{sfig:cancel}
\end{figure}
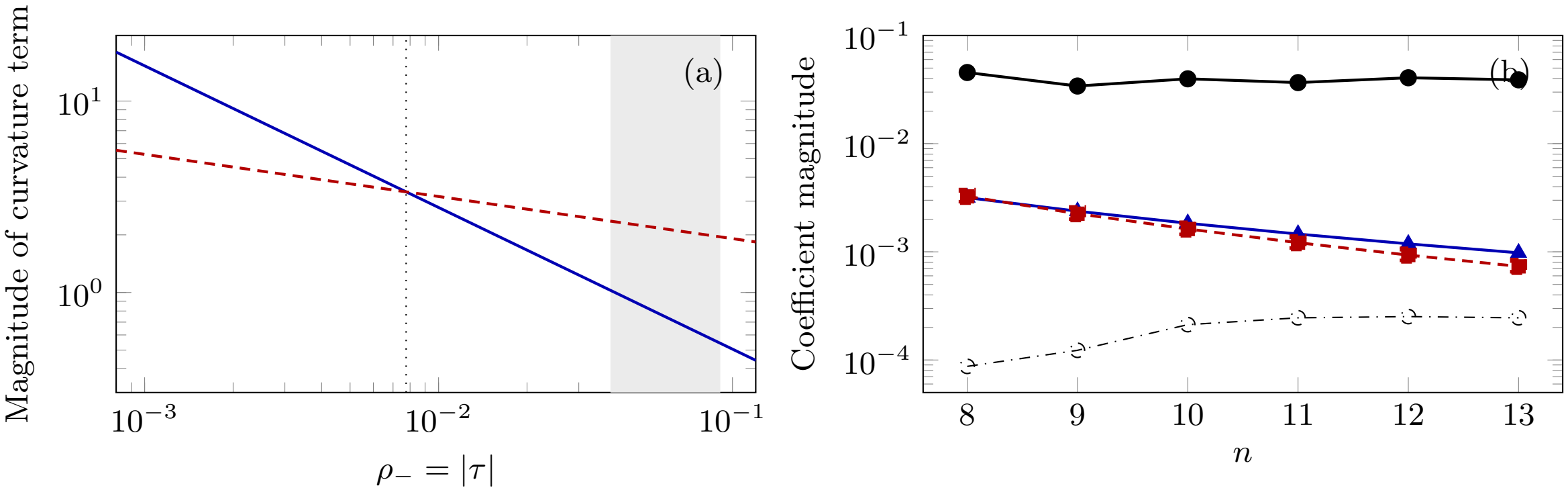

Taken together, the coefficient holdout and finite-size comparisons support an integrable leading curvature singularity with strong corrections. The high-field entropy and its continuation are better determined than the ordered-side amplitudes; the latter admit conditional estimates but not a controlled determination of the universal ratios of Eq.~\eqref{su:ratios}. This limitation does not affect the connected expansion or the exact rational coefficients. The calculation records, graph catalogues, coefficient certificates and continuation code are provided in the accompanying reproducibility package (see Data availability).

\subsection*{E. Cross-lattice critical tests and uncertainty analysis}
\label{supp:tritest}
The high-field diagnostics in Sec.~VI A establish the critical region and motivate the cross-lattice fits including confluent corrections.\par

\textit{Fig.~\ref{fig:critical}(a).} For both lattices we use the normalized curvature and Eq.~\eqref{su:coefficientLS}, with $\deltafit=0.52$ fixed and $0<\gamma<1$ free. For a background of degree $b$, the first $b+1$ coefficients fix the background and the remaining coefficients determine the three singular amplitudes and the exponent by relative least squares. We retain positive leading amplitude and positive curvature on a real screening grid. Selection among $b=1,2,3$ uses withheld high-order coefficients, comparing one common holdout on the square lattice and six successive holdouts on the triangular lattice. The RMS relative prediction errors for $b=1,2,3$ are respectively $0.04281\%,0.00147\%,0.00465\%$ (square) and $0.16211\%,0.10992\%,0.04539\%$ (triangular); thus the selected degrees are 2 and 3. At lower square-lattice powers, simpler backgrounds are used to leave enough fitted coefficients; the open symbol at power 10 uses four tail coefficients for four unknowns, with no residual degrees of freedom. The complete order sequence is tabulated in Table~\ref{stab:fig2data}. The lines are guides to the eye, not extrapolations in perturbative power. The selection criteria differ in sample size because the two series have different lengths; the quoted holdout errors are not directly comparable statistical scores. The $q_{\max}$ axis denotes maximum power (not coefficient count): $q_{\max}=2N_{\rm ser}$ for square and $N_{\rm ser}+1$ for triangular high-field series.

\begin{table}[!htbp]
\centering
\caption{Selected exponent estimates used in Fig.~\ref{fig:critical}(a). Blank entries denote no plotted estimate; $b$ is the background degree.}
\label{stab:fig2data}
\begin{tabular}{rccrr}
\hline\hline
$q_{\max}$ & $\gamma_\square$ & $\gamma_\triangle$ & $b_\square$ & $b_\triangle$\\\hline
10 & 0.772364 & 0.608986 & 0 & 3\\
11 &  & 0.654030 &  & 3\\
12 & 0.777013 & 0.681002 & 0 & 3\\
13 &  & 0.697122 &  & 3\\
14 & 0.773681 & 0.707313 & 1 & 3\\
15 &  & 0.713838 &  & 3\\
16 & 0.724740 & 0.718076 & 2 & 3\\
17 &  & 0.720835 &  & 3\\
18 & 0.725605 &  & 2 & \\
20 & 0.725155 &  & 2 & \\
\hline\hline
\end{tabular}
\end{table}
\textit{Table~\ref{tab:universality}: exponent and same-side ratio uncertainties.} We use a systematic ensemble rather than statistical standard errors. At the nominal critical fields, exponent fits vary $b=1,2,3$ and the last three available series lengths, with at least five tail coefficients; the same positivity screening is applied. The nonlinear search samples $0.05\leq\gamma\leq0.97$ and refines local minima; near degeneracy $|\gamma-0.52|\leq10^{-5}$ is excluded. Positivity is checked at 250 equally spaced points from 0 to 0.99 and at $1-10^{-k}$ for $k=2,\ldots,6$. This finite grid is a numerical screen, not a proof of positivity. The extrema are $[0.724740,0.762367]$ (8 fits, square) and $[0.713838,0.805327]$ (9 fits, triangular). For a selected value $v_0$ rounded to the displayed precision, the reported symmetric uncertainty is $\max_i|v_i-v_0|$, rounded upward to that precision. Since $\widetilde\gamma=\gamma-0.52$, the two exponent errors are fully correlated and do not test the independent correction exponent.

For the same-side ratio we fix the theoretical $\gamma$ and $\deltaw$, vary the last three truncations and tail starting index $j_0$ (2--4 square, 2--8 triangular, at least four tail coefficients), and calculate each ratio $\widetilde A_{+,i}/A_{+,i}$ directly before finding its extrema. This accounts for correlated amplitudes. The selected ratios $-2.933334$ and $-2.986129$ and the nominal-field ensemble intervals $[-3.045088,-2.904633]$ (9 fits) and $[-3.072375,-2.785641]$ (21 fits) give the uncertainties in Table~\ref{tab:universality}. These spreads exclude critical-location uncertainty. Varying the square input by $\pm6\times10^{-6}$ and the triangular input by $\pm0.010$ gives illustrative sensitivity tests, not additional statistical errors. For the triangular lattice the leading-exponent range widens to $0.660$--$0.872$ and the same-side ratio range to $[-4.38,-1.34]$. Thus the close central values alone do not establish universality. Figure~\ref{sfig:normcurv} illustrates the same-side comparison using the full coefficient-preserving high-field branches, with the leading power and amplitude divided out. The asymptotic limit of unity follows by construction, while the finite-$\tau$ deviation reflects both corrections and the regular background.

\begin{figure}[!htbp]
\centering
\includegraphics[width=.60\textwidth]{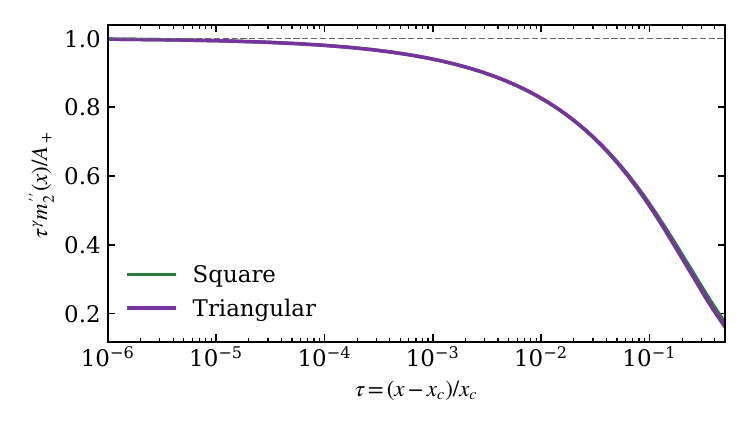}
\caption{Disordered-side comparison of the selected square (green) and triangular (purple) continuations. The normalized quantity $\tau^\gamma m_2''(x)/A_+$ approaches one as $\tau\to0^+$. Both theoretical exponents are imposed. The curves are not independent measurements of universality; they illustrate the relative corrections in the two series-based continuations.}
\label{sfig:normcurv}
\end{figure}
 The fitting records and critical-location sensitivity tests accompany the code.

\textit{Sensitivity of the cross-phase amplitude ratios.} The selected square continuation gives $A_+=0.0416761$ and $A_-=0.0490216$, corresponding to $A_+/A_-\simeq0.85$. This value characterizes the selected continuation rather than a determination of the universal ratio. The unconstrained triangular continuation has $A_-=0$ in its selected model. To investigate the sensitivity of the ordered amplitudes, we scan ordered branches independently at fixed theoretical exponents, matching the corresponding high-field entropy and slope. In addition to the rational remainder of Sec.~V, we allow an explicit candidate negative-axis branch, replacing $(1-z)^{r_{\rm m}}P(z)/Q(z)$ by $(1-z)^{r_{\rm m}}(1+z/\rho)^{-\alpha}P(z)/Q(z)$, where $\rho>0$. This is a tested approximation, not an identification of a physical singularity. Scans use exact low-field coefficients only, excluding the numerical square order-26 coefficient, and minimize the RMS relative error of the last four successive one-coefficient holdouts. The candidate branch parameters are $\rho\in\{0.9,1.15,1.32,1.6,2\}$ and $\alpha\in\{-1/2,1/2,3/2\}$, together with the plain rational remainder ($\alpha=0$). We use $r_{\rm m}=2,3$, $M=2,3,4$, the values of $u=A_-/A_+$ in Table~\ref{stab:ratioProfile}, and $\widetilde A_-/\widetilde A_+\in\{0,\pm1/2,\pm1,\pm2,\pm4,\pm6\}$. Screening rejects poles within 0.015 of the interval and entropy outside $[0,\ln2]$ (tolerance $10^{-8}$) on the grid of 151 equally spaced points in $[0,1]$ and $z=1-10^{-k}$ for $k=2,\ldots,6$. The best errors with the extra branch are $5.34\%$ and $6.22\%$; imposing the common ratio near $0.85$ yields $5.67\%$ and $7.04\%$, respectively. Models with small or vanishing $A_-$ are almost equally predictive, so these scans do not establish a finite upper bound on the physical ratio. Table~\ref{stab:ratioProfile} displays the resulting shallow prediction-error profile. In the separate rational-background family, imposing both leading and subleading cross-phase ratios also performs poorly; the exact numerical score depends on the scan grid and selection protocol. Neither constraint is used in the purple curve.

\begin{table}[!htbp]
\centering
\caption{Minimum RMS relative holdout errors (percent) in the independent ordered-side scans allowing an explicit competing negative-axis branch, at fixed $u=A_-/A_+$. The starred row tests compatibility with the frozen square continuation. $u=0$ corresponds to a vanishing leading ordered amplitude in the trial function, not a measured amplitude.}
\label{stab:ratioProfile}
\begin{tabular}{rcc}
\hline\hline
$u$ & Square & Triangular \\\hline
0 & 5.42 & 6.56 \\
0.05 & 5.38 & 6.49 \\
0.1 & 5.36 & 6.43 \\
0.25 & 5.34 & 6.29 \\
0.5 & 5.47 & 6.22 \\
1 & 5.71 & 6.70 \\
$1.1763^*$ & 5.67 & 7.04 \\
1.5 & 5.95 & 7.83 \\
2 & 6.23 & 9.36 \\
3 & 6.99 & 9.90 \\
4 & 6.19 & 8.38 \\
\hline\hline
\end{tabular}
\end{table}

The original square rational-background selection also depends on the numerical order-26 coefficient. Repeating the selection with only the exact coefficients, using the three common holdouts $s_{10},s_{11},s_{12}$, gives $A_+/A_-\simeq1.70$ (RMS relative prediction error $7.85\%$). As a further test we replace the rational remainder by $(1-z)^{r_{\rm m}}P(w)/Q(w)$ with $w=(\sqrt{1+z/\rho}-1)/(\sqrt{1+z/\rho}+1)$, retaining the fixed full-order high-field matching data. The scan uses the last four successive coefficient holdouts, $\rho\in\{0.9,1.15,1.32,1.6,2,3,5,\infty\}$ (the last denoting the original variable $z$), $r_{\rm m}=2,3$, $M=1,2,3,4$, $u\in\{0,0.05,0.1,0.25,0.5,0.75,1,1/0.85,1.5,2,3,4\}$ and the same correction-amplitude grid as above. The pole screen is applied in the normalized variable $w/w(1)$ (or $z$ for the original variable), with the same entropy screen. The minima occur at $u=0$ on both lattices, also when the numerical square order-26 coefficient is included. This is a property of the selection protocol, not evidence for a vanishing physical amplitude. Table~\ref{stab:ratioSensitivity} summarizes the model dependence; the additional scan code and records accompany the reproducibility package.

\begin{table}[!htbp]
\centering
\caption{Sensitivity of the leading cross-phase ratio $A_+/A_-$ to the ordered continuation family. Entries are selected model values, not independent physical estimates. ``Unresolved'' indicates a selected vanishing leading ordered amplitude, for which the ratio is undefined; a dash denotes a test not performed.}
\label{stab:ratioSensitivity}
\begin{tabular}{lcc}
\hline\hline
Ordered continuation family & Square & Triangular\\\hline
Original selected continuation & $0.85$ & Unresolved\\
Exact-only rational, common holdouts & $1.70$ & ---\\
Extended negative-axis branch & $4.00$ & $2.00$\\
Conformal-variable rational remainder & Unresolved & Unresolved\\
\hline\hline
\end{tabular}
\end{table}

Indeed, for any integer $K$ larger than the last available low-field index, adding $\epsilon z^K(1-z)^p$ preserves the known series, critical entropy, slope and analytic background, while changing the leading curvature amplitude by $2^pp(p-1)\epsilon/x_c^2$. The entropy shift has maximum magnitude $|\epsilon|[K/(K+p)]^K[p/(K+p)]^p$, arbitrarily small at fixed amplitude shift. The finite series and matching alone do not determine the amplitude uniquely; additional physical constraints or near-critical data are needed. The two-lattice evidence for common leading scaling is therefore stronger than that for any numerical amplitude ratio. No triangular-lattice QMC input is used.
\FloatBarrier

\FloatBarrier
\section*{VII. Ground-state overlaps and tests of ordinary surface criticality}
\label{supp:overlap}
The surface hyperscaling argument of Sec.~IV D does not by itself identify the fixed point of the microscopic replica junction. Here we investigate the ordinary-product candidate of Sec.~IV C by comparing the second stabilizer R\'enyi entropy with a simpler boundary observable of the same Hamiltonian. This comparison tests a multiplicity of surface free energies rather than a numerical cross-phase amplitude ratio. A second diagnostic uses a magnetic source on a folded replica. All expansions below are independent of QMC data and use the conventions of Sec.~II. Superscripts $+$ and $-$ denote the disordered and ordered phases, respectively.

\subsection*{A. Overlap as an excess free energy of two free surfaces}
\label{supp:overlapmapping}
Let $|X_+\rangle=|+_X\rangle^{\otimes N}$ and define the logarithmic overlap density
\begin{equation}
 P_X(x)=-\lim_{N\to\infty}\frac{1}{N}\ln|\langle X_+|\psi(x)\rangle|^2.
 \label{su:overlapdef}
\end{equation}
In the ordered phase we use the same symmetry-broken branch and frozen-exterior prescription as in the low-field SRE expansion. The finite-system overlap of a symmetric cat state differs from the corresponding broken-sector overlap by a factor that does not change the thermodynamic density when the sectors become orthogonal and their overlap magnitudes are equal. We do not require a cat-state perturbation theory.

For the projection state of Sec.~IV A, the finite-volume squared overlap is exactly
\begin{equation}
 |\langle X_+|\psi_T\rangle|^2=
 \frac{\langle b|e^{-TH}|X_+\rangle\langle X_+|e^{-TH}|b\rangle}{\langle b|e^{-2TH}|b\rangle}.
 \label{su:overlappartition}
\end{equation}
The $Z$-basis boundary wavefunction is $\langle\boldsymbol s|X_+\rangle=2^{-N/2}$, independent of the spin configuration. Thus the numerator describes two independent half-spaces with unconstrained spins at their common time coordinate, rather than a joined pair with a gluing constraint. The factor $2^{-N}$ in the product of boundary wavefunctions contributes only a constant to the logarithmic density. The denominator removes the bulk free energy and the external boundary contributions in the limit of large $T$. In the ferromagnetic Trotter representation these are unenhanced, symmetry-preserving free surfaces (with a boundary-layer convention depending on the discretization). Their conventional infrared candidate is the ordinary surface universality class~\cite{eisenriegler,diehl,krech}. The identification requires that the free surface itself not undergo a separate ordering transition.

For nonnegative normalized ground-state amplitudes in the $Z$ basis, an alternative exact characterization is obtained with $p_{\boldsymbol s}=|\psi(\boldsymbol s)|^2$. The participation R\'enyi entropy at index $1/2$ is $S_{1/2}^{(Z)}=2\ln\sum_{\boldsymbol s}\sqrt{p_{\boldsymbol s}}$. Since the sum equals $\sum_{\boldsymbol s}\psi(\boldsymbol s)$, Eq.~\eqref{su:overlapdef} is equivalently
\begin{equation}
 P_X=\ln2-\lim_{N\to\infty}\frac{S_{1/2}^{(Z)}}{N}.
\end{equation}
The connection between the index $1/2$ and a free Ising boundary in one-dimensional quantum systems is discussed in Ref.~\cite{stephanfree}. The present comparison concerns the singular thermodynamic density in two spatial dimensions. No optimization over product states is performed; $P_X$ is not the geometric entanglement.

\subsection*{B. Surface multiplicity and cancellation of the leading singularity}
\label{supp:overlapmultiplicity}
Suppose that the hard code-constrained junction of Eq.~\eqref{su:localprojector} flows to the product of eight ordinary surfaces and that Eq.~\eqref{su:overlappartition} flows to two ordinary surfaces. In particular assume regular scaling in the irrelevant boundary fields, no separate singular junction contribution of leading order, and compatible ordered bulk sectors. For the same microscopic Hamiltonian, both observables share the bulk thermal scaling field $u_t$ and the spatial metric $\ell_0$ of Eq.~\eqref{su:RG}. Let $f_{\mathrm{ord},\pm}$ denote the singular excess free-energy density of one ordinary half-space, in the same units per lattice site. At the product fixed point the free energies add, giving at leading order
\begin{align}
 P_{X,\mathrm{sing}}^\pm &=2f_{\mathrm{ord},\pm}+o(|\tau|^{2\nu}),\\
 m_{2,\mathrm{sing}}^\pm &=8f_{\mathrm{ord},\pm}+o(|\tau|^{2\nu}).
\end{align}
Writing $f_{\mathrm{ord},\pm}=\ell_0^{-2}|u_t|^{2\nu}q_{\mathrm{ord},\pm}$ at leading order, the factors of $a_t^{2\nu}$ and $\ell_0^{-2}$ are common to the two observables on each lattice. The leading surface terms thus cancel in the difference $\mathcal D=m_2-4P_X$:
\begin{equation}
 \mathcal D_{\mathrm{sing}}^\pm=o(|\tau|^{2\nu}).
 \label{su:overlapfactor}
\end{equation}
This is an infrared prediction for the specified fixed point, not a microscopic identity at all couplings. It is stronger than equality of the critical powers alone. In particular, ordinary surface hyperscaling predicts a leading overlap curvature exponent $2-2\nu$, the same exponent obtained independently for the SRE from defect hyperscaling in Sec.~IV D. With the regular scaling expansion just described, the corresponding curvature diagnostic is
\begin{equation}
 \lim_{\tau\to0^\pm}|\tau|^\gamma\mathcal D''(x)=0.
 \label{su:overlapcancel}
\end{equation}
This derivative statement follows from the scaling expansion, not from differentiating an arbitrary little-$o$ bound. Corrections can differ between microscopic surfaces even if their limiting fixed point is identical. In the strict product scaling description the common bulk irrelevant contribution to the ordinary surface free energy also cancels; distinct boundary irrelevant fields, including a displacement contribution of relative power $\nu$, need not cancel. We test residual powers below without assuming that either the bulk or boundary correction exhausts the finite-order behavior. Equation~\eqref{su:ordinaryRG} establishes irrelevance of the leading symmetry-allowed inter-replica spin coupling at the ordinary product; it does not by itself establish stability against every perturbation or identify the basin of attraction of the hard junction.

\subsection*{C. Linked-cluster calculation of the overlap and difference}
\label{supp:overlapseries}
Use the intermediate-normalized finite-cluster wavefunction $|\phi\rangle=\sum_S A_S|S\rangle$, $A_\varnothing=1$, in the reference basis of Sec.~II. Denote the norm by $\mathcal N=\sum_S A_S^2$ and the amplitude sum by $\mathcal L=\sum_S A_S$; the coefficients are real for the ferromagnetic TFIM. On a $k$-site cluster the unnormalized fourth Pauli moment is $\mathcal M=2^{-k}\sum_P\langle\phi|P|\phi\rangle^4$. At high field the $X$-polarized product is the reference vector, so its overlap probability is $1/\mathcal N$. At low field the $X$-polarized vector has equal coefficients $2^{-k/2}$ in the reference $Z$ basis; its overlap probability is $2^{-k}\mathcal L^2/\mathcal N$. The finite-cluster overlap excesses relative to the reference are therefore
\begin{align}
 E_X^+(c)&=\ln\mathcal N,\\
 E_X^-(c)&=\ln\mathcal N-2\ln\mathcal L.
\end{align}
The density at the low-field reference is $\ln2$ and at the high-field reference is zero. The normalization of the SRE is $M_2=4\ln\mathcal N-\ln\mathcal M$. Hence the excesses of $\mathcal D$ are particularly simple:
\begin{align}
 E_{\mathcal D}^+(c)&=-\ln\mathcal M,\\
 E_{\mathcal D}^-(c)&=8\ln\mathcal L-\ln\mathcal M,
 \label{su:directdifference}
\end{align}
with reference densities $0$ and $-4\ln2$, respectively. The normalization term cancels exactly, before cluster subtraction.

Both overlap probabilities and unnormalized moments factorize for disconnected active supports under the assumptions of Sec.~I A. Thus the connected-support proof applies to their logarithms. For each of the excesses $E_O$ above, recursively define
\begin{equation}
 W_O(c)=E_O(c)-\sum_{s\subsetneq c} C_{cs}W_O(s),\qquad
 O(g)=O(0)+\sum_c L(c)W_O(c;g).
\end{equation}
Linearity of connected subtraction implies $W_{\mathcal D}=W_{m_2}-4W_{P_X}$ at each common order. We use induced site supports in the ordered phase and bond supports in the disordered phase. In the former, $\mathcal L$ contains odd perturbative powers: a connected $k$-site support can first contribute at order $x^k$, in contrast to the stronger $x^{2k}$ restriction of the SRE. The finite cluster excitation energy, in units of $J$, is $2z_{\rm nn}|S|-4e_c(S)$ for the frozen ordered exterior, where $e_c(S)$ counts bonds internal to the flipped set. In the high-field reference the excitation energy in units of $h$ is $2|S|$. Norm contributions require even parity at each vertex of the perturbative multigraph and hence closed covering walks. The absence of odd high-field powers on the square lattice follows also from its bipartite symmetry. No such restriction applies to the triangular high-field expansion.

For completeness the calculation uses the same intermediate-normalized recurrence as in Sec.~I B, with excitation gap $D(S)$ and dimensionless energy correction $\mathcal E(g)=\sum_{j\ge1}e_jg^j$. For elementary flip masks $F_b$, the coefficients $A_{S,q}$ satisfy
\begin{align}
 e_q&=-\sum_b A_{F_b,q-1},\\
 D(S)A_{S,q}&=\sum_b A_{S\triangle F_b,q-1}+\sum_{j=1}^{q-1}e_j A_{S,q-j}\quad(S\ne\varnothing).
\end{align}
The reference coefficient is one at order zero and zero at higher orders. The norm and the amplitude sum are obtained by convolution and linear summation, respectively. If $B(g)=1+\sum_{q\ge1}b_qg^q$ and $\ln B=\sum_{q\ge1}\ell_qg^q$, the formal logarithm is evaluated using
\begin{equation}
 \ell_q=b_q-\frac1q\sum_{j=1}^{q-1} j\ell_jb_{q-j}.
\end{equation}
This procedure requires only rational arithmetic. The highest-order overlap runs use integer-scaled wavefunction coefficients and exact GMP rational accumulation, with the connected-subtraction weights evaluated on graph types and their lattice embeddings. No extrapolation or field-theoretical constraint enters the coefficient calculation.

Write the resulting series as
\begin{equation}
 P_X^+(\lambda)=\sum_{q\ge2}p_q^+\lambda^q,\qquad
 P_X^-(x)=\ln2+\sum_{q\ge1}p_q^-x^q.
\end{equation}
The square high-field expansion is complete through power 18 and the triangular expansion through power 13; the ordered expansions reach powers 13 and 12, respectively. These give 46 nonzero overlap coefficients in total, distinct from the 48 SRE coefficients reported in the Letter. Table~\ref{stab:overlapcoefficients} lists numerical representations; exact numerator-denominator pairs are supplied in the coefficient ledgers. The square high-field order-20 catalogue is available but its overlap arithmetic has not been completed.

\begin{table}[!htbp]
\centering
\caption{Overlap series coefficients. The low-field constant is $\ln2$ and the high-field constant is zero. Entries are decimal representations of exact rational coefficients; full rational ledgers accompany the reproducibility package. A dash denotes an uncalculated order.}
\label{stab:overlapcoefficients}
\begin{tabular}{rcccc}\hline\hline
$q$ & $p_{q,\square}^+$ & $p_{q,\triangle}^+$ & $p_{q,\square}^-$ & $p_{q,\triangle}^-$\\\hline
1 & $0$ & $0$ & $-2.50000000\times10^{-1}$ & $-1.66666667\times10^{-1}$\\
2 & $1.25000000\times10^{-1}$ & $1.87500000\times10^{-1}$ & $1.04166667\times10^{-2}$ & $5.55555556\times10^{-3}$\\
3 & $0$ & $3.75000000\times10^{-1}$ & $-1.30208333\times10^{-3}$ & $-2.86596120\times10^{-4}$\\
4 & $3.71093750\times10^{-1}$ & $1.06054688\times10^{0}$ & $3.09244792\times10^{-4}$ & $3.97481523\times10^{-5}$\\
5 & $0$ & $3.18750000\times10^{0}$ & $-3.28459563\times10^{-5}$ & $-4.02985768\times10^{-6}$\\
6 & $1.49186198\times10^{0}$ & $1.05952148\times10^{1}$ & $9.34081439\times10^{-6}$ & $8.32462248\times10^{-7}$\\
7 & $0$ & $3.67734375\times10^{1}$ & $-1.96215210\times10^{-6}$ & $-7.43962105\times10^{-8}$\\
8 & $7.66837311\times10^{0}$ & $1.33154797\times10^{2}$ & $8.19883037\times10^{-7}$ & $1.89292626\times10^{-8}$\\
9 & $0$ & $4.96610972\times10^{2}$ & $-9.44220021\times10^{-8}$ & $-1.78826611\times10^{-9}$\\
10 & $4.45636210\times10^{1}$ & $1.89865839\times10^{3}$ & $3.85432367\times10^{-8}$ & $5.07618511\times10^{-10}$\\
11 & $0$ & $7.40501578\times10^{3}$ & $-7.63876674\times10^{-9}$ & $-4.86258133\times10^{-11}$\\
12 & $2.80986567\times10^{2}$ & $2.93676625\times10^{4}$ & $3.90390692\times10^{-9}$ & $1.46966575\times10^{-11}$\\
13 & $0$ & $1.18124120\times10^{5}$ & $-4.52933227\times10^{-10}$ & ---\\
14 & $1.87565133\times10^{3}$ & --- & --- & ---\\
15 & $0$ & --- & --- & ---\\
16 & $1.30611427\times10^{4}$ & --- & --- & ---\\
17 & $0$ & --- & --- & ---\\
18 & $9.39638671\times10^{4}$ & --- & --- & ---\\
\hline\hline
\end{tabular}
\end{table}

The square order-14 high-field graph catalogue was independently reproduced, and separate exact-arithmetic implementations agree through order 14 on square and order 12 on triangular. The highest-order high-field calculations reproduce the lower-order coefficients. The new ordered catalogues have 8740 graph types through size 13 on square and 21425 through size 12 on triangular. Their arithmetic was partitioned into 24 and 32 disjoint batches, respectively. The exact sums reproduce the lower-order ledgers. A second complete independent enumeration at the highest new orders has not been performed. For the difference observable, we separately evaluated Eq.~\eqref{su:directdifference} by direct finite-cluster moment calculation and recursive subtraction through sixth perturbative order on both lattices in both phases. Every coefficient agrees with the difference of the separately evaluated ledgers. At higher common orders we use the exact linear combination of the ledgers, not a second high-order Pauli-moment replay. For example,
\begin{align}
 \mathcal D_\square^+(\lambda)&=-\frac7{64}\lambda^4-\frac{105}{256}\lambda^6+O(\lambda^8),\\
 \mathcal D_\square^-(x)&=-4\ln2+x+\frac{x^2}{48}+\frac{x^3}{192}-\frac{137x^4}{46080}+\frac{1453x^5}{11059200}-\frac{867439x^6}{18579456000}+O(x^7).
\end{align}
The arithmetic programs, catalogues, batch logs, exact overlap and difference ledgers, and verification routines accompany the reproducibility package.

\subsection*{D. Disordered-side tests of surface multiplicity}
\label{supp:overlaphigh}
Let $a_q=[\lambda^q]m_2^+$, in the physical high-field variable $\lambda=1/x$. If the leading physical critical singularity controls the large-order coefficients of both observables, Eq.~\eqref{su:overlapfactor} implies
\begin{equation}
 r_q=\frac{a_q}{4p_q^+}\longrightarrow 1
 \label{su:overlapratio}
\end{equation}
along nonzero coefficient indices. For example, for an isolated leading singularity proportional to $(1-z)^{2\nu}$, its $n$th Taylor coefficient behaves as $n^{-2\nu-1}/\Gamma(-2\nu)$, with the same conversion from $\tau$ to $z$ for each observable on a given lattice. The square lattice uses $z=(x_c/x)^2$ to remove the bipartite pair of critical points; the triangular lattice uses $z=x_c/x$. Competing singularities at comparable distance from the origin may modify this argument. The finite-order ratios need not be close to one in general. The exact equality at second order (and third order on triangular) follows from local perturbation theory and is not a test of the infrared fixed point.

\begin{table}[!htbp]
\centering
\caption{Ratios of exact high-field SRE coefficients to four times the overlap coefficients, at common available powers. A dash denotes an absent or uncalculated coefficient; no continuation or critical input enters these ratios.}
\label{stab:overlapratios}
\begin{tabular}{rcc}\hline\hline
$q$ & Square & Triangular\\\hline
2 & 1.000000 & 1.000000\\
3 & --- & 1.000000\\
4 & 0.926316 & 0.961326\\
5 & --- & 0.948529\\
6 & 0.931268 & 0.946772\\
7 & --- & 0.949530\\
8 & 0.938587 & 0.953083\\
9 & --- & 0.956667\\
10 & 0.947719 & 0.960000\\
11 & --- & 0.963050\\
12 & 0.955367 & 0.965812\\
13 & --- & 0.968301\\
14 & 0.961482 & ---\\
15 & --- & ---\\
16 & 0.966391 & ---\\
17 & --- & ---\\
18 & 0.970370 & ---\\
\hline\hline
\end{tabular}
\end{table}

The data in Table~\ref{stab:overlapratios} show a systematic increase of $r_q$ from power four onward on square and from power six onward on triangular. The last available values differ from one by about $3\%$. This trend is computed directly from the rational series and is independent of the critical-field input and any continuation. It is consistent with, but does not prove, the asymptotic relation.

A second test compares independent curvature fits at the same available truncation orders. For either $O=m_2$ or $O=4P_X$ define the transformed curvature $F_O(z)=x^4O''(x)/x_c^2$ with $z=(x_c/x)^\kappa$, $\kappa=2$ (square) or 1 (triangular). Its coefficient at index $(q-2)/\kappa$ is $q(q+1)o_qx_c^{-q}$ when $O=\sum_q o_q\lambda^q$. We fit
\begin{equation}
 F_O(z)=\sum_{j=0}^b B_jz^j+\sum_{\delta\in\mathcal S}K_\delta(1-z)^{-\gamma+\delta},\qquad 0\in\mathcal S,
 \label{su:overlapfit}
\end{equation}
with $\gamma=0.740058$, $\deltaw=0.52267434$, $\nu=0.629971$ and the nominal fields $x_c=3.04433,4.768$. The coefficient functions are $(\gamma-\delta)_j/j!$ with rising factorial. The fitted curvature amplitude is $A_O=K_0/(x_c^2\kappa^\gamma)$. In contrast to a fit enforcing Eq.~\eqref{su:overlapfactor}, each observable has its own independent leading amplitude and correction coefficients. The least-squares objective uses equal absolute weights in the normalized curvature coefficient variable. The last two coefficients are withheld successively and predicted by refitting the lower coefficients. These diagnostics do not impose positivity or use the full continuation screening of Sec.~VI; they compare the same models on identical orders. The complete results are given in Table~\ref{stab:overlapfitresults}, including the less predictive background choices.

\begin{table}[!htbp]
\centering
\caption{Normalized comparisons of independently fitted leading curvature terms at common disordered-series orders. W: bulk Wegner correction; D: displacement power; A: analytic relative correction. $E_m,E_P$ are successive two-holdout RMS relative errors (percent). These are diagnostic fits, not statistical error estimates.}
\label{stab:overlapfitresults}
\begin{tabular}{lclrrr}\hline\hline
Lattice & $b$ & Corrections & $K_0^{(m_2)}/K_0^{(4P_X)}$ & $E_m$ & $E_P$\\\hline
Square & 0 & none & 0.9459 & 10.163 & 7.655\\
Square & 0 & W & 0.9773 & 2.780 & 1.562\\
Square & 0 & D & 0.9713 & 3.260 & 1.946\\
Square & 0 & W+A & 1.0167 & 0.245 & 0.049\\
Square & 0 & W+D & 1.0426 & 0.093 & 0.244\\
Square & 1 & none & 0.9506 & 7.574 & 5.454\\
Square & 1 & W & 0.9960 & 0.930 & 0.362\\
Square & 1 & D & 0.9883 & 1.182 & 0.549\\
Square & 1 & W+A & 1.0421 & 0.039 & 0.082\\
Square & 1 & W+D & 1.0711 & 0.041 & 0.055\\
Square & 2 & none & 0.9552 & 5.534 & 3.838\\
Square & 2 & W & 1.0088 & 0.409 & 0.207\\
Square & 2 & D & 1.0000 & 0.543 & 0.301\\
Square & 2 & W+A & 1.0371 & 0.018 & 0.006\\
Square & 2 & W+D & 1.0545 & 0.044 & 0.007\\
Triangle & 0 & none & 0.9628 & 11.896 & 11.456\\
Triangle & 0 & W & 0.9421 & 3.508 & 1.616\\
Triangle & 0 & D & 0.9448 & 4.111 & 2.271\\
Triangle & 0 & W+A & 0.9887 & 1.389 & 0.686\\
Triangle & 0 & W+D & 1.0219 & 0.950 & 0.475\\
Triangle & 1 & none & 0.9565 & 9.168 & 8.030\\
Triangle & 1 & W & 0.9629 & 2.204 & 1.077\\
Triangle & 1 & D & 0.9614 & 2.544 & 1.395\\
Triangle & 1 & W+A & 1.0251 & 0.113 & 0.219\\
Triangle & 1 & W+D & 1.0620 & 0.325 & 0.322\\
Triangle & 2 & none & 0.9557 & 7.595 & 6.318\\
Triangle & 2 & W & 0.9797 & 0.896 & 0.298\\
Triangle & 2 & D & 0.9757 & 1.116 & 0.488\\
Triangle & 2 & W+A & 1.0387 & 0.147 & 0.158\\
Triangle & 2 & W+D & 1.0751 & 0.083 & 0.139\\
\hline\hline
\end{tabular}
\end{table}

The normalized comparisons of the two independently fitted leading singular terms are close to unity in the fit families including confluent corrections, although the degree of agreement varies with the model. The individual fit coefficients are retained in the accompanying data files. The same models with an analytic or displacement correction generally improve prediction errors, without uniquely separating corrections. The ranges in the table are descriptive model spreads at the nominal fields, not controlled uncertainty intervals. In particular the sensitivity to the triangular critical field discussed in Sec.~VI E remains relevant. No fit constrains the amplitudes to be equal, and the original full-order SRE continuation of the Letter is unchanged.

To estimate the exponent independently, we also release the leading exponent in Eq.~\eqref{su:overlapfit}, retaining the nominal critical fields and the correction powers. For each of the W, W+A, and W+D families and each background degree, we scan $\gamma$ from 0.1 to 1.3 in steps of 0.005 (also including $2-2\nu$), fitting the two observables separately by the same absolute-weight objective. Table~\ref{stab:overlapfreegamma} reports the minima using all common coefficients. On square the overlap estimates range from 0.690 to 0.820, and the two-correction fits include values close to the hyperscaling prediction 0.740058. On triangular the spread is wider (0.620--0.915). The complete exponent profiles, including two successive predictions with the exponent selected on each training prefix, are supplied with the code. The nominal hyperscaling exponent predicts the overlap coefficients accurately in several fit families including confluent corrections (Table~\ref{stab:overlapfitresults}). These independent overlap data are consistent with $\gamma=2-2\nu$ but do not determine it precisely; the assumed critical fields, correction powers and regular backgrounds limit this diagnostic.

\begin{table}[!htbp]
\centering
\caption{Free leading curvature exponent in the common-order disordered series, at the nominal fields. Values minimize the full-series absolute coefficient residual on the specified grid; no common exponent or equality of leading terms is imposed. The model spread is not an uncertainty interval.}
\label{stab:overlapfreegamma}
\begin{tabular}{clrrrr}\hline\hline
 & & \multicolumn{2}{c}{Square} & \multicolumn{2}{c}{Triangular}\\
$b$ & Corrections & $m_2$ & $4P_X$ & $m_2$ & $4P_X$\\\hline
0 & W & 0.880 & 0.820 & 0.860 & 0.785\\
0 & W+A & 0.770 & 0.730 & 0.975 & 0.855\\
0 & W+D & 0.730 & 0.690 & 1.000 & 0.900\\
1 & W & 0.820 & 0.770 & 0.925 & 0.825\\
1 & W+A & 0.755 & 0.780 & 0.700 & 0.670\\
1 & W+D & 0.725 & 0.785 & 0.645 & 0.620\\
2 & W & 0.800 & 0.770 & 0.825 & 0.760\\
2 & W+A & 0.725 & 0.745 & 0.850 & 0.910\\
2 & W+D & 0.695 & 0.730 & 0.860 & 0.915\\
\hline\hline
\end{tabular}
\end{table}

As a matched predictive test of cancellation at the prescribed hyperscaling exponent, we repeat the W, W+A and W+D fits jointly, sharing only the coefficient $K_0$ between $m_2$ and $4P_X$ and leaving all correction and background terms independent. With the same two successive holdouts, the pooled RMS relative errors (four predictions) for the W family with a linear background change from 0.706\% to 0.652\% (square) and from 1.734\% to 1.684\% (triangular) upon imposing the constraint. For W+A with a quadratic background they change from 0.013\% to 0.122\% and from 0.152\% to 0.253\%, respectively. The constraint thus remains compatible with accurate coefficient predictions, although it can worsen the errors. The complete set of 18 matched comparisons is supplied with the code. These are descriptive predictive checks at fixed $\gamma$, not an independent exponent determination.

A third test uses the curvature coefficients of $\mathcal D^+$ directly. At fixed background degree $b$ we compare single singular terms with curvature exponents $\gamma$, $\gamma-\deltaw$ and $\gamma-\nu$. The latter two test whether a weaker effective singularity accounts for the data when the leading amplitude cancels. Equation~\eqref{su:overlapfit} with one singular term is fitted exactly as above, including the same two successive holdouts. Table~\ref{stab:overlapdifference} reports the results for all three background degrees.

\begin{table}[!htbp]
\centering
\caption{Disordered difference curvature: two-holdout RMS errors (percent), using one singular basis with the indicated curvature exponent, at fixed background degree $b$.}
\label{stab:overlapdifference}
\begin{tabular}{lcrrr}\hline\hline
Lattice & $b$ & $\gamma$ & $\gamma-\Delta_{\rm W}$ & $\gamma-\nu$\\\hline
Square & 0 & 69.90 & 13.25 & 29.19\\
Square & 1 & 60.09 & 6.26 & 5.62\\
Square & 2 & 48.65 & 11.61 & 4.04\\
Triangle & 0 & 3.85 & 63.78 & 73.61\\
Triangle & 1 & 25.71 & 28.35 & 38.56\\
Triangle & 2 & 31.44 & 11.22 & 19.72\\
\hline\hline
\end{tabular}
\end{table}

On square, the weaker powers predict the withheld coefficients better for all three background degrees tested. On triangular the comparison depends strongly on the background; the constant background favors the uncancelled leading power and the quadratic one favors a weaker singularity. Fits with two singular terms introduce further model dependence (records in the reproducibility package). To test whether a small uncancelled leading term can coexist with weaker powers, we also fit the difference curvature with all three powers $\gamma$, $\gamma-\deltaw$ and $\gamma-\nu$, comparing with the otherwise identical fit omitting the leading term. Across $b=0,1,2$ the free leading term improves the two-holdout errors on both lattices; its fitted coefficient is approximately 2--7\% of the SRE leading coefficient from the corresponding unconstrained model. The fits indicate suppression of the leading singularity but cannot establish exact cancellation; the finite-order residual may reflect unmodeled corrections. The full results are provided in the reproducibility package. This test therefore provides more evidence on square than on triangular, and it does not determine the asymptotic residual exponent. Small difference coefficients are also more sensitive to cancellations between terms than the individual entropy coefficients. The coefficient-ratio trend and independent amplitude fits are the principal two-lattice evidence for Eq.~\eqref{su:overlapfactor} in the disordered phase.

\subsection*{E. Ordered-side limitations}
\label{supp:overlaplow}
The ordered overlap has both even and odd powers. It therefore has a different natural expansion variable, $z_P=x/x_c$, from the low-field SRE, $z_m=(x/x_c)^2$. In particular a candidate negative-axis singularity of the SRE in $z_m$ corresponds to an imaginary field in $x$, not to the negative real-field singularity suggested by the alternating overlap coefficients. Under transverse-field reversal, a local spin rotation maps $|X_+\rangle$ to $|X_-\rangle$; the overlap is not required to be even. Exploratory logarithmic-derivative Pad\'e approximants exhibit negative-axis candidates of order unit modulus in both natural variables, as well as complex candidates. These are not identifications of exact nonphysical singularities. The strong alternating coefficients of the overlap and the large competing contributions in the SRE impede isolation of the physical critical singularity, as in Sec.~VI C--D.

We also directly test $\mathcal D^-$ in the variable $w=x/x_c$. As a diagnostic coefficient model use one physical branch $(1-w)^p$, one negative-axis branch $(1+w/\rho)^\beta$, and a conjugate pair with powers $\beta_c$ at $\rho_c e^{\pm i\theta}$ (four real linear amplitudes, with the two amplitudes of the complex term related by conjugation). Vary the physical power $p$ over $2\nu$, $2\nu+\deltaw$, $3\nu$; $\rho$ over $0.8,1,1.2$; $\beta$ over $-0.5,0.5,1.25,1.75$; $\rho_c$ over $0.75,0.9,1,1.2$; $\beta_c$ over $-0.5,0.5,1.25$; and $\theta$ over $1.4,\pi/2,1.8$. Relative coefficient errors are fitted from index $3$ or $4$ onward, and the last three coefficients are withheld successively. These linear models are diagnostic and not physically screened entropy curves. The best prediction errors (percent) are summarized in Table~\ref{stab:overlaplowdiff}. The smaller errors are obtained with a leading physical singularity retained, but all errors are large. We therefore cannot verify the ordered cancellation in Eq.~\eqref{su:overlapcancel} from this series.

\begin{table}[!htbp]
\centering
\caption{Ordered difference: minimum three-holdout RMS errors (percent) among the four-amplitude branch models described in the text, at each initial fitted coefficient index. The scans are not controlled amplitude extractions.}
\label{stab:overlaplowdiff}
\begin{tabular}{lcrrr}\hline\hline
Lattice & First index & $\gamma$ & $\gamma-\Delta_{\rm W}$ & $\gamma-\nu$\\\hline
Square & 3 & 35.89 & 53.83 & 53.35\\
Square & 4 & 35.64 & 49.54 & 52.35\\
Triangle & 3 & 56.15 & 63.53 & 63.80\\
Triangle & 4 & 53.02 & 62.25 & 63.52\\
\hline\hline
\end{tabular}
\end{table}

Further matched two-sided continuations can impose a common leading amplitude for the SRE and four times the overlap, while allowing different analytic backgrounds, correction amplitudes and competing singularities. We explored explicit negative-axis and conformal-variable rational remainders with independent parameters for each observable, using the exact-only SRE coefficients, critical entropy and slope from the corresponding high-field fit, and successive ordered coefficient holdouts. The selected common amplitude changes substantially with the continuation family and series truncation. Since imposing the amplitude equality cannot independently verify it, and finite-order nonuniqueness remains as discussed in Sec.~VI E, we do not use these constrained continuations to estimate the cross-phase amplitude ratio. The full model-sensitivity records are provided with the research data. The ordered-side cancellation remains a prediction of the ordinary-product scenario, not a numerical result of this work.

\subsection*{F. Replica-seam susceptibility}
\label{supp:overlapseam}
An additional boundary diagnostic uses a source on a single ket-side replica. On a finite cluster define $\mathcal Z_\Pi(h_{\mathcal D})=\langle\psi^{\otimes4}|\mathcal P\exp(h_{\mathcal D}\sum_i Z_i^{(a)})|\psi^{\otimes4}\rangle$. For positive TFIM wavefunctions and the nonnegative codeword representation of Sec.~IV B, this is a classical source for the seam spin. The source is not a perturbation of the physical Hamiltonian. The log derivative gives
\begin{equation}
 \chi_{\mathcal D}=\left.\lim_{N\to\infty}\frac1N\frac{\partial^2\ln\mathcal Z_\Pi}{\partial h_{\mathcal D}^2}\right|_{h_{\mathcal D}=0}
 =\sum_j\langle S_{a,0}S_{a,j}\rangle_{\mathcal D,c}.
\end{equation}
The connected expectation includes the same-site contribution one in the symmetry-preserving disordered phase; $a$ labels a fixed folded replica. The boundary dimension is two. At an ordinary product fixed point with $\widehat\Delta_\sigma^{\rm ord}=1.2751$ the integral of the critical correlation converges, with a possible singular cusp
\begin{equation}
 \chi_{\mathcal D}=\chi_{\mathcal D,c}+B|\tau|^{\nu(2\widehat\Delta_\sigma^{\rm ord}-2)}+\cdots,\qquad \nu(2\widehat\Delta_\sigma^{\rm ord}-2)\simeq0.34661.
\end{equation}
At a decoupled special product with $\widehat\Delta_\sigma^{\rm sp}=0.3531$, the prediction instead is a divergence $\chi_{\mathcal D}\sim|\tau|^{-\nu(2-2\widehat\Delta_\sigma^{\rm sp})}$ with exponent about $0.81506$~\cite{przetakiewicz}. The decoupled special product is itself unstable to the allowed quartic coupling, as discussed in Sec.~IV C; this comparison does not enumerate all possible coupled fixed points. A spontaneously ordered seam would exhibit a nonzero large-distance correlation in a symmetric ensemble, and an independent seam transition in the disordered bulk could produce a singularity before $x_c$ is reached.

To calculate the source derivatives, in the high-field $X$ basis define
\begin{equation}
 B_u(v)=\sum_S(-1)^{v\cdot S} A_S A_{S\triangle u},
\end{equation}
where $u,v,S$ are binary masks of the $k$ sites. The real-amplitude Pauli expectation is $B_u(v)$ up to a Pauli phase, which cancels in its fourth power. Acting with $Z$ on a set $T=\{i,j\}$ shifts the flip mask in one copy and produces the character $(-1)^{v\cdot T}$ when the operator is commuted through the diagonal character. The exact correlation is then
\begin{equation}
 G_{\mathcal D}(T)=\frac{\sum_{u,v}(-1)^{v\cdot T}B_{u\triangle T}(v)B_u(v)^3}{\sum_{u,v}B_u(v)^4}.
 \label{su:seamcorr}
\end{equation}
The common normalization factors cancel. This expression was checked against direct codeword sums on small clusters. The cluster excess susceptibility is $2\sum_{i<j}G_{\mathcal D}(\{i,j\})$; the single-site term is restored separately as one in the density. Because the log of the source partition function is additive on disconnected supports, its second derivative admits connected subtraction. The two insertions allow perturbative multigraphs with two odd vertices rather than requiring every vertex to be even. For a connected bond graph $G$, the minimum open covering length is
\begin{equation}
 \ell_{\rm open}(G)=|E_G|+\min_{T'\subseteq E_G:\,|\partial G\triangle\partial T'|=2}|T'|,
\end{equation}
where $\partial G$ is the set of odd vertices and $\partial T'$ the odd vertices of the selected edge subset. This follows by reducing traversal multiplicities to one or two on each edge while preserving parity. Hence connected susceptibility weights can start only at order $\ell_{\rm open}$. Closed-walk selection alone would incorrectly omit the open supports.

For square, exact rational arithmetic through order ten gives
\begin{align}
 \chi_{\mathcal D}^\square={}&1+\lambda+\frac32\lambda^2+\frac{57}{16}\lambda^3+\frac{235}{32}\lambda^4+\frac{4767}{256}\lambda^5+\frac{2841}{64}\lambda^6\nonumber\\
 &+\frac{1433311}{12288}\lambda^7+\frac{86937589}{294912}\lambda^8+\frac{234427853}{294912}\lambda^9+\frac{176938265459}{84934656}\lambda^{10}+O(\lambda^{11}).
\end{align}
The two open-support enumeration implementations agree graph by graph through this order (166 graph types and 106971 translation-distinct supports); lower-order arithmetic is reproduced exactly. An independent second evaluation of all highest-order moment contributions remains unavailable. A triangular-lattice seam susceptibility series is not supplied.

With $z=x_c\lambda$, the ordinary and special scenarios give divergence exponents $0.65339$ and $1.81506$ for $d\chi_{\mathcal D}/dz$, respectively. Representative free-location Dlog-Pad\'e estimates from the derivative are given in Table~\ref{stab:overlapseam}. In the direct susceptibility approximants, apparent poles tend to be weak and often beyond $z=1$; two small-residue poles occur inside the interval. These are not controlled evidence for a separate boundary transition. The derivative approximants are closer to the ordinary prediction than to the decoupled special prediction, but do not quantitatively reproduce either exponent. As an additional diagnostic we fit regular backgrounds of degrees zero through two and leading cusp/divergence terms, with optional corrections of relative powers $\deltaw$ and one. The best ordinary and special three-holdout RMS errors are $1.80\%$ and $2.97\%$, respectively, with different backgrounds and correction choices. Their minima are not a statistical likelihood comparison. These limited series provide complementary evidence for ordinary criticality but do not exclude an alternative coupled-replica fixed point or a closely spaced boundary transition.

\begin{table}[!htbp]
\centering
\caption{Free-location Dlog-Pad\'e estimates from $d\chi_{\mathcal D}^\square/dz$ at order ten in the susceptibility. The exponent is minus the logarithmic-derivative residue.}
\label{stab:overlapseam}
\begin{tabular}{ccc}\hline\hline
Approximant & $z_*$ & Effective exponent\\\hline
$[6/2]$ & 1.02106 & 0.96154\\
$[5/3]$ & 1.01618 & 0.92285\\
$[4/4]$ & 1.03347 & 1.05040\\
$[3/5]$ & 1.03673 & 1.06871\\
$[2/6]$ & 1.02182 & 0.96339\\\hline\hline
\end{tabular}
\end{table}

\FloatBarrier

\fi
\end{document}